\pdfoutput=1
\documentclass[11pt]{article}
\usepackage{amssymb,amsmath,amsthm}
\usepackage[margin=1 in]{geometry}
\usepackage{mathtools}
\usepackage{booktabs}
\usepackage{array}
\usepackage{placeins}
\usepackage{enumitem}
\usepackage{tikz}
\usetikzlibrary{shapes.geometric,calc}
\usepackage[hidelinks]{hyperref}

\newtheorem{lem}{Lemma}[section]
\newtheorem{defs}[lem]{Definition}
\newtheorem{coro}[lem]{Corollary}
\newtheorem{thm}[lem]{Theorem}
\newtheorem{prop}[lem]{Proposition}
\theoremstyle{remark}
\newtheorem{rem}[lem]{Remark}
\newtheorem{exa}[lem]{Example}

\makeatletter
\def\bstctlcite{\@ifnextchar[{\@bstctlcite}{\@bstctlcite[@auxout]}}
\def\@bstctlcite[#1]#2{\@bsphack
  \@for\@citeb:=#2\do{%
    \edef\@citeb{\expandafter\@firstofone\@citeb}%
    \if@filesw\immediate\write\csname #1\endcsname{\string\citation{\@citeb}}\fi}%
  \@esphack}
\makeatother

\newcommand{\OPT}{\mathrm{OPT}}

\newcommand{\CLP}{\mathrm{CLP}}
\newcommand{\capac}{\mathrm{Cap}}
\newcommand{\load}{\mathrm{load}}
\newcommand{\supp}{\mathrm{supp}}
\newcommand{\Sh}{\mathit{Sh}}
\newcommand{\R}{\mathbb{R}}
\newcommand{\Z}{\mathbb{Z}}
\newcommand{\jhat}{\hat{\jmath}}
\newcommand{\fr}{\mathrm{fr}}

\title{Tight Integrality Gaps for Malleable Scheduling beyond Identical Machines}
\author{Chi-Yeh~Chen % <-this % stops a space
\\ Department of Computer Science and Information
Engineering, \\ National Cheng Kung University, \\
Taiwan, ROC. \\
chency@mail.csie.ncku.edu.tw.}

\begin{document}
\bstctlcite{IEEEexample:BSTcontrol}

\maketitle
\begin{abstract}
In the generalized malleable scheduling model of Fotakis, Matuschke and Papadigenopoulos (FMP), every machine has a speed for every job, a job may be processed in unison on a set of machines, and its processing time is a non-increasing function of the total speed of the set, while its work (total speed times processing time) does not decrease. By rounding extreme points of a linear program LP$(C)$, FMP obtained the approximation ratios $\approx3.1462$ for unrelated speeds, $3$ for uniform speeds and $7/3$ for restricted assignment. We prove that for unrelated speeds the integrality gap of LP$(C)$ is exactly $\alpha^*=-W_{-1}(-e^{-2})\approx3.14619$, so their rounding is best possible for this relaxation; the lower bound is a recursive construction whose optimum equals any prescribed rational $T\in(2,\alpha^*)$. For restricted assignment, also with job-dependent speeds, we give a $2$-approximation, which matches the integrality gap. The configuration LP can be solved within a factor $1+\varepsilon$, and its integrality gap is at least $2$; on the recursive instances with at least two levels, the optimum is asymptotically less than $1.943$ times its value. For uniform speeds we give a $(2+\varepsilon)$-approximation and show that the integrality gap of LP$(C)$ is exactly $2$. The algorithm rounds an extreme point of a weaker linear program, in which the part of a job on its slow machines is aggregated into work, and packs the jobs that lie entirely on slow machines along the machines. Roundings that stay within the support of an extreme point of LP$(C)$, as those of FMP do, are weaker: the ratio $3$ is tight for the rounding of FMP, and on the extreme points with the structure used by FMP the best factor that such roundings can guarantee is $\approx2.8061$, the root in $(2,3)$ of $\rho(4-\rho)^2=4$.

\end{abstract}

\section{Introduction}\label{sec:intro}

A \emph{malleable} (or moldable) job can be processed on several machines at the same time: before the job starts, the scheduler chooses a set of machines, and the job then occupies all machines of this set during one common time interval whose length depends on the set. Malleable jobs model parallel programs whose degree of parallelism is fixed when they are launched. On identical machines they have been studied extensively~\cite{Turek92,Du89,MRT07,JT10,JO26stacs}, also under precedence constraints~\cite{Lepere02b,Jansen06,Chen13,Chen18,Chen26}. Parallel platforms, however, are rarely homogeneous: a node may combine processors of different generations, or general-purpose cores with accelerators, and a job may run faster on some machines than on others.

Fotakis, Matuschke and Papadigenopoulos~\cite{FMP19,FMP23} (FMP for short) introduced a model that combines malleability with the classical non-identical machine environments. Every machine $i$ has a non-negative integer speed $s_{ij}$ for every job $j$. If job $j$ is processed on a set $S$ of machines, its processing time is $f_j(\sigma_j(S))$, where $\sigma_j(S)=\sum_{i\in S}s_{ij}$ is the total speed of $S$ for $j$; the job occupies every machine of $S$ during one interval of this length (it is processed \emph{in unison} and without preemption). The function $f_j$ is non-increasing and the work $\sigma f_j(\sigma)$ is non-decreasing: parallelism never slows a job down and never saves work. With $s_{ij}=1$ for all $i,j$ this is the classical model of monotone malleable jobs on identical machines; with constant functions $f_j$ it is the classical problem $R\|C_{\max}$. As for non-malleable jobs, one distinguishes \emph{unrelated speeds} (no restriction), \emph{uniform speeds} ($s_{ij}=s_i$) and \emph{restricted assignment} on identical machines ($s_{ij}\in\{0,1\}$).

FMP showed that the problem with unrelated speeds cannot be approximated within $e/(e-1)\approx1.582$ unless $\mathrm{P}=\mathrm{NP}$. They introduced a linear programming relaxation LP$(C)$ with the same structure as the relaxation of Lenstra, Shmoys and Tardos~\cite{LST90} for $R\|C_{\max}$, and rounded its extreme points to \emph{sparse} schedules, in which every machine shares at most one job with other machines. This gives the approximation ratio $2e/(e-1)\approx3.164$ for unrelated speeds, which becomes $\approx3.1462$ when a threshold of the rounding is optimized~\cite[arXiv version, Remark~3.4 and Theorem~A.2]{FMP23}, the ratio $3$ for uniform speeds and the ratio $7/3$ for restricted assignment. FMP also showed that the integrality gap of LP$(C)$ is at least $1+\varphi\approx2.618$ for unrelated speeds, where $\varphi=(1+\sqrt5)/2$ is the golden ratio, and at least $2$ in the other two cases. Their later work extended the approach to subadditive, submodular and $M^\natural$-concave speed functions~\cite{FMP24,FMP25}. To the best of our knowledge, the constants for additive speeds have not been improved since, and the integrality gaps of LP$(C)$ have not been determined. Statement numbers of~\cite{FMP23} refer to its arXiv version (v3).

\subsection{Our results}

We study how strong LP$(C)$ is, how far rounding of its extreme points can go, and whether a configuration LP is stronger; for restricted assignment and for uniform speeds we close the gap between the approximation ratio and the integrality gap. Table~\ref{tab:summary} summarizes the bounds.

\begin{itemize}
\item \textbf{Unrelated speeds: the integrality gap of LP$(C)$ is exactly $\alpha^*$.} For every rational $T\in(2,\alpha^*)$ and every $\varepsilon>0$ there are instances whose optimal makespan is exactly $T$ while LP$(1+\varepsilon)$ is feasible (Theorems~\ref{thm:construction} and~\ref{thm:main}). Here $\alpha^*=-W_{-1}(-e^{-2})\approx3.146193$ is the larger real root of $e^{\alpha-2}=\alpha$ (Proposition~\ref{prop:alpha}), the constant achieved by the rounding of FMP with an optimized threshold. Hence that rounding is best possible for LP$(C)$, and no algorithm whose analysis compares with the optimum of LP$(C)$ can achieve a ratio below $\alpha^*$; improving the approximation ratio requires a stronger relaxation. The construction is recursive (Figure~\ref{fig:construction}). LP$(C)$ charges a job that is shared between a fast parent machine and many slower child machines only a fraction of its processing time on the parent, while in a schedule the job either occupies the parent fully or is slowed down on the children. One level of this mechanism already gives $2.7949>1+\varphi$, and every further level enlarges the discrepancy.
\item \textbf{Restricted assignment: a tight $2$-approximation.} For restricted assignment, and more generally for job-dependent speeds $s_{ij}\in\{0,s_j\}$, rounding an extreme point of LP$(C)$ gives makespan at most $2C$ (Theorem~\ref{thm:restricted}). This improves the ratio $7/3$ of FMP and matches the integrality gap $2$ of LP$(C)$ and of the configuration LP. The analysis also applies to the rounding of FMP; the improvement comes from the residual capacity that a fractional job leaves on its own child machines (Lemma~\ref{lem:residual}).
\item \textbf{The configuration LP.} The configuration LP CLP$(C)$, an analogue of the job-based configuration LP of~\cite{Correa15} for splittable jobs, has a variable for every job $j$ and every machine set on which $j$ completes within $C$. It is at least as strong as LP$(C)$ (Lemma~\ref{lem:clp}), and it can be solved within a factor $1+\varepsilon$ in polynomial time (Theorem~\ref{thm:clp-solve}). Its integrality gap is at least $2$ already on identical machines (Proposition~\ref{prop:clp-two}). On the instances of FMP for the gap $1+\varphi$ the ratio $\OPT/\CLP$ tends to $\varphi$, and on the instances of our recursive construction with target $T$ and at least two levels it tends to at most $T(1-\ln\frac T{T-1})<\alpha^*(1-\ln(1+\beta^*))\approx1.943$, where $\beta^*=1/(\alpha^*-1)$ (Propositions~\ref{prop:clp-families} and~\ref{prop:clp-recursive}). The configuration LP is therefore a natural candidate for going below $\alpha^*$.
\item \textbf{Uniform speeds: a $2$-approximation.} (i)~For every $C$ larger than the threshold $C^*$ of LP$(C)$, Algorithm~W produces a schedule of makespan at most $2C$ (Theorem~\ref{thm:two}). Hence the integrality gap of LP$(C)$ is exactly $2$ for uniform speeds, the same holds for the configuration LP, and there is a $(2+\varepsilon)$-approximation, which improves the ratio $3$ of FMP (Corollary~\ref{coro:uniform}). The algorithm rounds an extreme point of a weaker linear program WLP$(C)$, which keeps the shares of a job on its fast machines but aggregates its shares on its slow machines into one quantity of work, with one capacity constraint for every set of slowest machines; the jobs that WLP$(C)$ puts entirely on slow machines are then packed along the machines by a wrap-around rule. (ii)~Roundings that stay within the LP support are weaker if they have to work for every extreme point. We call a rounding a \emph{support rounding} if it keeps the integral jobs of an extreme point of LP$(C)$ and assigns every other job to a subset of its LP support, as all roundings of FMP do. The ratio $3$ of the rounding of FMP is tight for that rounding (Theorem~\ref{thm:fmp-tight}). With better parameters, among them the parent threshold $\hat\beta\approx0.5537$ instead of $1/2$, the same rounding achieves the factor $\hat\rho\approx2.8061$, the root in $(2,3)$ of $\rho(4-\rho)^2=4$, on every extreme point with the structure used by FMP (Theorem~\ref{thm:support-upper}), and this is best possible: for every $\varepsilon>0$ there are extreme points of LP$(C^*)$ with this structure on which every support rounding has value at least $(\hat\rho-\varepsilon)C^*$ (Theorem~\ref{thm:support-lower}). Already a simple family of instances forces $1+\varphi$, although its optimum is below $\varphi\,C^*$ (Theorem~\ref{thm:hub}). This is a property of the extreme point rather than of LP$(C)$: on randomly sampled extreme points of the same linear programs (for $k\le10$ and $\eta=0.62$), the best support rounding never exceeded $1.73\,C^*$ (Section~\ref{sec:hub-vertices}). (iii)~With the parent threshold $1/\varphi$ instead of the threshold $1/2$ of FMP, support roundings achieve $(1+\varphi)C$ on every extreme point without \emph{bad jobs} (Theorem~\ref{thm:golden}). Bad jobs have a very restricted structure (Lemma~\ref{lem:bad}) and can always be absorbed when their parent machine does not also receive its own parent job (Lemma~\ref{lem:absorb}). An adversarial search on small instances found them only in perturbations of a single instance (Example~\ref{exa:bad}), but by~(ii) they cannot always be handled within the support. (iv)~If every job is \emph{wide}, that is, cannot meet the target $C$ on the fastest machine alone, a two-phase wrap-around rule gives makespan at most $2C$ (Proposition~\ref{prop:wide} and Corollary~\ref{coro:wide}).
\end{itemize}

\begin{table}[t]
\caption{Bounds for the three settings. ``Gap'' is the integrality gap (supremum of $\OPT$ divided by the smallest $C$ for which the relaxation is feasible). New results are marked with the corresponding statement.}
\label{tab:summary}
\vspace{2mm}
\centering
\small
\begin{tabular}{>{\raggedright\arraybackslash}p{2.2cm}>{\raggedright\arraybackslash}p{4.7cm}>{\raggedright\arraybackslash}p{3.0cm}>{\raggedright\arraybackslash}p{2.2cm}>{\raggedright\arraybackslash}p{2.0cm}}
\toprule
Setting & Approximation ratio & Gap of LP$(C)$ & Gap of CLP$(C)$ & Hardness\\
\midrule
Unrelated speeds & $\alpha^*\approx3.1462$~\cite{FMP23} & $\ge1+\varphi$~\cite{FMP23}; \newline \textbf{$=\alpha^*$} (Thm.~\ref{thm:main}) & $[2,\alpha^*]$ (Prop.~\ref{prop:clp-two}) & $e/(e-1)$~\cite{FMP23}\\
Uniform speeds & $3$~\cite{FMP23}, tight for that rounding (Thm.~\ref{thm:fmp-tight}); \newline \textbf{$2+\varepsilon$} (Cor.~\ref{coro:uniform})$^\dagger$ & $\ge2$~\cite{FMP23}; \newline \textbf{$=2$} (Cor.~\ref{coro:uniform}) & $=2$ (Cor.~\ref{coro:uniform}) & NP-hard~\cite{Du89}\\
Restricted assignment, $s_{ij}\in\{0,s_j\}$ & $7/3$~\cite{FMP23} for $s_{ij}\in\{0,1\}$; \newline \textbf{$2$} (Thm.~\ref{thm:restricted}) & $=2$ (\cite{FMP23}, Thm.~\ref{thm:restricted}) & $=2$ (Prop.~\ref{prop:clp-two}) & $3/2$~\cite{LST90}\\
\bottomrule
\end{tabular}

\vspace{1mm}
\begin{minipage}{0.97\textwidth}\footnotesize
$^\dagger$\,Algorithm~W leaves the LP support. For roundings within the support, the best factor on all extreme points of LP$(C)$ with the structure used by FMP is $\hat\rho\approx2.8061$ (Theorems~\ref{thm:support-upper} and~\ref{thm:support-lower}).
\end{minipage}
\end{table}

\textbf{Related work.} For non-malleable jobs, $R\|C_{\max}$ admits a $2$-approximation and cannot be approximated within $3/2$ unless $\mathrm{P}=\mathrm{NP}$~\cite{LST90}; the hardness holds already for restricted assignment. The configuration LP of $R\|C_{\max}$, in which every machine chooses a set of jobs, has integrality gap $2$~\cite{VW14}, while for restricted assignment its gap is below $2$~\cite{Svensson12,JR17}. The model of FMP builds on the model of \emph{splittable jobs with setup times} of Correa et al.~\cite{Correa15}, in which the parts of a job may be processed on different machines at different times and each part requires a setup; they showed that the natural LP has integrality gap $3$, that a strengthened LP lowers both the integrality gap and the resulting approximation factor to $1+\varphi$ (their rounding gives a $(1+\varphi+\varepsilon)$-approximation for every $\varepsilon>0$), and that the problem cannot be approximated within $e/(e-1)$ unless $\mathrm{P}=\mathrm{NP}$. They also proposed a job-based configuration LP, with a variable for every way of splitting a job, and showed that it can be solved in polynomial time up to any accuracy; CLP$(C)$ is its analogue for malleable jobs. Correa, Verdugo and Verschae~\cite{CVV16} studied the weighted completion time version. For malleable jobs on identical machines, Mouni\'e, Rapine and Trystram~\cite{MRT07} gave a $(3/2+\varepsilon)$-approximation for monotone jobs, and Jansen and Th\"ole~\cite{JT10} gave, for parallel and malleable jobs, a polynomial-time approximation scheme when the number of machines is polynomially bounded in the number of jobs and a $(3/2+\varepsilon)$-approximation in general; Jansen and Ohnesorge~\cite{JO26stacs} recently studied contiguous allotments. With precedence constraints, two-phase algorithms that first fix allotments by linear programming and then apply list scheduling have been developed in~\cite{Lepere02b,Jansen06,Chen13,Chen18,Chen26}.

\textbf{Organization.} Section~\ref{sec:prelim} introduces the model, the relaxations and the structure of extreme points. Section~\ref{sec:restricted} treats restricted assignment, Section~\ref{sec:unrelated} proves that the integrality gap for unrelated speeds is $\alpha^*$, Section~\ref{sec:clp} studies the configuration LP, and Section~\ref{sec:uniform} studies uniform speeds. Section~\ref{sec:numerics} reports numerical experiments, and Section~\ref{sec:conclusion} concludes.

\section{Preliminaries}\label{sec:prelim}

\subsection{The model}

Let $M$ be a set of $m$ machines and $J$ a set of $n$ jobs. For every machine $i$ and job $j$ a speed $s_{ij}\in\Z_{\ge0}$ is given, and for $S\subseteq M$ we write $\sigma_j(S)=\sum_{i\in S}s_{ij}$. We assume that every job has a positive speed on at least one machine; otherwise no schedule exists. Every job $j$ has a processing time function $f_j:\R_{>0}\to\R_{>0}$, extended by $f_j(0)=\infty$, that satisfies
\begin{itemize}
\item[(P1)] $f_j$ is non-increasing on $(0,\infty)$, and
\item[(P2)] the work $\sigma\mapsto\sigma f_j(\sigma)$ is non-decreasing on $(0,\infty)$.
\end{itemize}
The functions are given by value oracles. For a set $S$ with $\sigma_j(S)>0$ we write $t_j(S)=f_j(\sigma_j(S))$ for the processing time of $j$ on $S$. A \emph{schedule} assigns to every job $j$ a set $S_j\subseteq M$ with $\sigma_j(S_j)>0$ and a start time $u_j\ge0$; job $j$ occupies every machine of $S_j$ during $[u_j,u_j+t_j(S_j))$, and every machine processes at most one job at a time. The makespan is $\max_j(u_j+t_j(S_j))$, and $\OPT$ denotes the minimum makespan. For an assignment $(S_j)_{j\in J}$, the \emph{load} of machine $i$ is $\sum_{j:\,i\in S_j}t_j(S_j)$; every schedule with these sets has makespan at least the maximum load.

The three settings are \emph{unrelated speeds} (no restriction), \emph{uniform speeds} ($s_{ij}=s_i$ for all $j$) and \emph{restricted assignment} ($s_{ij}\in\{0,1\}$). We also consider \emph{restricted assignment with job-dependent speeds}, where $s_{ij}\in\{0,s_j\}$ for a speed $s_j\ge1$ of job $j$.

\subsection{The relaxation LP\texorpdfstring{$(C)$}{(C)}}

Let $C>0$. For a job $j$ let $\gamma_j=\gamma_j(C)=\min\{q\in\Z_{\ge1}:f_j(q)\le C\}$ be the smallest integral total speed with which $j$ completes within $C$. If no such $q$ exists for some job, no schedule has makespan at most $C$, and we call LP$(C)$ infeasible. Otherwise, for every pair with $s_{ij}>0$ let
\[
r_{ij}=\max\{s_{ij},\gamma_j\},\qquad c_{ij}=\frac{f_j(r_{ij})\,r_{ij}}{s_{ij}},
\]
and let LP$(C)$ be the following system. It has a variable $x_{ij}$ only for the pairs with $s_{ij}>0$; we put $x_{ij}=0$ for the other pairs.
\begin{align*}
\textstyle\sum_{i:\,s_{ij}>0}x_{ij}&=1&&\text{for every job }j,\\
\textstyle\sum_{j:\,s_{ij}>0}c_{ij}\,x_{ij}&\le C&&\text{for every machine }i,\\
x&\ge0.
\end{align*}
We write $a_{ij}=c_{ij}x_{ij}$ for the \emph{LP load} of job $j$ on machine $i$, $w_j=\gamma_jf_j(\gamma_j)$ for the work of $j$ at total speed $\gamma_j$, and $g_j=w_j/C$. Machine $i$ is \emph{$j$-fast} if $s_{ij}\ge\gamma_j$ and \emph{$j$-slow} if $0<s_{ij}<\gamma_j$.

\begin{lem}\label{lem:coef}
Let LP$(C)$ be defined, that is, let every $\gamma_{j'}(C)$ be finite, and let $j$ be a job.
\begin{enumerate}[label=(\alph*)]
\item If $i$ is $j$-fast, then $c_{ij}=f_j(s_{ij})\le C$.
\item If $i$ is $j$-slow, then $c_{ij}=w_j/s_{ij}>C$.
\item For every machine $i$ with $s_{ij}>0$, $t_j(\{i\})=f_j(s_{ij})\le c_{ij}$.
\item For every set $S$ with $\sigma=\sigma_j(S)>0$, $t_j(S)\le\max\{C,w_j/\sigma\}$.
\item $\gamma_j-1<g_j\le\gamma_j$. Consequently, $\sigma_j(S)\ge g_j$ implies $t_j(S)\le C$.
\end{enumerate}
\end{lem}
\begin{proof}
(a) If $s_{ij}\ge\gamma_j$, then $r_{ij}=s_{ij}$ and $c_{ij}=f_j(s_{ij})\le f_j(\gamma_j)\le C$ by (P1).
(b) If $s_{ij}<\gamma_j$, then $r_{ij}=\gamma_j$ and $c_{ij}=w_j/s_{ij}$. As $s_{ij}$ and $\gamma_j$ are integers with $1\le s_{ij}<\gamma_j$, we have $s_{ij}\le\gamma_j-1$ and $\gamma_j\ge2$, so $f_j(\gamma_j-1)>C$ by the minimality of $\gamma_j$, and by (P2) $w_j=\gamma_jf_j(\gamma_j)\ge(\gamma_j-1)f_j(\gamma_j-1)>(\gamma_j-1)C\ge s_{ij}C$.
(c) For a fast machine this is (a). For a slow machine $s_{ij}<\gamma_j$, so (P2) gives $s_{ij}f_j(s_{ij})\le\gamma_jf_j(\gamma_j)=w_j$; dividing by $s_{ij}$, the processing time satisfies $f_j(s_{ij})\le w_j/s_{ij}=c_{ij}$.
(d) If $\sigma\ge\gamma_j$, then $f_j(\sigma)\le f_j(\gamma_j)\le C$. Otherwise $\sigma<\gamma_j$, so $\sigma f_j(\sigma)\le\gamma_jf_j(\gamma_j)=w_j$ by (P2), that is, the processing time is $t_j(S)=f_j(\sigma)\le w_j/\sigma$.
(e) $f_j(\gamma_j)\le C$ gives $w_j\le\gamma_jC$. If $\gamma_j\ge2$, then $w_j\ge(\gamma_j-1)f_j(\gamma_j-1)>(\gamma_j-1)C$ as in (b); if $\gamma_j=1$, then $w_j>0=(\gamma_j-1)C$. Since $\sigma_j(S)$ is an integer, $\sigma_j(S)\ge g_j>\gamma_j-1$ implies $\sigma_j(S)\ge\gamma_j$, and then $t_j(S)\le f_j(\gamma_j)\le C$.
\end{proof}

\begin{lem}[{\cite[Proposition~2.2]{FMP23}}]\label{lem:relax}
If some schedule has makespan at most $C$, then LP$(C)$ is feasible.
\end{lem}
\begin{proof}
Let $(S_j)$ be the sets of such a schedule and put $x_{ij}=s_{ij}/\sigma_j(S_j)$ for $i\in S_j$ and $x_{ij}=0$ otherwise. Then $\sum_ix_{ij}=1$. Let $\sigma=\sigma_j(S_j)$ and $i\in S_j$. Since $f_j(\sigma)=t_j(S_j)\le C$ and $\sigma$ is an integer, $\sigma\ge\gamma_j$; also $\sigma\ge s_{ij}$, so $\sigma\ge r_{ij}$. Hence $c_{ij}x_{ij}=\frac{f_j(r_{ij})r_{ij}}{s_{ij}}\cdot\frac{s_{ij}}\sigma=\frac{r_{ij}f_j(r_{ij})}\sigma\le\frac{\sigma f_j(\sigma)}\sigma=t_j(S_j)$, where the inequality is (P2) applied to $r_{ij}\le\sigma$. Hence the LP load of machine $i$ is at most the total processing time $\sum_{j:\,i\in S_j}t_j(S_j)$ of the jobs that the schedule processes on $i$; since these jobs occupy pairwise disjoint intervals of $[0,C)$ on $i$, this sum is at most $C$.
\end{proof}

\begin{lem}\label{lem:Cstar}
(a) If LP$(C)$ is feasible and $C'\ge C$, then LP$(C')$ is feasible.
(b) LP$(C)$ is infeasible for $C<\max_jf_j(\sigma_j(M))$.
(c) $C^*=\min\{C:\text{LP}(C)\text{ is feasible}\}$ exists, $C^*\le\OPT$, and $C^*$ can be computed by solving at most $1+\sum_j\sigma_j(M)$ linear programs. For every $\varepsilon>0$, a value $C\le(1+\varepsilon)C^*$ for which LP$(C)$ is feasible can be found in polynomial time by binary search.
\end{lem}
\begin{proof}
(a) If $C'\ge C$, then $f_j(\gamma_j(C))\le C\le C'$, so $\gamma_j(C')\le\gamma_j(C)$; hence $r'_{ij}\le r_{ij}$ and, by (P2), $c'_{ij}=f_j(r'_{ij})r'_{ij}/s_{ij}\le c_{ij}$; the right-hand side grows. So every solution of LP$(C)$ is a solution of LP$(C')$.

(b) Let $C<f_j(\sigma_j(M))$. Then $f_j(q)>C$ for all $q\le\sigma_j(M)$, so either $\gamma_j(C)=\infty$ or $\gamma_j(C)>\sigma_j(M)$. In the latter case every machine is $j$-slow and $c_{ij}=w_j/s_{ij}$. Multiplying the constraint of machine $i$ by $s_{ij}$ and summing over $i$ gives $w_j=\sum_is_{ij}c_{ij}x_{ij}\le C\sigma_j(M)$ for every feasible $x$. But $w_j=\gamma_jf_j(\gamma_j)\ge\sigma_j(M)f_j(\sigma_j(M))>C\sigma_j(M)$ by (P2).

(c) By (b), only $C\ge C_0:=\max_jf_j(\sigma_j(M))$ matter, and then $\gamma_j(C)\in\{1,\dots,\sigma_j(M)\}$. The function $C\mapsto\gamma_j(C)$ is non-increasing, integral and right-continuous, and it changes only at the values $f_j(q)$. Hence $[C_0,\infty)$ splits into at most $1+\sum_j\sigma_j(M)$ intervals $[b_k,b_{k+1})$ on which all coefficients $c_{ij}$ are constant. On such an interval, the smallest feasible $C$ is $\max\{b_k,\zeta_k\}$, where $\zeta_k$ is the optimum of the linear program that minimizes $\zeta$ subject to the constraints of LP$(C)$ with these coefficients and right-hand side $\zeta$, provided this value is below $b_{k+1}$. The minimum over the intervals is $C^*$, and $C^*\le\OPT$ by Lemma~\ref{lem:relax}. The binary search uses (a) and the bounds $C_0\le C^*\le\sum_j\min_{i:\,s_{ij}>0}f_j(s_{ij})$; the upper bound is the makespan of the schedule that processes the jobs one after another, each on its fastest machine, so LP$(C)$ is feasible for this value by Lemma~\ref{lem:relax}. Every positive speed is at least $1$, so by (P1) this upper bound is at most $\sum_jf_j(1)$, and by (P2) $f_j(1)\le\sigma_j(M)f_j(\sigma_j(M))\le\sigma_j(M)C_0$. Hence the two bounds differ by a factor of at most $n\max_j\sigma_j(M)$, and the binary search needs $O(\log_{1+\varepsilon}(n\max_j\sigma_j(M)))$ feasibility tests, a number polynomial in the input size and $1/\varepsilon$. Each test solves one linear program, after finding the numbers $\gamma_j(C)$ by binary search over $\{1,\dots,\sigma_j(M)\}$.
\end{proof}

Most algorithms in this paper and in~\cite{FMP23} take a value $C$ for which LP$(C)$ is feasible, together with an extreme point of LP$(C)$, and return a schedule of makespan at most $\rho\,C$; the exceptions, in Section~\ref{sec:uniform}, use only $C$ or an extreme point of another linear program. With $C\le(1+\varepsilon)C^*$ this gives a $\rho(1+\varepsilon)$-approximation, and a $\rho$-approximation if the speeds are polynomially bounded. The \emph{integrality gap} of LP$(C)$ is the supremum of $\OPT/C^*$ over all instances of a setting.

\subsection{Extreme points and sparse schedules}

Let $x$ be an extreme point of LP$(C)$. A job $j$ is \emph{integral} if $x_{ij}=1$ for some machine $i$ and \emph{fractional} otherwise; $J_\fr$ denotes the set of fractional jobs. The \emph{support} of $j$ is $\supp(j)=\{i:x_{ij}>0\}$, and $G_\fr(x)$ is the bipartite graph on $J_\fr\cup M$ with an edge $\{i,j\}$ whenever $j\in J_\fr$ and $x_{ij}>0$. Every fractional job has degree at least $2$ in $G_\fr(x)$.

\begin{lem}[{\cite{LST90}; \cite[Proposition~2.3]{FMP23}}]\label{lem:pseudoforest}
Every connected component of $G_\fr(x)$ has at most as many edges as vertices. Hence every component contains at most one cycle.
\end{lem}
\begin{proof}
It suffices to prove the claim for the support graph of all jobs; deleting the integral jobs and their single edges keeps the inequality. Let $H$ be a component of the support graph with job set $J_H$, machine set $M_H$ and edge set $E_H$. All variables of LP$(C)$ that involve a vertex of $H$ are either in $E_H$ or zero. Consider the polytope $P_H$ of vectors $y\in\R^{E_H}_{\ge0}$ that satisfy the job equations of $J_H$ and the machine inequalities of $M_H$, restricted to the variables in $E_H$. The restriction $x|_H$ lies in $P_H$, and it is an extreme point of $P_H$: if $x|_H=\frac12(y^1+y^2)$ with $y^1\ne y^2$ in $P_H$, then extending $y^1,y^2$ by $x$ outside $H$ writes $x$ as the midpoint of two different feasible solutions. Hence $|E_H|$ linearly independent constraints of $P_H$ are tight at $x|_H$. No non-negativity constraint is tight, because $x$ is positive on $E_H$, and only $|J_H|+|M_H|$ other constraints exist. Therefore $|E_H|\le|J_H|+|M_H|$. A connected graph with at most as many edges as vertices contains at most one cycle.
\end{proof}

\begin{lem}\label{lem:orient}
The edges of $G_\fr(x)$ can be oriented so that every vertex has in-degree at most one. In a component that is a tree the \emph{root}, the unique vertex of in-degree zero, can be chosen arbitrarily; in a component with a cycle every vertex has in-degree one.
\end{lem}
\begin{proof}
Orient a tree away from a chosen root. In a component with a cycle, orient the cycle cyclically and all other edges away from the cycle.
\end{proof}

We fix such an orientation. For a fractional job $j$, the \emph{parent} $p(j)$ is the machine with an arc into $j$, if any, and the \emph{children} $T(j)$ are the machines with arcs from $j$. For a machine $i$, its \emph{parent job} $\pi(i)$ is the job with an arc into $i$, if any. Then $\supp(j)=T(j)\cup\{p(j)\}$ (without $p(j)$ if $j$ is a root), $T(j)\ne\emptyset$ because $j$ has degree at least two, and the sets $T(j)$, $j\in J_\fr$, are pairwise disjoint because every machine has in-degree at most one.

\begin{lem}[residual capacity]\label{lem:residual}
For a machine $i$ let $L_i=\sum_{j\text{ integral},\,x_{ij}=1}f_j(s_{ij})$. Then $L_i\le C-\sum_{j\in J_\fr}a_{ij}$.
\end{lem}
\begin{proof}
For an integral job with $x_{ij}=1$, Lemma~\ref{lem:coef}(c) gives $f_j(s_{ij})\le c_{ij}=a_{ij}$. Summing over these jobs gives $L_i\le\sum_{j\text{ integral},\,x_{ij}=1}a_{ij}$. The constraint of machine $i$ states $\sum_ja_{ij}\le C$; since all LP loads are nonnegative, the integral jobs with $x_{ij}=1$ have total LP load at most $C-\sum_{j\in J_\fr}a_{ij}$, which gives the claim.
\end{proof}

\begin{lem}[sparse schedules]\label{lem:sparse}
Suppose every integral job is assigned to its machine and every fractional job $j$ to a set $S_j$ that is either $\{p(j)\}$ or a nonempty subset of $T(j)$. Then there is a schedule with these sets whose makespan equals the maximum load.
\end{lem}
\begin{proof}
A job with $|S_j|\ge2$ uses only machines of $T(j)$, and these sets are pairwise disjoint; hence every machine belongs to at most one set $S_j$ with $|S_j|\ge2$. Start all such jobs at time~$0$; they do not overlap on any machine. Afterwards, every machine processes its remaining jobs, which occupy only this machine, one after another without idle time. Every machine is then busy without idle time from $0$ until its load, so its last job completes at a time equal to its load, and the makespan equals the maximum load.
\end{proof}

For a threshold $\beta\in(0,1]$, a \emph{$\beta$-threshold assignment} is an assignment as in Lemma~\ref{lem:sparse} in which a fractional job $j$ is assigned to $\{p(j)\}$ if and only if $j$ has a parent and $x_{p(j)j}\ge\beta$. Such jobs are \emph{up-jobs}; the other fractional jobs are \emph{down-jobs} and are assigned to nonempty subsets of their children.

\begin{lem}[load under a threshold assignment]\label{lem:threshold}
Let $\beta\in(0,1]$ and consider a $\beta$-threshold assignment. Let $i$ be a machine and $\pi=\pi(i)$ its parent job. Then
\[
\load_i\;\le\;\frac{C-a_{i\pi}}{\beta}\;+\;[\,i\in S_\pi\,]\;t_\pi(S_\pi),
\]
where $a_{i\pi}=0$ and the last term vanishes if $i$ has no parent job, and $[\,i\in S_\pi\,]$ is $1$ if $\pi$ is a down-job with $i\in S_\pi$ and $0$ otherwise. In particular, $\load_i\le C/\beta$ if $i$ receives no down-job.
\end{lem}
\begin{proof}
If $i$ has no parent job, put $a_{i\pi}=0$ and read every term involving $\pi$ below as zero.

\emph{Step 1: the jobs processed on $i$.} Let $j\ne\pi$ be a fractional job with $x_{ij}>0$. Then $i\in\supp(j)$, and $i\notin T(j)$ since the only arc into $i$ comes from $\pi$; hence $i=p(j)$. If such a $j$ is a down-job, it is not processed on $i$. The parent job $\pi$ is processed on $i$ only if it is a down-job with $i\in S_\pi$: if $\pi$ is an up-job, it goes to $p(\pi)$, and $p(\pi)\ne i$ because $i\in T(\pi)$. Let $U_i$ be the set of up-jobs with parent $i$. Thus the jobs processed on $i$ are the integral jobs with $x_{ij}=1$, the up-jobs in $U_i$, and possibly $\pi$, so
\[
\load_i=L_i+\sum_{j\in U_i}f_j(s_{ij})+[\,i\in S_\pi\,]\,t_\pi(S_\pi).
\tag{1}
\]

\emph{Step 2: the up-jobs.} Let $A=\sum_{j\in U_i}a_{ij}$. For $j\in U_i$ we have $x_{ij}\ge\beta$ by the definition of an up-job, so by Lemma~\ref{lem:coef}(c),
\[
f_j(s_{ij})\le c_{ij}=\frac{a_{ij}}{x_{ij}}\le\frac{a_{ij}}\beta,\qquad\text{hence}\qquad\sum_{j\in U_i}f_j(s_{ij})\le\frac A\beta.
\tag{2}
\]

\emph{Step 3: the integral jobs.} The jobs in $\{\pi\}\cup U_i$ are fractional and distinct ($\pi\notin U_i$, since the parent of $\pi$ is not $i$), and every other term $a_{ij}$ is nonnegative. Lemma~\ref{lem:residual} therefore gives
\[
L_i\le C-\sum_{j\in J_\fr}a_{ij}\le C-a_{i\pi}-A.
\tag{3}
\]
Since $L_i\ge0$, (3) also yields $A\le C-a_{i\pi}$.

\emph{Step 4: combining.} Inserting (2) and (3) into (1),
\[
\load_i\le(C-a_{i\pi}-A)+\frac A\beta+[\,i\in S_\pi\,]\,t_\pi(S_\pi)=(C-a_{i\pi})+\Bigl(\frac1\beta-1\Bigr)A+[\,i\in S_\pi\,]\,t_\pi(S_\pi).
\]
As $\beta\le1$, the coefficient $\frac1\beta-1$ is nonnegative, so $A\le C-a_{i\pi}$ gives $\bigl(\frac1\beta-1\bigr)A\le\bigl(\frac1\beta-1\bigr)(C-a_{i\pi})$, and
\[
\load_i\le(C-a_{i\pi})+\Bigl(\frac1\beta-1\Bigr)(C-a_{i\pi})+[\,i\in S_\pi\,]\,t_\pi(S_\pi)=\frac{C-a_{i\pi}}\beta+[\,i\in S_\pi\,]\,t_\pi(S_\pi).
\]
If $i$ receives no down-job, the last term is zero and $a_{i\pi}\ge0$, so $\load_i\le C/\beta$.
\end{proof}

For $\beta=1$ no fractional job is an up-job, and Lemma~\ref{lem:threshold} reads $\load_i\le C-a_{i\pi}+[\,i\in S_\pi\,]\,t_\pi(S_\pi)$.

\subsection{The configuration LP}

A set $S\subseteq M$ is a \emph{configuration} of job $j$ for $C$ if $\sigma_j(S)>0$ and $t_j(S)\le C$. Let $\mathcal S_j(C)$ denote the set of these configurations. The configuration LP CLP$(C)$ has a variable $\lambda_{j,S}\ge0$ for every job $j$ and every $S\in\mathcal S_j(C)$:
\begin{align*}
\textstyle\sum_{S\in\mathcal S_j(C)}\lambda_{j,S}&=1&&\text{for every job }j,\\
\textstyle\sum_j\sum_{S\in\mathcal S_j(C):\,i\in S}\lambda_{j,S}\,t_j(S)&\le C&&\text{for every machine }i,\\
\lambda&\ge0.
\end{align*}
Let $C^*_{\CLP}$ be the smallest $C$ for which CLP$(C)$ is feasible; it exists by the argument of Lemma~\ref{lem:Cstar}(c), because $\mathcal S_j(C)$ changes only at the values $t_j(S)$. We also call it the value of CLP.

\begin{lem}\label{lem:clp}
(a) If some schedule has makespan at most $C$, then CLP$(C)$ is feasible. (b) If CLP$(C)$ is feasible, then LP$(C)$ is feasible. Hence $C^*\le C^*_{\CLP}\le\OPT$, and the integrality gap of CLP$(C)$ is at most that of LP$(C)$ in every setting.
\end{lem}
\begin{proof}
(a) The sets of the schedule form an integral solution. (b) Let $\lambda$ be feasible. Every job has a configuration, so $\gamma_j(C)$ is finite. Put $x_{ij}=\sum_{S\ni i}\lambda_{j,S}\,s_{ij}/\sigma_j(S)$. Then $\sum_ix_{ij}=\sum_S\lambda_{j,S}=1$. For a configuration $S\ni i$, $\sigma_j(S)\ge s_{ij}$ and $\sigma_j(S)\ge\gamma_j$ (as $f_j(\sigma_j(S))\le C$), so $\sigma_j(S)\ge r_{ij}$ and, by (P2), $c_{ij}s_{ij}/\sigma_j(S)=f_j(r_{ij})r_{ij}/\sigma_j(S)\le t_j(S)$. Hence the LP load of every machine is at most its load in CLP$(C)$.
\end{proof}

\section{Restricted Assignment with Job-Dependent Speeds}\label{sec:restricted}

In this section $s_{ij}\in\{0,s_j\}$ for every job $j$; let $M_j=\{i:s_{ij}>0\}$. Fix $C$ for which LP$(C)$ is feasible, an extreme point $x$ and an orientation as in Lemma~\ref{lem:orient}. A job is \emph{fast} if $s_j\ge\gamma_j$ and \emph{slow} otherwise. By Lemma~\ref{lem:coef}, a fast job has the same coefficient $c_{ij}=f_j(s_j)=:p_j\le C$ on all machines of $M_j$, and a slow job has the same coefficient $c_{ij}=w_j/s_j=:c_j>C$ on all machines of $M_j$; for a slow job let $\nu_j=c_j/C>1$.

\begin{lem}\label{lem:slow-time}
A slow job $j$ processed on $k\ge1$ machines of $M_j$ takes time at most $C\max\{1,\nu_j/k\}$.
\end{lem}
\begin{proof}
By Lemma~\ref{lem:coef}(d) the time is at most $\max\{C,w_j/(ks_j)\}=\max\{C,c_j/k\}$.
\end{proof}

\textbf{Algorithm R.} Every integral job stays on its machine. A fractional fast job is assigned to one of its children (for instance, the child with the largest share). A fractional slow job is assigned to all of its children.

\begin{thm}\label{thm:restricted}
For restricted assignment with job-dependent speeds, Algorithm~R produces a schedule of makespan at most $2C$. Consequently there is a $2$-approximation algorithm, and the integrality gap of LP$(C)$ is $2$.
\end{thm}
\begin{proof}
Algorithm~R produces a $1$-threshold assignment, so by Lemma~\ref{lem:sparse} the makespan equals the maximum load, and by Lemma~\ref{lem:threshold} with $\beta=1$
\[
\load_i\le C-a_{i\pi}+[\,i\in S_\pi\,]\,t_\pi(S_\pi)
\]
for every machine $i$ with parent job $\pi$. If $i$ does not receive its parent job, $\load_i\le C$. Otherwise $j:=\pi$ is a fractional job and $i\in S_j\subseteq T(j)$.

\emph{Case 1: $j$ is fast.} Then $t_j(S_j)=p_j$ and $a_{ij}=p_jx_{ij}$, so $\load_i\le C-p_jx_{ij}+p_j=C+p_j(1-x_{ij})<2C$, because the processing time satisfies $p_j\le C$ and $x_{ij}>0$.

\emph{Case 2: $j$ is slow.} Let $k=|T(j)|\ge1$; then $S_j=T(j)$ and, by Lemma~\ref{lem:slow-time}, $t_j(S_j)\le C\max\{1,\nu_j/k\}$. Write $a_{ij}=c_jx_{ij}=\nu_jC\,x_{ij}$.
\begin{itemize}
\item If $\nu_j\le k$, then $t_j(S_j)\le C$ and $\load_i\le2C$.
\item If $\nu_j>k$: for every machine $i'\in\supp(j)$, the constraint of $i'$ gives $c_jx_{i'j}\le C$, that is, $x_{i'j}\le1/\nu_j$; this includes the parent $p(j)$. As $\supp(j)\subseteq T(j)\cup\{p(j)\}$ has at most $k+1$ machines, the machines other than $i$ carry at most $k/\nu_j$ of $j$, so $x_{ij}\ge1-k/\nu_j$. Therefore
\[
\load_i\le C-\nu_jC\Bigl(1-\frac k{\nu_j}\Bigr)+\frac{\nu_j}kC=C\Bigl(1+k-\nu_j+\frac{\nu_j}k\Bigr)=C\Bigl(2+(k-1)\Bigl(1-\frac{\nu_j}k\Bigr)\Bigr)\le2C,
\]
because $k\ge1$ and $\nu_j>k$.
\end{itemize}
\emph{Consequences.} Replacing $s_j$ by $1$ and $f_j$ by $\sigma\mapsto f_j(s_j\sigma)$ changes neither the processing time of any job on any set nor the properties (P1) and (P2). So for the algorithm we may assume $s_{ij}\in\{0,1\}$; then $\sum_j\sigma_j(M)\le nm$, the value $C^*$ can be computed exactly in polynomial time by Lemma~\ref{lem:Cstar}(c), and Algorithm~R with $C=C^*\le\OPT$ is a $2$-approximation. The integrality gap is at most $2$ by the first statement, and FMP~\cite[Theorem~5.3]{FMP23} gave instances with $s_{ij}\in\{0,1\}$ for which $\OPT/C^*$ tends to $2$.
\end{proof}

\begin{rem}\label{rem:restricted}
(1) For $s_{ij}\in\{0,1\}$, FMP assign every fractional job to all of its children, except that for $|T(j)|=2$ they choose the best of the three nonempty subsets of $T(j)$; bounding the integral load of a child by $C$ and the processing time of a job with $|T(j)|\ge3$ by $(|T(j)|+1)C/|T(j)|$ gives their ratio $7/3$~\cite[Section~3.3]{FMP23}. The proof of Theorem~\ref{thm:restricted} applies to their algorithm without change: a fast job on several children is not slower than on one, and for $|T(j)|=2$ the best subset is at least as good as $T(j)$. The improvement from $7/3$ to $2$ therefore comes from the analysis alone, namely from the term $-a_{i\pi}$ in Lemma~\ref{lem:residual}: a fractional job that is heavy on one of its children leaves room for itself on that child.

(2) If all $f_j$ are constant, the problem is the restricted assignment problem for $R\|C_{\max}$, which cannot be approximated within $3/2$ unless $\mathrm P=\mathrm{NP}$~\cite{LST90}. Proposition~\ref{prop:clp-two} shows that the configuration LP of Section~\ref{sec:clp} has integrality gap $2$ in this setting as well, so going below $2$ requires a relaxation stronger than both, for instance one that assigns sets of jobs to machines as in~\cite{Svensson12,JR17}.
\end{rem}

\section{Unrelated Speeds: the Integrality Gap is \texorpdfstring{$\alpha^*$}{alpha*}}\label{sec:unrelated}

\subsection{Threshold rounding and the constant \texorpdfstring{$\alpha^*$}{alpha*}}

For $\beta\in(0,1)$ let
\[
E_\beta=e^{1/\beta-1},\qquad\alpha(\beta)=\frac{E_\beta}{\beta(E_\beta-1)}.
\]

\begin{prop}\label{prop:alpha}
(a) The function $\alpha$ has a unique minimizer $\beta^*$ on $(0,1)$, and $\alpha^*:=\alpha(\beta^*)$ satisfies $\alpha^*=1+1/\beta^*=E_{\beta^*}$.
(b) $\alpha^*$ is the larger real root of $e^{\alpha-2}=\alpha$, that is, $\alpha^*=-W_{-1}(-e^{-2})\approx3.1461932206$, where $W_{-1}$ is the lower branch of the Lambert $W$ function~\cite{Corless96}, and $\beta^*=1/(\alpha^*-1)\approx0.4659412724$.
(c) $\alpha(1/2)=2e/(e-1)\approx3.163953$.
\end{prop}
\begin{proof}
(a) We have $\ln\alpha(\beta)=(1/\beta-1)-\ln\beta-\ln(E_\beta-1)$, and since $dE_\beta/d\beta=-E_\beta/\beta^2$,
\[
\frac{d}{d\beta}\ln\alpha(\beta)=-\frac1{\beta^2}-\frac1\beta+\frac{E_\beta}{\beta^2(E_\beta-1)}=\frac1{\beta^2(E_\beta-1)}-\frac1\beta=\frac1\beta\Bigl(\frac{y}{e^{y-1}-1}-1\Bigr),\qquad y=\frac1\beta.
\]
Let $k(y)=(e^{y-1}-1)/y$ for $y\ge1$. Then $k(1)=0$, $k(y)\to\infty$, and $k'(y)=(e^{y-1}(y-1)+1)/y^2>0$, so $k(y)=1$ has a unique solution $y^*>1$. The derivative of $\ln\alpha$ is negative for $y>y^*$ (small $\beta$) and positive for $y<y^*$, so $\beta^*=1/y^*$ is the unique minimizer. At $\beta^*$ we have $E_{\beta^*}-1=y^*=1/\beta^*$, hence $\alpha(\beta^*)=E_{\beta^*}/(\beta^*\cdot1/\beta^*)=E_{\beta^*}=1+1/\beta^*$.
(b) With $\alpha=1+y^*$ the equation $e^{y^*-1}=1+y^*$ becomes $e^{\alpha-2}=\alpha$, equivalently $(-\alpha)e^{-\alpha}=-e^{-2}$. Its real solutions are $\alpha=-W_0(-e^{-2})\approx0.1586$ and $\alpha=-W_{-1}(-e^{-2})$; only the second one corresponds to $y^*>1$.
(c) $E_{1/2}=e$.
\end{proof}

FMP report the values $\alpha^*\approx3.14619$ and $\beta^*\approx0.465941$ numerically~\cite[arXiv version, Remark~3.4]{FMP23}. We now describe their rounding with threshold $\beta$ and give a short proof of its guarantee, because the lower bound of the next subsections is designed to make both cases of this proof tight at the same time.

\textbf{Algorithm U$_\beta$.} Let $x$ be an extreme point of LP$(C)$ with an orientation.
\begin{enumerate}
\item Assign every integral job to its machine and every fractional job $j$ with a parent and $x_{p(j)j}\ge\beta$ to $p(j)$ (up-jobs).
\item For every machine $i$ let $\ell_i$ be the total LP load on $i$ of the integral jobs on $i$ and of the up-jobs with parent $i$.
\item For every down-job $j$, order its children as $i_1,\dots,i_k$ with $\ell_{i_1}\le\dots\le\ell_{i_k}$, and assign $j$ to the prefix $S=\{i_1,\dots,i_r\}$ that minimizes $V_j(S)=\max_{i\in S}\ell_i/\beta+t_j(S)$.
\end{enumerate}

\begin{thm}[{\cite[Theorem~A.2]{FMP23}}]\label{thm:upper}
For every $\beta\in(0,1)$, Algorithm U$_\beta$ produces a schedule of makespan at most $\max\{1+1/\beta,\alpha(\beta)\}\cdot C$. For $\beta=\beta^*$ the bound is $\alpha^*C$.
\end{thm}
\begin{proof}
The assignment is a $\beta$-threshold assignment, so Lemma~\ref{lem:sparse} applies. The jobs that are processed on a machine $i$ are the integral jobs on $i$, the up-jobs with parent $i$, and possibly the parent job of $i$ if it is a down-job. By Lemma~\ref{lem:coef}(c), an integral job takes at most its LP load $a_{ij}\le a_{ij}/\beta$ and an up-job at most $a_{ij}/x_{ij}\le a_{ij}/\beta$, so $\load_i\le\ell_i/\beta+[\,i\in S_\pi\,]\,t_\pi(S_\pi)$. If $i$ receives no down-job, $\load_i\le C/\beta$. Otherwise $\load_i\le V_j(S_j)$ for the down-job $j=\pi(i)$, and it suffices to show that some prefix $S$ of the children of $j$ has $V_j(S)\le\max\{1+1/\beta,\alpha(\beta)\}C$. We normalize $C=1$ and write $u_i=1-\ell_i$; the constraint of a child $i$ gives $\ell_i+a_{ij}\le1$, so $u_i\ge a_{ij}>0$.

\emph{Case A: some child of $j$ is $j$-fast.} Take the shortest prefix $S$ that contains a fast child. Then $\sigma_j(S)\ge\gamma_j$, so $t_j(S)\le1$, and $V_j(S)\le1/\beta+1$.

\emph{Case B: all children are $j$-slow.} For a slow child, $a_{ij}=w_jx_{ij}/s_{ij}$, so $s_{ij}=w_jx_{ij}/a_{ij}\ge w_jx_{ij}/u_i$. For $\theta\in(0,1]$ let $S(\theta)=\{i\in T(j):u_i\ge\theta\}$, which is a prefix, and $G(\theta)=\sum_{i\in S(\theta)}x_{ij}/u_i$. Then $\sigma_j(S(\theta))\ge w_jG(\theta)$ and, by Lemma~\ref{lem:coef}(d), $t_j(S(\theta))\le\max\{1,1/G(\theta)\}$ (with $1/0=\infty$). Every $i\in S(\theta)$ has $\ell_i\le1-\theta$, so
\[
V_j(S(\theta))\le\frac{1-\theta}\beta+\max\Bigl\{1,\frac1{G(\theta)}\Bigr\}.
\]
Let $\alpha=\alpha(\beta)$. If some $\theta\in(0,1]$ satisfies $(1-\theta)/\beta+1/G(\theta)\le\alpha$, then $V_j(S(\theta))\le\max\{1/\beta+1,\alpha\}$ and we are done. Suppose not. Since $\alpha=\frac{E_\beta}{E_\beta-1}\cdot\frac1\beta>\frac1\beta$, the number $\alpha-(1-\theta)/\beta$ is positive for every $\theta\in(0,1]$, and we get $G(\theta)<1/(\alpha-(1-\theta)/\beta)$ for all $\theta\in(0,1]$. Writing $u_i=\int_0^1[\theta\le u_i]\,d\theta$,
\[
\sum_{i\in T(j)}x_{ij}=\sum_{i\in T(j)}\frac{x_{ij}}{u_i}\,u_i=\int_0^1G(\theta)\,d\theta<\int_0^1\frac{d\theta}{\alpha-(1-\theta)/\beta}=\Bigl[\beta\ln\Bigl(\alpha-\frac{1-\theta}\beta\Bigr)\Bigr]_0^1=\beta\ln\frac{\alpha\beta}{\alpha\beta-1}.
\]
On the other hand, $\sum_{i\in T(j)}x_{ij}=1-x_{p(j)j}>1-\beta$ because $j$ is a down-job (the sum is $1$ if $j$ has no parent). Hence $(1-\beta)/\beta<\ln(\alpha\beta/(\alpha\beta-1))$, that is, $E_\beta(\alpha\beta-1)<\alpha\beta$, which is equivalent to $\alpha<E_\beta/(\beta(E_\beta-1))=\alpha(\beta)$, a contradiction. For $\beta=\beta^*$ both terms of the maximum equal $\alpha^*$ by Proposition~\ref{prop:alpha}(a).
\end{proof}

The proof has two tight cases: a machine that is fully loaded by up-jobs and receives a job of time $C$ (Case~A, the term $1+1/\beta$), and a down-job whose children leave exactly the capacity described by the integral (Case~B). The construction below realizes both cases simultaneously, which is why its limit is exactly the minimum of $\max\{1+1/\beta,\alpha(\beta)\}$.

\subsection{Gadgets}

Throughout the construction we fix an integer $K\ge1$, a rational target $T\in(2,\alpha^*)$ (from here on $T$ always denotes this target, not a set of children), and we show that LP$(1+1/K)$ is feasible while $\OPT\ge T$. We describe instances with rational speeds; Lemma~\ref{lem:integral} turns them into instances with integral speeds that have the same processing times and the same LP coefficients.

\begin{itemize}
\item A \emph{floor job} $F(\tau)$ with floor $\tau\in(0,1]$ has $f(\sigma)=\max\{1/\sigma,\tau\}$. It satisfies (P1) and (P2), since its work $\max\{1,\tau\sigma\}$ is non-decreasing. On a set that contains a machine of speed at least $1/\tau$ it takes exactly $\tau$; on a set of total speed $\sigma$ it takes at least $1/\sigma$.
\item A \emph{rigid job} $R(b)$ has positive speed on a single machine and $f\equiv b$.
\item The \emph{spread job} $\jhat=F(1)$ has speed $1$ on each of $K$ root machines and speed $0$ elsewhere; it takes time $1$ on every nonempty set of root machines.
\end{itemize}

\begin{lem}\label{lem:integral}
Let an instance consist of floor jobs and rigid jobs with rational speeds, and let $Q$ be a positive integer such that $Qs_{ij}$ is integral for all $i,j$. Replace every floor job $F(\tau)$ by the job with speeds $Qs_{ij}$ and $f(\sigma)=\max\{Q/\sigma,\tau\}$, and give every rigid job $R(b)$ speed $Q$ on its machine. Then, for every $C\ge1$: (i) every job has the same processing time on every set as before; (ii) the LP coefficient of a floor job $F(\tau)$ on a machine $i$ with (original) speed $s>0$ is $c_{ij}=\max\{1/s,\tau\}$; (iii) the LP coefficient of a rigid job $R(b)$ with $b\le C$ on its machine is $b$.
\end{lem}
\begin{proof}
(i) is immediate. (ii) Since $\tau\le1\le C$, $\gamma_j=\min\{q:Q/q\le C\}=\lceil Q/C\rceil\le Q$ and $w_j=\gamma_j\max\{Q/\gamma_j,\tau\}=\max\{Q,\tau\gamma_j\}=Q$. If $Qs\ge\gamma_j$, then $c_{ij}=f(Qs)=\max\{1/s,\tau\}$. If $Qs<\gamma_j\le Q$, then $s<1$, so $1/s>1\ge\tau$, and $c_{ij}=w_j/(Qs)=1/s=\max\{1/s,\tau\}$. (iii) Here $\gamma_j=1$ and $r_{ij}=Q$, so $c_{ij}=f(Q)\,Q/Q=b$.
\end{proof}

By Lemma~\ref{lem:integral}, a floor job with floor $\tau$ has coefficient $\tau$ on a machine of speed $1/\tau$, and coefficient $1/s$ on a machine of speed $s\le1$.

\textbf{Profiles.} Let $N\ge1$ and $0<\rho\le T-1$. Put $\theta_m=m/N$ and
\[
\sigma_m=\frac1{T-\rho(1-\theta_m)}\quad(m=1,\dots,N),\qquad\sigma_{N+1}=0,\qquad s_m=\sigma_m-\sigma_{m+1}.
\]
Since $\theta_m$ increases with $m$, $\sigma_1>\sigma_2>\dots>\sigma_N=1/T>0$, so $s_m>0$; and $\sigma_m\le\sigma_1\le1/(T-\rho)\le1$ because $\rho\le T-1$, so every speed satisfies $s_m\le\sigma_m\le1$. A \emph{profile} $P(\rho)$ for a floor job $j$ consists of $N$ machines with speeds $s_1,\dots,s_N$ for $j$, on which $j$ has the LP shares $x_{mj}=\theta_ms_m$. Machine $m$ is the machine of \emph{level} $\theta_m$; note $\sigma_m=\sum_{l\ge m}s_l$.

\begin{lem}\label{lem:profile}
Let $j=F(\tau)$ have the profile $P(\rho)$, possibly with all speeds multiplied by a factor $\lambda\in(0,1]$ and all shares $x_{mj}$ multiplied by $\lambda$.
\begin{enumerate}[label=(\alph*)]
\item The total share of $j$ on the profile is $\lambda\capac_N(\rho)$, where $\capac_N(\rho)=\frac1N\sum_{m=1}^N\sigma_m$.
\item The LP load of $j$ on the machine of level $\theta_m$ is $\theta_m$.
\item \textup{(Moving down is expensive.)} Consider a schedule in which, for every $m$, the machine of level $\theta_m$ processes other jobs for a total time of at least $\rho(1-\theta_m)$. If $S_j$ consists of profile machines only, then the makespan is at least $T$.
\item $\capac_N(\rho)\le\capac(\rho):=\frac1\rho\ln\frac T{T-\rho}\le\capac_N(\rho)+\frac{\rho}{NT(T-\rho)}$. This holds for every $\rho\in(0,T)$, with $\sigma_m$ and $\capac_N(\rho)$ defined by the same formulas.
\end{enumerate}
\end{lem}
\begin{proof}
(a) Since $s_m=\sigma_m-\sigma_{m+1}$, the total share is $\lambda\sum_{m=1}^N\theta_ms_m$, and
\[
\sum_{m=1}^N\theta_ms_m=\sum_{m=1}^N\theta_m\sigma_m-\sum_{m=1}^N\theta_m\sigma_{m+1}.
\]
We use summation by parts. Shifting the index in the second sum ($m\mapsto m-1$) gives $\sum_{m=2}^{N+1}\theta_{m-1}\sigma_m$. Its last term $\theta_N\sigma_{N+1}$ is zero because $\sigma_{N+1}=0$, and with $\theta_0=0$ we may add the term $\theta_0\sigma_1=0$ for $m=1$; hence $\sum_{m=1}^N\theta_m\sigma_{m+1}=\sum_{m=1}^N\theta_{m-1}\sigma_m$. Subtracting, and using $\theta_m-\theta_{m-1}=1/N$,
\[
\sum_{m=1}^N\theta_ms_m=\sum_{m=1}^N(\theta_m-\theta_{m-1})\sigma_m=\frac1N\sum_{m=1}^N\sigma_m.
\]

(b) The machine has speed $\lambda s_m\le1$ for $j$. By Lemma~\ref{lem:integral}(ii), the coefficient of $j$ on it is
\[
\max\Bigl\{\frac1{\lambda s_m},\tau\Bigr\}=\frac1{\lambda s_m}\qquad\Bigl(\text{as }\frac1{\lambda s_m}\ge1\ge\tau\Bigr),
\]
and the LP load is $\lambda\theta_ms_m/(\lambda s_m)=\theta_m$.

(c) Let $m_0$ be the smallest index of a machine in $S_j$. Every machine of $S_j$ has index at least $m_0$, and the machine of index $m$ has speed $\lambda s_m$ for $j$, so the total speed of $S_j$ is $\sigma_j(S_j)\le\lambda\sum_{m\ge m_0}s_m=\lambda\sigma_{m_0}\le\sigma_{m_0}$. As $j=F(\tau)$ takes time $\max\{1/\sigma,\tau\}\ge1/\sigma$ on a set of total speed $\sigma$, the processing time of $j$ is at least $1/\sigma_{m_0}=T-\rho(1-\theta_{m_0})$. By the hypothesis of (c), the machine of level $\theta_{m_0}$ processes other jobs for a total time at least $\rho(1-\theta_{m_0})$. Since this machine belongs to $S_j$ and a machine processes one job at a time, these jobs and $j$ occupy disjoint time intervals on it, so it is busy for a total time at least $\bigl(T-\rho(1-\theta_{m_0})\bigr)+\rho(1-\theta_{m_0})=T$, and its last job completes at time $T$ or later.

(d) Let $g(\theta)=1/(T-\rho+\rho\theta)$, a decreasing function on $[0,1]$. Then $\sigma_m=g(\theta_m)$, so $\capac_N(\rho)=\frac1N\sum_{m=1}^Ng(\theta_m)$ is the right Riemann sum of $g$, and $\int_0^1g(\theta)\,d\theta=\bigl[\frac1\rho\ln(T-\rho+\rho\theta)\bigr]_0^1=\frac1\rho\ln\frac T{T-\rho}=\capac(\rho)$. On $[\theta_{m-1},\theta_m]$ we have $g(\theta_m)\le g\le g(\theta_{m-1})$, so $\frac1Ng(\theta_m)\le\int_{\theta_{m-1}}^{\theta_m}g\le\frac1Ng(\theta_{m-1})$. Summing over $m$ gives $\capac_N(\rho)\le\capac(\rho)\le\capac_N(\rho)+\frac1N\bigl(g(0)-g(1)\bigr)$, and $g(0)-g(1)=\frac1{T-\rho}-\frac1T=\frac\rho{T(T-\rho)}$.
\end{proof}

\subsection{A warm-up: one level}\label{sec:one-level}

Before the general construction we describe its first level, which is the bottom level of Figure~\ref{fig:construction}. Let $T>2$ be rational and $N\ge1$, and suppose that
\[
z_1:=1-\capac_N(1)\le\frac1{T-1}.
\]
Take $K$ root machines, and put $x_0=1/(T-1)$ and $\lambda=(1-x_0)/\capac_N(1)$; the assumption is equivalent to $\lambda\le1$. On every root machine put $q_0=\lceil T-1\rceil$ floor jobs with floor $\tau_0=1/(q_0x_0)=(T-1)/q_0\le1$, speed $1/\tau_0$ on that root and share $x_0$ there. Each of them has its own profile $P(1)$, scaled by $\lambda$, with share $\lambda\theta_ms_m$ on its machine of level $\theta_m$, and the machine of level $\theta_m<1$ also carries a rigid job $R(1-\theta_m)$. Finally add the spread job $\jhat$ on the root machines with share $1/K$ on each.

Every floor job has total share $x_0+\lambda\capac_N(1)=1$ (Lemma~\ref{lem:profile}(a)). On a root machine each floor job has speed $1/\tau_0$, hence coefficient $\tau_0$, and $\jhat$ has speed $1$, hence coefficient $1$ (Lemma~\ref{lem:integral}(ii)); as $q_0\tau_0x_0=1$, a root machine has LP load $q_0\tau_0x_0+1/K=1+1/K$, and a profile machine has LP load $\theta_m+(1-\theta_m)=1$ (Lemma~\ref{lem:profile}(b)). Hence LP$(1+1/K)$ is feasible. Consider a schedule of makespan less than $T$. If a floor job used only its profile machines, Lemma~\ref{lem:profile}(c) with $\rho=1$ (the rigid jobs occupy the machine of level $\theta_m$ for $1-\theta_m$) would give makespan at least $T$; so every floor job uses its root; its set then has total speed at least $1/\tau_0$, so it takes exactly time $\tau_0$ and occupies the root for this time. The root that processes $\jhat$ then has load at least $q_0\tau_0+1=1/x_0+1=T$, a contradiction. Conversely, the schedule that keeps every floor job on its root and runs $\jhat$ on one root has makespan exactly $T$, since every profile machine carries only its rigid job. Therefore $\OPT=T$ and $\OPT/C^*\ge T/(1+1/K)$.

For which $T$ does the assumption hold? The function $\capac_N(1)=\frac1N\sum_{m=1}^N1/(T-1+\theta_m)$ decreases with $T$, so $1-\capac_N(1)-1/(T-1)$ increases with $T$; it is negative at $T=2$ and positive for large $T$. Hence the assumption holds exactly for $T\le T_1^{(N)}$, where $T_1^{(N)}$ is the unique solution of $1-\capac_N(1)=1/(T-1)$. Let $T_1$ be the solution of $1-\ln\frac T{T-1}=\frac1{T-1}$, the threshold of the continuous one-level construction ($N\to\infty$; the subscript counts levels, as for $T_2$ in Table~\ref{tab:levels}, while the superscript of $T_1^{(N)}$ is the number of profile machines), and note $\capac(1)=\ln\frac T{T-1}$. Since $\capac_N\le\capac$ (Lemma~\ref{lem:profile}(d)), $1-\capac_N(1)-\frac1{T-1}\ge1-\ln\frac T{T-1}-\frac1{T-1}$, and the right-hand side vanishes at $T=T_1$; as the left-hand side increases with $T$ and vanishes at $T_1^{(N)}$, we get $T_1^{(N)}\le T_1$, and $T_1^{(N)}\to T_1$ as $N\to\infty$ because $\capac_N\to\capac$ uniformly. Numerically
\[
T_1\approx2.794863\qquad(x_0=1/(T_1-1)\approx0.557146,\ q_0=2).
\]
Choosing a rational $T\le T_1^{(N)}$ close to $T_1^{(N)}$ and letting $K,N\to\infty$, the ratio $\OPT/C^*$ approaches $T_1>1+\varphi$. Two degenerate versions of this gadget explain the known constants. If a floor job has no parent at all ($x_0=0$), its profile must carry it completely, $\ln\frac T{T-1}=1$, which gives $T=e/(e-1)$, the structure of the hardness bound of FMP. If the profile consists of a single empty machine of level $1$ and speed $1/T$, its capacity is $1/T$, and $1+1/(1-1/T)=T$ gives $T=1+\varphi$, the integrality gap example of FMP; this is the case $N=1$, so $T_1^{(1)}=1+\varphi$, since $\capac_1(1)=\sigma_1=1/T$ turns $1-\capac_N(1)=\frac1{T-1}$ into $(T-1)^2=T$. The general construction replaces the rigid jobs by floor jobs of the next lower level.

\subsection{The recursion}

For $x>1/T$ let
\[
\Phi_T(x)=1-\capac(1/x)=1-x\ln\frac{Tx}{Tx-1},\qquad\Psi_N(x)=1-\capac_N(1/x).
\]
The argument $\rho=1/x$ has the following meaning. Consider a floor job $j'$ and the background of its profile machines, which consists of floor jobs of the next lower level. Such a background job has share $x$ on the profile machine, its parent, and is charged only $x$ times its floor there, but it occupies that machine for its full floor. So the background occupies the machine of level $\theta_m$ for $1/x$ times its LP load $1-\theta_m$, which is the hypothesis of Lemma~\ref{lem:profile}(c) with $\rho=1/x$. With the unscaled profile $P(1/x)$, the job $j'$ then has the total share $\capac_N(1/x)$ on its profile and needs the share $\Psi_N(x)=1-\capac_N(1/x)$ on its own parent; in the limit $N\to\infty$ this is $\Phi_T(x)$. Iterating from $x=z_0=1$ (rigid background) gives the sequence of Lemma~\ref{lem:levels}.

\begin{lem}\label{lem:recursion}
\begin{enumerate}[label=(\alph*)]
\item $\Phi_T$ and $\Psi_N$ are continuous on $(1/T,\infty)$, $\Phi_T$ is increasing and $\Psi_N$ is non-decreasing, and $0\le\Psi_N(x)-\Phi_T(x)\le\frac1{NT(Tx-1)}$.
\item For $x\in(1/T,1)$: $\Phi_T(x)=x$ if and only if $T=\alpha(x)$.
\item If $T<\alpha^*$, then $\Phi_T(x)<x$ for every $x\in(1/T,1]$.
\end{enumerate}
\end{lem}
\begin{proof}
(a) Each $\sigma_m=1/(T-\rho(1-\theta_m))$ is continuous and non-decreasing in $\rho\in(0,T)$, so their average $\capac_N(\rho)$ is continuous and non-decreasing, and $\capac(\rho)=\int_0^1d\theta/(T-\rho(1-\theta))$ is continuous and increasing, because its integrand increases strictly in $\rho$ for $\theta<1$. As $\rho=1/x$ decreases in $x$, the functions $\Phi_T(x)=1-\capac(1/x)$ and $\Psi_N(x)=1-\capac_N(1/x)$ have the stated monotonicity. The inequality is Lemma~\ref{lem:profile}(d) with $\rho=1/x$, since $\rho/(T(T-\rho))=1/(T(Tx-1))$.
(b) $\Phi_T(x)=x$ means $\frac{1-x}x=\ln\frac{Tx}{Tx-1}$, that is, $E_x=\frac{Tx}{Tx-1}$, which is equivalent to $Tx(E_x-1)=E_x$, that is, $T=\alpha(x)$.
(c) By (b) and $\alpha(x)\ge\alpha^*>T$, $\Phi_T$ has no fixed point in $(1/T,1)$. Moreover $\Phi_T(1)=1-\ln\frac T{T-1}<1$. If $\Phi_T(x_1)\ge x_1$ for some $x_1\in(1/T,1)$, the continuous function $\Phi_T(x)-x$ would have a zero in $[x_1,1)$.
\end{proof}

\begin{lem}\label{lem:levels}
Let $T\in(2,\alpha^*)$. There are integers $d\ge1$ and $N_0$ such that for every $N\ge N_0$ the sequence $z_0=1$, $z_\ell=\Psi_N(z_{\ell-1})$ satisfies $z_\ell\le1/(T-1)$ for some $\ell\le d$. If $d_N$ denotes the first such index, then $z_\ell>1/(T-1)$ for $0\le\ell<d_N$, so every $z_\ell$ with $\ell<d_N$ lies in the domain of $\Psi_N$.
\end{lem}
\begin{proof}
Consider first the sequence $\bar z_0=1$, $\bar z_\ell=\Phi_T(\bar z_{\ell-1})$. By Lemma~\ref{lem:recursion}(c), it decreases strictly as long as it stays in $(1/T,1]$. If $\bar z_\ell\ge1/(T-1)$ for all $\ell$, it would converge to a limit $\bar z\ge1/(T-1)>1/T$, which would be a fixed point of $\Phi_T$, contradicting Lemma~\ref{lem:recursion}(c). So there is a first index $d$ with $\bar z_d<1/(T-1)$, and $\bar z_\ell\ge1/(T-1)$ for $\ell<d$. (The continuous sequence is stopped at a strict inequality because the perturbation argument below needs it; the discrete sequence is stopped at the first $z_d\le1/(T-1)$, which suffices for the construction.) By induction, $z_\ell\ge\bar z_\ell$ as long as both are defined, since $z_\ell=\Psi_N(z_{\ell-1})\ge\Phi_T(z_{\ell-1})\ge\Phi_T(\bar z_{\ell-1})=\bar z_\ell$ by Lemma~\ref{lem:recursion}(a); so the discrete sequence stays in the domain up to index $d$. On the interval $[\min_{\ell<d}\bar z_\ell,1]$, $\Psi_N$ converges uniformly to $\Phi_T$ by Lemma~\ref{lem:recursion}(a); together with the continuity of $\Phi_T$ this gives $z_\ell\to\bar z_\ell$ for every $\ell\le d$ as $N\to\infty$. Since $\bar z_d<1/(T-1)$ strictly, $z_d<1/(T-1)$ for all large $N$.
\end{proof}

\subsection{The construction}\label{sec:construction}

Fix a rational $T\in(2,\alpha^*)$, an integer $K\ge1$ and $N\ge N_0$ as in Lemma~\ref{lem:levels}. Let $d=d_N$ and let $z_0=1,z_1,\dots,z_d$ be the sequence of Lemma~\ref{lem:levels}. For the levels $\ell=1,\dots,d$ put $\rho_\ell=1/z_{\ell-1}$; then $\rho_1=1$, and $\rho_\ell=1/z_{\ell-1}<T-1$ for $\ell\ge2$ because $z_{\ell-1}>1/(T-1)$ for $\ell-1<d$ (Lemma~\ref{lem:levels}), so the profiles $P(\rho_\ell)$ are defined. Define the root share $x_0$ and a scaling factor $\lambda$ by
\[
x_0=\frac1{T-1},\qquad\lambda=\frac{1-x_0}{\capac_N(\rho_d)}.
\]
Since $\capac_N(\rho_d)=1-z_d\ge1-1/(T-1)=1-x_0$ by the choice of $d$, we have $\lambda\le1$, and $x_0+\lambda\capac_N(\rho_d)=1$. (Parts (a) and (b) of Theorem~\ref{thm:construction} use only $\lambda\le1$ and $x_0\le1/(T-1)$, so every rational $x_0$ with $z_d\le x_0\le1/(T-1)$ can be used (note $z_d>0$, since $\sigma_m\le1$ for all $m$ and $\sigma_N=1/T<1$ give $\capac_N(\rho_d)<1$), with $\lambda=(1-x_0)/\capac_N(\rho_d)$; Table~\ref{tab:certificates} also lists instances with $x_0=z_d$ and $\lambda=1$. The choice $x_0=1/(T-1)$ makes the optimum exactly $T$ and keeps $q_0=\lceil T-1\rceil\le3$; parts (c) and (d) of Theorem~\ref{thm:construction} refer to this choice, and with $x_0=z_d$ the number $q_0=\lceil1/z_d\rceil$ can be larger.) For a level-$\ell$ job let its \emph{parent share} be $y_\ell=z_\ell$ if $\ell<d$ and $y_d=x_0$, and its \emph{scaling} be $\lambda_\ell=1$ if $\ell<d$ and $\lambda_d=\lambda$. Then $y_\ell+\lambda_\ell\capac_N(\rho_\ell)=1$ for every level, because $z_\ell=\Psi_N(z_{\ell-1})=1-\capac_N(\rho_\ell)$.

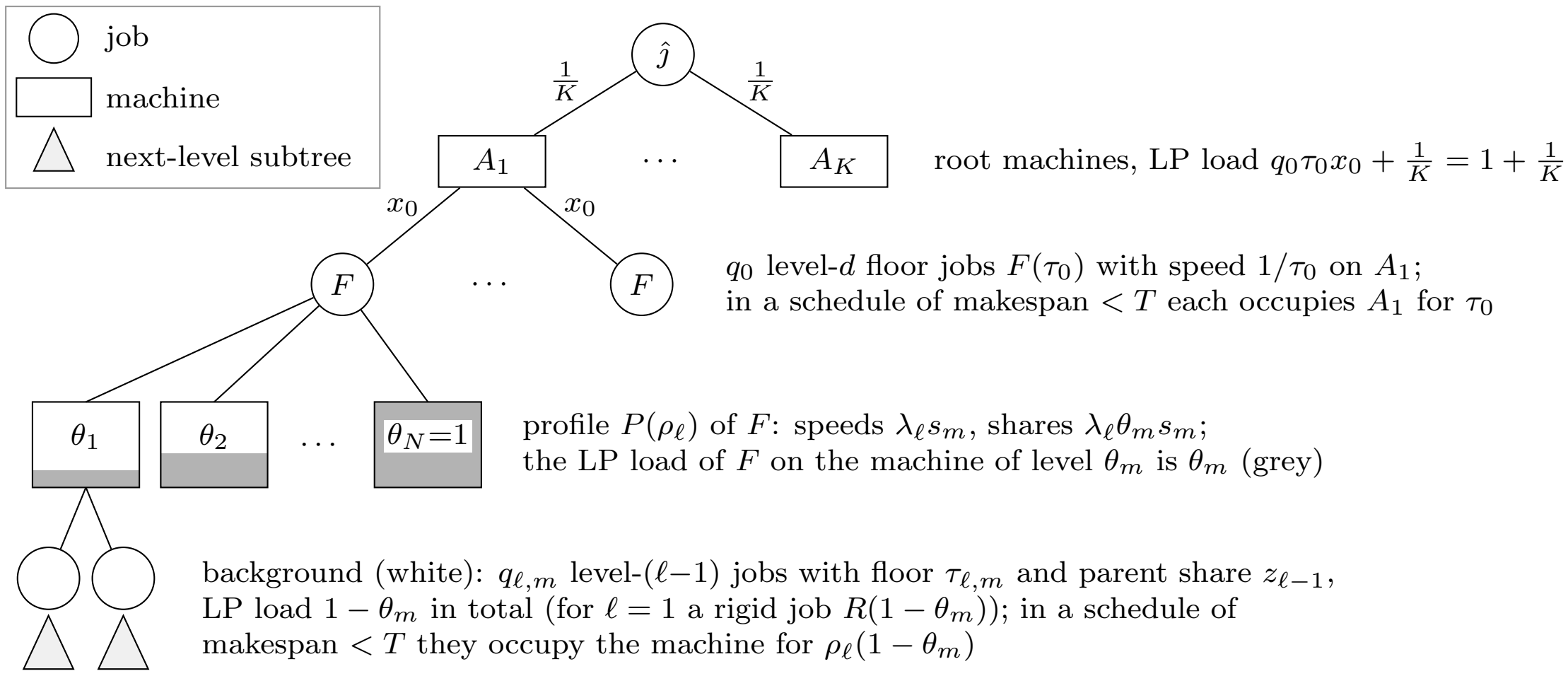
\begin{figure}[t]
\centering
\begin{tikzpicture}[x=1cm,y=1cm,
  mach/.style={draw, rectangle, minimum width=10mm, minimum height=4.8mm, font=\scriptsize, inner sep=1pt},
  job/.style={draw, circle, minimum size=5.8mm, font=\scriptsize, inner sep=0pt, fill=white},
  sub/.style={draw, isosceles triangle, isosceles triangle apex angle=50, shape border rotate=90, minimum height=5mm, inner sep=0pt, fill=black!6},
  lab/.style={font=\scriptsize}]
\node[job] (jh) at (0,0.15) {$\jhat$};
\node[mach] (A1) at (-1.6,-0.85) {$A_1$};
\node[lab] at (0,-0.85) {$\cdots$};
\node[mach] (AK) at (1.6,-0.85) {$A_K$};
\draw (jh) -- node[lab,above left,inner sep=0.5pt]{$\frac1K$} (A1);
\draw (jh) -- node[lab,above right,inner sep=0.5pt]{$\frac1K$} (AK);
\node[lab,anchor=west,align=left] at (2.4,-0.85) {root machines, LP load $q_0\tau_0x_0+\frac1K=1+\frac1K$};
\node[job] (F1) at (-3.0,-2.0) {$F$};
\node[lab] at (-1.6,-2.0) {$\cdots$};
\node[job] (Fq) at (-0.2,-2.0) {$F$};
\draw (A1) -- node[lab,pos=0.4,above left,inner sep=0.5pt]{$x_0$} (F1);
\draw (A1) -- node[lab,pos=0.4,above right,inner sep=0.5pt]{$x_0$} (Fq);
\node[lab,anchor=west,align=left] at (0.45,-2.0) {$q_0$ level-$d$ floor jobs $F(\tau_0)$ with speed $1/\tau_0$ on $A_1$;\\ in a schedule of makespan $<T$ each occupies $A_1$ for $\tau_0$};
\foreach \p/\xx/\t/\lab in {P1/-5.4/0.2/{\theta_1}, P2/-4.2/0.4/{\theta_2}, PN/-2.2/1.0/{\theta_N{=}1}} {
  \fill[black!30] (\xx-0.5,-3.9) rectangle (\xx+0.5,-3.9+0.8*\t);
  \draw (\xx-0.5,-3.9) rectangle (\xx+0.5,-3.1);
  \node[lab,fill=white,inner sep=0.8pt] at (\xx,-3.42) {$\lab$};
  \coordinate (\p) at (\xx,-3.1);
  \coordinate (\p b) at (\xx,-3.9);
  \draw (F1) -- (\p);
}
\node[lab] at (-3.2,-3.5) {$\cdots$};
\node[lab,anchor=west,align=left] at (-1.45,-3.5) {profile $P(\rho_\ell)$ of $F$: speeds $\lambda_\ell s_m$, shares $\lambda_\ell\theta_ms_m$;\\ the LP load of $F$ on the machine of level $\theta_m$ is $\theta_m$ (grey)};
\node[job] (c1) at (-5.75,-4.75) {};
\node[job] (c2) at (-5.05,-4.75) {};
\draw (P1b) -- (c1); \draw (P1b) -- (c2);
\node[sub] at (-5.75,-5.45) {};
\node[sub] at (-5.05,-5.45) {};
\node[lab,anchor=west,align=left] at (-4.45,-5.05) {background (white): $q_{\ell,m}$ level-$(\ell{-}1)$ jobs with floor $\tau_{\ell,m}$ and parent share $z_{\ell-1}$,\\ LP load $1-\theta_m$ in total (for $\ell=1$ a rigid job $R(1-\theta_m)$); in a schedule of\\ makespan $<T$ they occupy the machine for $\rho_\ell(1-\theta_m)$};
% legend
\node[job,minimum size=4.6mm] (lg1) at (-5.7,0.3) {};
\node[lab,anchor=west] at (-5.35,0.3) {job};
\node[mach,minimum width=7mm,minimum height=3.6mm] (lg2) at (-5.7,-0.25) {};
\node[lab,anchor=west] at (-5.35,-0.25) {machine};
\node[sub,minimum height=4mm] (lg3) at (-5.7,-0.82) {};
\node[lab,anchor=west] at (-5.35,-0.8) {next-level subtree};
\draw[black!40] (-6.15,0.6) rectangle (-2.65,-1.1);
\end{tikzpicture}
\caption{One branch of the instance $I(T,N,K)$: circles are jobs, boxes are machines, and triangles are subtrees of level-$(\ell-1)$ jobs, so the tree alternates between jobs and machines from the top down; edges carry LP shares, and a profile machine is drawn as a box of LP capacity~$1$. If a floor job $F$ of level $\ell$ avoided its parent, it would run on profile machines from some level $\theta_{m_0}$ on, take at least $T-\rho_\ell(1-\theta_{m_0})$, and find the machine of level $\theta_{m_0}$ busy for $\rho_\ell(1-\theta_{m_0})$ (Lemma~\ref{lem:profile}(c)).}
\label{fig:construction}
\end{figure}

A \emph{level-$\ell$ job with parent $i$ and floor $\tau$} consists of the following jobs and machines.
\begin{itemize}
\item A floor job $F(\tau)$ with speed $1/\tau$ on $i$ and share $y_\ell$ there.
\item Its profile: $N$ new machines with speeds $\lambda_\ell s_m$ for $P(\rho_\ell)$ and shares $\lambda_\ell\theta_ms_m$.
\item On the profile machine of level $\theta_m<1$, a \emph{background}: if $\ell=1$, a rigid job $R(1-\theta_m)$ on that machine; if $\ell\ge2$, the
\[
q_{\ell,m}=\Bigl\lceil\frac{1-\theta_m}{z_{\ell-1}}\Bigr\rceil
\]
level-$(\ell-1)$ jobs with parent this machine and floor $\tau_{\ell,m}=(1-\theta_m)/(q_{\ell,m}z_{\ell-1})$.
\end{itemize}
The instance $I(T,N,K)$ has $K$ root machines $A_1,\dots,A_K$. Every root machine is the parent of $q_0=\lceil1/x_0\rceil$ level-$d$ jobs with floor $\tau_0=1/(q_0x_0)$, and the spread job $\jhat$ has speed $1$ on every root machine. The rigid jobs have share $1$, and $\jhat$ has share $1/K$ on every root. All floors lie in $(0,1]$ because $q_{\ell,m}\ge(1-\theta_m)/z_{\ell-1}$ and $q_0\ge1/x_0$. The instance is finite because the recursion has depth $d$; it is a tree in which every machine is either a root machine or a profile machine of exactly one floor job. Figure~\ref{fig:construction} shows one branch.

\begin{thm}\label{thm:construction}
For every rational $T\in(2,\alpha^*)$, every integer $K\ge1$ and $N\ge N_0$, the instance $I(T,N,K)$, realized with integral speeds by Lemma~\ref{lem:integral}, satisfies: (a) LP$(1+1/K)$ is feasible; (b) $\OPT\ge T$; (c) $\OPT=T$; (d) it has at most $K(1+3(3N)^d)$ machines and at most $1+3K(3N)^d$ jobs. Hence $\OPT/C^*\ge T/(1+1/K)$.
\end{thm}
\begin{proof}
All speeds, shares and floors are rational because $T$ is rational and $\Psi_N$ maps rationals to rationals; Lemma~\ref{lem:integral} therefore applies and allows us to compute with the rational speeds.

(a) We check the solution described above for $C=1+1/K\ge1$. Every floor job of level $\ell$ has total share $y_\ell+\lambda_\ell\capac_N(\rho_\ell)=1$ by Lemma~\ref{lem:profile}(a); the rigid jobs and $\jhat$ have total share $1$. On a profile machine of level $\theta_m$ of a level-$\ell$ job $j$, the LP load of $j$ is $\theta_m$ (Lemma~\ref{lem:profile}(b)). The background contributes $1-\theta_m$: for $\ell=1$ the rigid job $R(1-\theta_m)$ has coefficient $1-\theta_m$ (Lemma~\ref{lem:integral}(iii)); for $\ell\ge2$, each of the $q_{\ell,m}$ background jobs has floor $\tau_{\ell,m}$ and speed $1/\tau_{\ell,m}$ on this machine, hence coefficient $\tau_{\ell,m}$, and share $z_{\ell-1}$, so together they contribute $q_{\ell,m}\tau_{\ell,m}z_{\ell-1}=1-\theta_m$. The machine of level $\theta_N=1$ has no background and carries only $j$. So every profile machine has LP load $1$. A root machine carries $q_0$ level-$d$ jobs with coefficient $\tau_0$ and share $x_0$, and $\jhat$ with coefficient $1$ and share $1/K$, so its LP load is $q_0\tau_0x_0+1/K=1+1/K$.

(b) Suppose that some schedule has makespan less than $T$. We show by induction on $\ell$ that the set of every level-$\ell$ floor job contains its parent machine. Since a floor job has positive speed only on its parent and on its profile, it suffices to exclude sets that consist of profile machines only.

For $\ell=1$, the profile machine of level $\theta_m$ processes the rigid job $R(1-\theta_m)$, which has positive speed only on this machine, for $1-\theta_m=\rho_1(1-\theta_m)$. By Lemma~\ref{lem:profile}(c) a level-$1$ job on profile machines only would force makespan at least $T$.

For $\ell\ge2$, the profile machine of level $\theta_m$ of a level-$\ell$ job is the parent of its $q_{\ell,m}$ background jobs of level $\ell-1$. By the induction hypothesis each of them uses this machine, on which it has speed $1/\tau_{\ell,m}$; its set therefore has total speed at least $1/\tau_{\ell,m}$, so it takes exactly time $\tau_{\ell,m}$ and occupies this machine for that time; together they occupy it for $q_{\ell,m}\tau_{\ell,m}=(1-\theta_m)/z_{\ell-1}=\rho_\ell(1-\theta_m)$. Lemma~\ref{lem:profile}(c) (with the factor $\lambda_\ell\le1$) again excludes sets of profile machines only.

Hence every level-$d$ job uses its root machine, on which it has speed $1/\tau_0$, and so occupies it for exactly time $\tau_0$, and every root machine is occupied by its level-$d$ jobs for $q_0\tau_0=1/x_0\ge T-1$. The spread job $\jhat$ runs on some root machines for time $1$, so some root machine has load at least $1+1/x_0\ge T$, a contradiction.

(c) Keep every floor job on its parent machine alone, where it takes exactly its floor, keep every rigid job on its machine, and run $\jhat$ on $A_1$. A root machine then has load $q_0\tau_0=1/x_0=T-1$, plus $1$ on $A_1$. A profile machine of level $\theta_m$ of a level-$\ell$ job with $\ell\ge2$ carries exactly its background, of total time $q_{\ell,m}\tau_{\ell,m}=(1-\theta_m)/z_{\ell-1}\le(T-1)(1-\theta_m)$, because $z_{\ell-1}>1/(T-1)$ for $\ell-1<d$ (Lemma~\ref{lem:levels}); a profile machine of a level-$1$ job carries its rigid job, of time $1-\theta_m<1$. So this schedule has makespan $T$, and (b) gives $\OPT=T$.

(d) Let $M_\ell$ and $J_\ell$ be the numbers of machines (without the parent) and of jobs of a level-$\ell$ job. As $(1-\theta_m)/z_{\ell-1}<T-1<3$, we have $q_{\ell,m}\le3$, and also $q_0=\lceil T-1\rceil\le3$. A level-$1$ job has $M_1=J_1=N$ (its floor job and $N-1$ rigid jobs), and $M_\ell\le N+3(N-1)M_{\ell-1}$, $J_\ell\le1+3(N-1)J_{\ell-1}$ for $\ell\ge2$; by induction $M_\ell,J_\ell\le(3N)^\ell$, since $N+3(N-1)(3N)^{\ell-1}\le(3N)^\ell$ for $\ell\ge2$. The instance has $K(1+q_0M_d)$ machines and $1+Kq_0J_d$ jobs.
\end{proof}

\begin{thm}\label{thm:main}
For unrelated speeds, the integrality gap of LP$(C)$ is exactly $\alpha^*=-W_{-1}(-e^{-2})\approx3.14619$. In particular, no algorithm whose guarantee is of the form $\text{makespan}\le\rho\,C$ for every $C$ with LP$(C)$ feasible can have $\rho<\alpha^*$.
\end{thm}
\begin{proof}
By Theorem~\ref{thm:construction}, $\OPT/C^*\ge T/(1+1/K)$ for every rational $T\in(2,\alpha^*)$ and every $K$, so the gap is at least $\alpha^*$. By Theorem~\ref{thm:upper} with $\beta=\beta^*$, $\OPT\le\alpha^*C$ whenever LP$(C)$ is feasible, so the gap is at most $\alpha^*$.
\end{proof}

\subsection{Explicit instances and the number of levels}\label{sec:explicit}

We built the instances $I(T,N,K)$ explicitly, both with $x_0=1/(T-1)$ as in Section~\ref{sec:construction} and with $x_0=z_d$, $\lambda=1$, and checked the LP solution of Theorem~\ref{thm:construction}(a) with exact rational arithmetic: for every job the shares sum to exactly $1$, every profile machine has LP load at most $1$, and the maximum LP load equals $1+1/K$, attained at the root machines. For $x_0=1/(T-1)$ we also checked that $\lambda\le1$, that the schedule of Theorem~\ref{thm:construction}(c) has makespan exactly $T$, and that the sizes obey Theorem~\ref{thm:construction}(d). For the smaller instances we computed $C^*$ with the LP solver HiGHS. Table~\ref{tab:certificates} lists the instances; the largest ones, for $T=3$, have four levels and $17{,}777$ machines ($x_0=1/(T-1)$) and $26{,}665$ machines ($x_0=z_d$). Table~\ref{tab:levels} shows how the number of levels of the continuous recursion ($N\to\infty$) grows as $T$ approaches $\alpha^*$; for finite $N$ the recursion may need more levels, since $\Psi_N\ge\Phi_T$ (Lemma~\ref{lem:recursion}(a)); in Table~\ref{tab:certificates} it needs one more level for $T=29/10$ with $N=4$ and for $T=3$ with $N=8$. For three one-level instances with $x_0=1/(T-1)$ and $K=1$ ($T=2.6$ with $N=2$, and $T=2.7$ with $N=2,3$; $\lambda=0.871$, $0.998$, $0.962$) we also computed $\OPT$ by enumerating all schedules; it equals $T$, as Theorem~\ref{thm:construction}(c) states. By Theorem~\ref{thm:construction}(d), the size of $I(T,N,K)$ is bounded for fixed $T$, $N$ and $K$, but since the number of levels grows as $T\to\alpha^*$ (Table~\ref{tab:levels}), so does the size.

\begin{table}[t]
\caption{Explicit instances $I(T,N,K)$ verified with exact rational arithmetic, with the root share $x_0=1/(T-1)$ of Section~\ref{sec:construction} and with $x_0=z_d$, $\lambda=1$. The column $C^*$ was computed by HiGHS (not for the largest instances). The optimum is exactly $T$ for $x_0=1/(T-1)$ (Theorem~\ref{thm:construction}(c); the schedule was checked) and at least $T$ for $x_0=z_d$.}
\label{tab:certificates}
\vspace{2mm}
\centering
\small
\begin{tabular}{ccccccccc}
\toprule
$T$ & $N$ & $K$ & levels $d$ & $x_0$ & machines & jobs & maximum LP load $=1+1/K$ & $C^*$ (HiGHS)\\
\midrule
$11/4$ & 5 & 1 & 1 & $4/7$ & 11 & 11 & $2$ & 1.529\\
$11/4$ & 5 & 10 & 1 & $4/7$ & 110 & 101 & $11/10$ & 1.053\\
$29/10$ & 6 & 1 & 2 & $10/19$ & 97 & 87 & $2$ & 1.392\\
$29/10$ & 6 & 4 & 2 & $10/19$ & 388 & 345 & $5/4$ & 1.098\\
$29/10$ & 4 & 1 & 3 & $10/19$ & 169 & 139 & $2$ & 1.372\\
$3$ & 8 & 1 & 4 & $1/2$ & 17{,}777 & 16{,}223 & $2$ & ---\\
\midrule
$11/4$ & 5 & 1 & 1 & $z_1$ & 11 & 11 & $2$ & 1.526\\
$11/4$ & 5 & 10 & 1 & $z_1$ & 110 & 101 & $11/10$ & 1.053\\
$29/10$ & 6 & 1 & 2 & $z_2$ & 97 & 87 & $2$ & 1.387\\
$29/10$ & 6 & 4 & 2 & $z_2$ & 388 & 345 & $5/4$ & 1.097\\
$29/10$ & 4 & 1 & 3 & $z_3$ & 169 & 139 & $2$ & 1.365\\
$3$ & 8 & 1 & 4 & $z_4$ & 26{,}665 & 24{,}334 & $2$ & ---\\
\bottomrule
\end{tabular}
\end{table}

\begin{table}[t]
\caption{Number of levels $d$ of the continuous recursion ($\bar z_\ell=\Phi_T(\bar z_{\ell-1})$, stopped at the first $\bar z_d<1/(T-1)$ as in the proof of Lemma~\ref{lem:levels}). Here $T_1\approx2.794863$ and $T_2\approx2.981243$ are the values of $T$ at which $\bar z_1$, respectively $\bar z_2$, equals $1/(T-1)$. The columns are in increasing order of $T$; note $\alpha^*-10^{-3}\approx3.14519<3.146<\alpha^*-10^{-4}\approx3.14609$.}
\label{tab:levels}
\vspace{2mm}
\centering
\small
\setlength{\tabcolsep}{3.2pt}
\begin{tabular}{lccccccccccc}
\toprule
$T$ & $<T_1$ & $[T_1,T_2)$ & $3$ & $3.1$ & $3.14$ & $3.145$ & $\alpha^*-10^{-3}$ & $3.146$ & $\alpha^*-10^{-4}$ & $\alpha^*-10^{-5}$ & $\alpha^*-10^{-6}$\\
\midrule
$d$ & 1 & 2 & 3 & 5 & 15 & 36 & 39 & 90 & 125 & 396 & 1253\\
\bottomrule
\end{tabular}
\end{table}

\begin{rem}
The number of levels grows like $(\alpha^*-T)^{-1/2}$: a least-squares fit of $\log d$ against $\log(\alpha^*-T)$ for the four entries $T=\alpha^*-10^{-k}$, $k=3,\dots,6$, of Table~\ref{tab:levels} has slope $-0.502$. This is the behavior of an iteration that passes a near fixed point: $\alpha(x)$ has a quadratic minimum at $x=\beta^*$, so near $\beta^*$ the step $x-\Phi_T(x)$ is of order $(\alpha^*-T)+(x-\beta^*)^2$, and crossing this bottleneck takes of the order of $(\alpha^*-T)^{-1/2}$ steps.
\end{rem}

\section{The Configuration LP}\label{sec:clp}

\subsection{Solving the configuration LP}

\begin{thm}\label{thm:clp-solve}
For every $\varepsilon>0$ there is an algorithm that, given $C$, either finds a solution of CLP$(C)$ in which every machine has load at most $(1+\varepsilon)C$ and only configurations for $C$ are used, or decides correctly that CLP$(C)$ is infeasible. Its running time is polynomial in the input size and $1/\varepsilon$.
\end{thm}
\begin{proof}
We may assume $\varepsilon<1$. If $\sigma_j(M)<\gamma_j(C)$ for some job $j$, then $\mathcal S_j(C)=\emptyset$ and CLP$(C)$ is infeasible; so we assume that every job has a configuration. For a job $j$ let $B_j\subseteq\R^M_{\ge0}$ be the convex hull of the vectors $t_j(S)\mathbf 1_S$, $S\in\mathcal S_j(C)$. CLP$(C)$ is feasible if and only if there are $b_j\in B_j$ with $\sum_jb_j\le C\mathbf 1$. Let $\lambda^*=\min\{\lambda:\sum_jb_j\le\lambda\mathbf 1,\ b_j\in B_j\}$; then CLP$(C)$ is feasible if and only if $\lambda^*\le C$. This is a min--max resource sharing problem with $m$ linear constraints over the convex set $B_1\times\dots\times B_n$. Since every job has positive processing times, $\lambda^*>0$, and $B_1\times\dots\times B_n$ is a nonempty convex compact set (a product of polytopes), so the problem is an instance of the general packing problem of Jansen and Zhang~\cite{JZ08} with $m$ nonnegative linear functions; this line of methods goes back to Grigoriadis and Khachiyan~\cite{GK94}. Their algorithm accesses the set only through an \emph{approximate block solver}: given a price vector $y\in\R^M_{\ge0}$ and a tolerance $\kappa$, it must return a point whose cost $\sum_iy_i(\cdot)_i$ is at most $c(1+\kappa)$ times the minimum cost over the set. For every $\varepsilon\in(0,1)$ the algorithm returns a point whose maximum load $\lambda'$ satisfies $\lambda'\le c(1+\varepsilon)\lambda^*$; it performs $O(m(\ln m+\varepsilon^{-2}\ln\varepsilon^{-1}))$ coordination steps, and only $O(m(\ln m+\varepsilon^{-2}))$ if $\ln c=O(\varepsilon)$~\cite[Theorems~1 and~2]{JZ08}. Each coordination step makes one call of the block solver with a tolerance $\kappa\ge\varepsilon/6$ and performs $O(m\ln\ln(m/\varepsilon))$ further operations. For a price vector $y\in\R^M_{\ge0}$ the block problem over $B_1\times\dots\times B_n$ decomposes into one problem per job: find $S\in\mathcal S_j(C)$ that minimizes $t_j(S)\,y(S)$, where $y(S)=\sum_{i\in S}y_i$. The method returns the vectors $b_j$ as explicit convex combinations of the block solutions it has computed, so every job receives at most one configuration per iteration, polynomially many in total. Below we give a block solver that, for every tolerance $\kappa\in(0,1]$, solves the block problem within a factor $1+\kappa$ in time polynomial in the input size and $1/\kappa$; hence $c=1$, and $O(m(\ln m+\varepsilon^{-2}))$ coordination steps suffice. We obtain $b_j\in B_j$ with $\sum_jb_j\le\lambda'\mathbf 1$ for a computed value $\lambda'\le(1+\varepsilon)\lambda^*$. If $\lambda'\le(1+\varepsilon)C$, this is a solution with load at most $(1+\varepsilon)C$ that uses only configurations for $C$; otherwise $\lambda^*\ge\lambda'/(1+\varepsilon)>C$, and CLP$(C)$ is infeasible.

It remains to give the block solver. For an integer $\sigma\le\sigma_j(M)$ let $K_j(\sigma)=\min\{y(S):\sigma_j(S)\ge\sigma\}$. We claim
\[
\min_{S\in\mathcal S_j(C)}t_j(S)\,y(S)=\min_{\sigma\in\Z,\ \gamma_j(C)\le\sigma\le\sigma_j(M)}f_j(\sigma)K_j(\sigma).
\]
For a configuration $S$, the integer $\sigma=\sigma_j(S)$ satisfies $\sigma\ge\gamma_j(C)$ and $K_j(\sigma)\le y(S)$, so the right-hand side is at most $t_j(S)y(S)$. Conversely, a set $S'$ attaining $K_j(\sigma)$ with $\sigma\ge\gamma_j(C)$ has $\sigma_j(S')\ge\sigma$, so $t_j(S')\le f_j(\sigma)\le C$ and $t_j(S')y(S')\le f_j(\sigma)K_j(\sigma)$.

Let $\kappa\in(0,1]$ be the requested tolerance, $\gamma=\gamma_j(C)$, $\delta=\kappa/4$ and $\bar\sigma=\max\{\gamma,\lceil1/\delta\rceil\}$. Restrict $\sigma$ to the grid of those integers that are at most $\sigma_j(M)$ and either lie in $[\gamma,\bar\sigma]$ or have the form $\lceil\bar\sigma(1+\delta)^k\rceil$ with $k\ge1$. The grid has $O(1/\delta+\log_{1+\delta}\sigma_j(M))$ points. For every integer $\sigma^\circ\in[\gamma,\sigma_j(M)]$, the largest grid point $\sigma'\le\sigma^\circ$ satisfies $\sigma^\circ/\sigma'\le1+2\delta$, because consecutive grid points above $\bar\sigma$ have ratio at most $1+\delta+1/\bar\sigma\le1+2\delta$. By (P2), $f_j(\sigma')\le(\sigma^\circ/\sigma')f_j(\sigma^\circ)\le(1+2\delta)f_j(\sigma^\circ)$, and $K_j(\sigma')\le K_j(\sigma^\circ)$. Finally, $K_j(\sigma')$ is a minimum-cost covering knapsack problem (item $i$ has cost $y_i$ and size $s_{ij}$, and the demand is $\sigma'$), which has a fully polynomial-time approximation scheme by the standard rounding of costs~\cite{KPP04}: if the items of cost $0$ cover the demand, take them; otherwise guess the most expensive item $i_0$ of an optimal solution ($m$ guesses), discard the more expensive items, round every cost up to a multiple of $\delta y_{i_0}/m$, and compute by dynamic programming, for each of the at most $m\lceil m/\delta\rceil+1$ rounded total costs, the largest total size. The cheapest rounded cost whose size is at least $\sigma'$ gives a set $S$ whose cost exceeds the optimum by at most $m\cdot\delta y_{i_0}/m\le\delta$ times the optimum. This set satisfies $\sigma_j(S)\ge\sigma'\ge\gamma$ exactly, so $S$ is a configuration and $t_j(S)\le f_j(\sigma')$. Altogether every per-job problem, and hence the block problem, is solved within a factor $(1+\delta)(1+2\delta)=1+\tfrac34\kappa+\tfrac18\kappa^2\le1+\kappa$.
\end{proof}

\subsection{Lower bounds and two families}

\begin{prop}\label{prop:clp-two}
Take $m$ machines of speed $1$ and $m+1$ jobs with $f\equiv1$. Then $C^*_{\CLP}=(m+1)/m$ and $\OPT=2$, so the ratio $\OPT/C^*_{\CLP}=2m/(m+1)$ tends to $2$ as $m\to\infty$. The instance belongs to all three settings. Consequently the integrality gap of CLP$(C)$ is at least $2$ in every setting; it equals $2$ for restricted assignment with job-dependent speeds and for uniform speeds, and it lies in $[2,\alpha^*]$ for unrelated speeds.
\end{prop}
\begin{proof}
For $C<1$ no job has a configuration. For $C\ge1$ every nonempty set is a configuration with time $1$, so a job $j$ contributes $\sum_S\lambda_{j,S}|S|\ge\sum_S\lambda_{j,S}=1$ to the total load of the $m$ machines; the total load is at least $m+1$, and some machine has load at least $(m+1)/m$; assigning every job to every single machine with $\lambda=1/m$ attains this. Every job takes time $1$ on every set, and by the pigeonhole principle every schedule processes two of the $m+1$ jobs on a common machine, so $\OPT\ge2$; putting two jobs on one machine and one job on each other machine gives $\OPT=2$. The upper bounds follow from Lemma~\ref{lem:clp}, Theorem~\ref{thm:restricted}, Corollary~\ref{coro:uniform} and Theorem~\ref{thm:upper}.
\end{proof}

For jobs with constant processing time functions, as in this instance, every set that contains a machine of positive speed is a configuration with the same time, and single machines dominate larger sets; so CLP$(C)$ becomes the assignment LP of Lenstra, Shmoys and Tardos~\cite{LST90} restricted to the pairs whose processing time is at most $C$, and the instance is the classical example showing that this LP has integrality gap~$2$. Proposition~\ref{prop:clp-two} only records that the configuration LP of the malleable model does not avoid it.

\begin{prop}\label{prop:clp-families}
(a) Consider the instances of FMP for the gap $1+\varphi$~\cite[Theorem~5.2]{FMP23} with $K\ge2$ groups, described in the proof, with a rational parameter $a\in[1,2]$ in place of $\varphi$. Then $C^*_{\CLP}=a+1/K$ and $\OPT=1+a$; hence $\OPT/C^*_{\CLP}\to\varphi$ as $a\to\varphi$ and $K\to\infty$.
(b) For the one-level instances of Section~\ref{sec:one-level} with $N\le K$ and a rational $T\in(2,T_1^{(N)}]$, $C^*_{\CLP}=T-1+1/K$ and $\OPT=T$. As $N,K\to\infty$ the ratio tends to $T/(T-1)$, which is $T_1/(T_1-1)\approx1.557$ for $T\to T_1$.
\end{prop}
\begin{proof}
(a) There are $K$ shared machines. Each of them carries two \emph{paired} jobs $F(a/2)$ with speed $2/a$ on it; each paired job also has a private machine of speed $1/(1+a)$; and $\jhat=F(1)$ has speed $1$ on every shared machine and speed $0$ elsewhere. For $a=\varphi$ these are the instances of FMP, whose speeds $2/\varphi$ and $2-\varphi=1/(1+\varphi)$ are irrational; for rational $a$, Lemma~\ref{lem:integral} gives integral speeds with the same processing times. Since $\jhat$ takes at least $1$ on every set, only $C\ge1$ matters. Let $1\le C<1+a$. The private machine alone takes $1+a$, so every configuration of a paired job contains its shared machine and takes $a/2$ there. Every configuration of $\jhat$ takes time $1$ on each of its machines, so $\jhat$ contributes at least $1$ to the total load of the shared machines. The total load of the shared machines is therefore at least $Ka+1$, and some shared machine has load at least $a+1/K$. Assigning the paired jobs to their shared machines and $\jhat$ with $\lambda=1/K$ to every single shared machine attains $a+1/K<1+a$. In a schedule, $\jhat$ occupies some shared machine for time $1$; if both paired jobs of this machine use it, its load is at least $1+a$, and otherwise one of them runs on its private machine alone and takes $1+a$. Keeping all paired jobs on their shared machines and running $\jhat$ on one of them gives $1+a$. Hence $\OPT=1+a$, and $(1+a)/(a+1/K)\to(1+\varphi)/\varphi=\varphi$.
(b) A configuration of a floor job that uses only profile machines has total speed at most $\lambda\sigma_1\le1/(T-1+1/N)$ and hence time at least $T-1+1/N\ge T-1+1/K$. For $C<T-1+1/K$, every configuration of a floor job therefore contains its root and takes $\tau_0$ there, and as in (a) some root has load at least $q_0\tau_0+1/K=1/x_0+1/K=T-1+1/K$. Assigning the floor jobs to their roots and $\jhat$ uniformly attains this value; the profile machines then carry only their rigid jobs, of time at most $1$. Finally $\OPT=T$ by Section~\ref{sec:one-level}.
\end{proof}

\subsection{The recursive family}

\begin{prop}\label{prop:clp-recursive}
Let $T\in(T_1,\alpha^*)$ be rational, $K\ge1$, $N\ge N_0$, and let $I=I(T,N,K)$ be the instance of Theorem~\ref{thm:construction}. Then $I$ has at least two levels, $\OPT(I)=T$, and
\[
C^*_{\CLP}(I)\ge\min\Bigl\{T-1+\frac1N,\ \frac{1-1/N}{z_1}\Bigr\},\qquad z_1=\Psi_N(1).
\]
Consequently, for every $K$,
\[
\limsup_{N\to\infty}\frac{\OPT(I)}{C^*_{\CLP}(I)}\le T\Bigl(1-\ln\frac T{T-1}\Bigr)<\alpha^*\bigl(1-\ln(1+\beta^*)\bigr)\approx1.942782.
\]
\end{prop}
\begin{proof}
We have $z_1=\Psi_N(1)\ge\Phi_T(1)=1-\ln\frac T{T-1}$. The right-hand side increases with $T$ and $\frac1{T-1}$ decreases, and they are equal at $T=T_1$; hence $z_1>1/(T-1)$ for $T>T_1$, and the recursion does not stop at level $1$.

Let $C$ be smaller than the minimum. A level-$1$ job has scaling $1$ and profile $P(1)$, so a configuration of profile machines only has total speed at most $\sigma_1=1/(T-1+1/N)$ and time at least $T-1+1/N>C$. Hence every configuration of a level-$1$ job contains its parent and takes exactly its floor there. Consider the profile machine of level $1/N$ of any level-$2$ job; here $N\ge2$, because for $N=1$ the sequence of Lemma~\ref{lem:levels} is constant, $z_\ell=1-1/T>1/(T-1)$ for $T>1+\varphi$. It is the parent of $q=\lceil(1-1/N)/z_1\rceil$ level-$1$ jobs with floor $\tau=(1-1/N)/(qz_1)$, and each of them contributes exactly $\tau$ to its load. So its load is at least $q\tau=(1-1/N)/z_1>C$, and CLP$(C)$ is infeasible.

For the limit, $\OPT=T$ by Theorem~\ref{thm:construction}(c). As $N\to\infty$, $z_1\to\Phi_T(1)$ by Lemma~\ref{lem:recursion}(a). For $T>T_1$ we have $T-1>1/\Phi_T(1)$, so the lower bound on $C^*_{\CLP}$ tends to $1/\Phi_T(1)$, and the ratio is asymptotically at most $T\Phi_T(1)=T(1-\ln\frac T{T-1})$. With $u=1/(T-1)$ we have $\frac T{T-1}=1+u$ and $\frac{d}{dT}\ln\frac T{T-1}=\frac1T-\frac1{T-1}=-\frac1{T(T-1)}$, so the derivative of $T(1-\ln\frac T{T-1})$ is $1-\ln(1+u)+\frac1{T-1}=1+u-\ln(1+u)\ge1$ (as $\ln(1+u)\le u$), so it increases with $T$; at $T=\alpha^*$ we have $\frac{\alpha^*}{\alpha^*-1}=1+\beta^*$. At $T=T_1$ its value is $T_1\Phi_{T_1}(1)=T_1/(T_1-1)\approx1.557$, the value of Proposition~\ref{prop:clp-families}(b).
\end{proof}

For the two-level instance with $T=29/10$ and $N=6$ of Table~\ref{tab:certificates} we solved the configuration LP directly: its value is $1.741$ for $K=4$ and $1.801$ for $K=1$, above the bound $1.408$ of Proposition~\ref{prop:clp-recursive}; the rounding of FMP produces makespan $2.9=T$ on both instances, so $\OPT=2.9$ and $\OPT/C^*_{\CLP}$ is $1.666$ and $1.610$. These instances use $x_0=z_d$ instead of $1/(T-1)$; their ratios are below the asymptotic bound $T(1-\ln\frac T{T-1})\approx1.674$ for $T=2.9$.

\subsection{Discussion}

LP$(C)$ charges a job on a machine only its share times its processing time there; a job with share $z$ on a parent with floor $\tau$ is charged $z\tau$ but occupies the parent for $\tau$ whenever it uses it. The recursion of Section~\ref{sec:construction} lets every level pay for the cheap charge of the level below, and the discrepancy accumulates up to $\alpha^*$. The configuration LP charges every configuration its actual time on each of its machines. A bottom-level job of the construction can avoid occupying its parent only on a set of machines on which it takes longer than $C$; such a set is not a configuration for $C$, so the recursion cannot start. Determining the integrality gap of CLP$(C)$ for unrelated speeds, and rounding its solutions, remain open; note that extreme points of CLP$(C)$ do not have the pseudoforest structure of Lemma~\ref{lem:pseudoforest}.

\section{Uniform Speeds}\label{sec:uniform}

In this section $s_{ij}=s_i$ for all jobs, and we write $s_i$ for the speed of machine $i$. We assume $s_i\ge1$ for every machine, because a machine of speed $0$ cannot process any job. FMP proved that LP$(C)$ has extreme points with the following structure.

\begin{prop}[{\cite[Proposition~3.9]{FMP23}}]\label{prop:39}
If LP$(C)$ is feasible, it has an extreme point at which every job $j$ has at most one $j$-slow machine in its support that is shared with another job, and this machine is the slowest machine in the support of $j$.
\end{prop}

For a fractional job $j$ at such an extreme point, we call the $j$-slow children that carry no other job the \emph{dedicated} children $D_j$, the other $j$-slow children the \emph{shared} slow children $\Sh_j$ (at most one), and the $j$-fast children the \emph{fast} children.

\subsection{The rounding of FMP and a tight example}

The rounding of FMP~\cite[Section~3.4]{FMP23} works on an extreme point as in Proposition~\ref{prop:39}: a fractional job $j$ with $x_{p(j)j}\ge1/2$ goes to its parent; otherwise (a) if it has a fast child it goes to one of them, (b) else if $\sigma(D_j)\ge w_j/(3C)$ it goes to $D_j$, and (c) else it goes to $D_j\cup\Sh_j$. FMP show that every machine has load at most $3C$. In terms of Lemma~\ref{lem:threshold} with $\beta=1/2$: a machine can carry up-jobs and integral jobs of total time up to $2(C-a_{i\pi})$ and, in addition, its parent job; FMP show that the total is at most $3C$ in each of the cases (a)--(c). Theorem~\ref{thm:support-upper} below, with $\beta=1/2$, contains a short proof.

\begin{thm}\label{thm:fmp-tight}
For every $\varepsilon\in(0,1/3]$ there is an instance with uniform speeds, an extreme point of LP$(1)$ with the structure of Proposition~\ref{prop:39} and an orientation, such that $C^*=\OPT=1$ and the rounding of FMP produces a schedule of makespan $3-2\varepsilon$. Hence the ratio $3$ is tight for that rounding.
\end{thm}
\begin{proof}
Take machines $q$ (speed $2$), $p$ (speed $3$) and $d_1,d_2,e$ (speed $1$), the floor jobs $j_0$ with $f(\sigma)=\max\{2/\sigma,1\}$ and $k_1,k_2$ with $f(\sigma)=\max\{2/\sigma,1-\varepsilon\}$, and a job $I$ with $f\equiv\frac12+\varepsilon$. At $C=1$ the three floor jobs have $\gamma=2$ and $w=2$; the machines $p,q$ are fast and $d_1,d_2,e$ are slow for them, with coefficient $2$ on the slow machines (Lemma~\ref{lem:coef}).

\emph{The extreme point.} Let $x_{qj_0}=\frac12-\varepsilon$, $x_{pj_0}=\varepsilon$, $x_{ej_0}=\frac12$, $x_{pk_i}=x_{d_ik_i}=\frac12$ ($i=1,2$) and $x_{qI}=1$. The LP loads are: on $q$, $(\frac12-\varepsilon)\cdot1+(\frac12+\varepsilon)=1$; on $p$, $\varepsilon\cdot f_{j_0}(3)+2\cdot\frac12f_{k_i}(3)=\varepsilon+(1-\varepsilon)=1$; on $d_1,d_2,e$, $2\cdot\frac12=1$. The support graph is a tree with $9$ vertices and $8$ edges, all $9$ constraints are tight, and the $8$ supported columns are linearly independent (one can solve for the variables from the leaves inward), so $x$ is an extreme point. Every slow machine in a support is dedicated, so the structure of Proposition~\ref{prop:39} holds.

\emph{The rounding.} Root the tree at $q$. Then $p(j_0)=q$ with share $\frac12-\varepsilon<\frac12$, $T(j_0)=\{p,e\}$, and $p(k_i)=p$ with share $\frac12$. The rule sends $k_1,k_2$ to $p$ (each takes $f(3)=1-\varepsilon$), and $j_0$ to its only fast child $p$ (time $f(3)=1$). Machine $p$ has load $3-2\varepsilon$.

\emph{The optimum.} $C^*=1$ because $j_0$ takes at least $1$ on every set. The schedule $k_1\mapsto\{p\}$, $k_2\mapsto\{d_1,d_2\}$, $j_0\mapsto\{q\}$, $I\mapsto\{e\}$ has makespan $1$.
\end{proof}

On this instance the best support rounding (Definition~\ref{def:support}) keeps $k_1,k_2$ on $p$ and sends $j_0$ to its parent $q$, where it meets $I$; its value is $\max\{2-2\varepsilon,\frac32+\varepsilon\}$, which equals $2-2\varepsilon$ for $\varepsilon\le1/6$. No support rounding does better: if $k_1$ or $k_2$ runs on its dedicated machine alone it takes $2$; otherwise both occupy $p$ for $1-\varepsilon$ each, $j_0$ cannot use $p$ as well (it takes at least $1$), and on a subset of $\{q,e\}$ it takes $2$ on $e$ alone and otherwise occupies $q$ for $1$, next to $I$. The optimal schedule runs $k_2$ on $\{d_1,d_2\}$, which is outside the support of $k_2$.

\subsection{Wide jobs}

A job $j$ is \emph{wide} for $C$ if it cannot complete within $C$ on the fastest machine alone, that is, $f_j(s_1)>C$ where $s_1\ge s_2\ge\dots\ge s_m$; equivalently $\gamma_j(C)>s_1$.

\begin{prop}\label{prop:wide}
Let all jobs be wide for $C$, with finite $\gamma_j=\gamma_j(C)$ (otherwise LP$(C)$ is infeasible by definition). Then LP$(C)$ is feasible if and only if $\sum_jw_j\le C\sum_is_i$, and in this case the following algorithm produces a schedule of makespan at most $2C$. Place the machines as consecutive intervals of lengths $s_1,\dots,s_m$ on the line $[0,\sum_is_i)$, and the jobs, in any order $j_1,\dots,j_n$, as consecutive intervals of lengths $g_{j_1},\dots,g_{j_n}$ starting at $0$. Assign every job to all machines whose interval meets the interior of its interval. Process the odd-numbered jobs in $[0,C)$ and the even-numbered jobs in $[C,2C)$. The factor $2$ is tight for this algorithm and for LP$(C)$.
\end{prop}
\begin{proof}
All machines are $j$-slow for every job, so $c_{ij}=w_j/s_i$. If $\sum_jw_j\le C\sum_is_i$, then $x_{ij}=s_i/\sum_{i'}s_{i'}$ gives machine $i$ the LP load $\sum_jw_j/\sum_{i'}s_{i'}\le C$. Conversely, multiplying the constraint of machine $i$ by $s_i$ and summing over $i$ gives $\sum_jw_j\sum_ix_{ij}=\sum_jw_j\le C\sum_is_i$.

The job intervals end at $\sum_jg_j=\sum_jw_j/C\le\sum_is_i$, so they lie in $[0,\sum_is_i)$, and the machines assigned to a job $j$ cover its interval; hence the total speed satisfies $\sigma(S_j)\ge g_j$, and $t_j(S_j)\le C$ by Lemma~\ref{lem:coef}(e). If the interval of a machine $i$ met the interiors of three job intervals, the middle one would lie inside the interval of $i$, so its length would satisfy $g_j\le s_i\le s_1$; but wide jobs have $\gamma_j\ge s_1+1$ and hence $g_j>\gamma_j-1\ge s_1$. So every machine is assigned to at most two jobs, and they are consecutive in the order, hence of different parity. Jobs of the same parity therefore use disjoint machine sets and fit into one phase of length $C$.

For tightness let $k\ge2$ and take $2k$ machines of speed $1$ and $k+1$ jobs with $f(\sigma)=\max\{2/\sigma,1\}$. For $C\in[1+1/k,2)$ every job is wide with $\gamma=2$ and $w=2$, and $\sum_jw_j=2k+2\le2kC$. But $\OPT=2$: one job per machine gives makespan $2$, and in a schedule of makespan below $2$, every job uses at least two machines and takes at least $1$, so no machine can process two jobs, and $k+1$ jobs need $2k+2>2k$ machines.
\end{proof}

The proposition shows that the part of LP$(C)$ in which every job is slow everywhere behaves like a fluid and is not an obstacle; the difficulty of uniform speeds lies in jobs with both fast and slow shares, as in Theorem~\ref{thm:fmp-tight}. Proposition~\ref{prop:wide} is stated for a fixed $C$; the following corollary turns it into an algorithm.

\begin{coro}\label{coro:wide}
Let $C_0=\max_jf_j(\sigma_j(M))$ and let $C_w$ be the smallest $C\ge C_0$ with $\sum_jw_j(C)\le C\sum_is_i$. If every job is wide for $C_w$, then $C_w=C^*$, and the algorithm of Proposition~\ref{prop:wide} with $C=C_w$ produces a schedule of makespan at most $2C^*\le2\,\OPT$.
\end{coro}
\begin{proof}
For $C\ge C_0$ every $\gamma_j(C)\le\sigma_j(M)$ is finite. The function $w_j(C)=\gamma_j(C)f_j(\gamma_j(C))$ is non-increasing in $C$ by (P2), so the work condition holds exactly for $C\ge C_w$; like $\gamma_j$, $w_j$ is constant between consecutive values $f_j(q)$, so $C_w$ can be computed as $C^*$ in Lemma~\ref{lem:Cstar}(c). By Proposition~\ref{prop:wide}, LP$(C_w)$ is feasible, so $C^*\le C_w$. Conversely, $C^*\ge C_0$ by Lemma~\ref{lem:Cstar}(b), and if $C^*<C_w$, then $\gamma_j(C^*)\ge\gamma_j(C_w)>s_1$, so every job is wide for $C^*$ as well, and Proposition~\ref{prop:wide} applied to the feasible LP$(C^*)$ gives the work condition at $C^*$, contradicting the minimality of $C_w$.
\end{proof}

\textbf{The work bound.} The computation in the proof of Proposition~\ref{prop:wide} gives a lower bound for all uniform instances. For every pair, $c_{ij}s_i\ge w_j$: with equality on a $j$-slow machine (Lemma~\ref{lem:coef}(b)), and by (P2) on a $j$-fast machine, where $c_{ij}s_i=s_if_j(s_i)\ge\gamma_jf_j(\gamma_j)$ (Lemma~\ref{lem:coef}(a)). Multiplying the constraint of machine $i$ by $s_i$ and adding therefore shows that LP$(C)$ is infeasible whenever $\sum_jw_j(C)>C\sum_is_i$. Example~\ref{exa:bad} uses this bound to certify its value of $C^*$.

\subsection{Support roundings on adversarial extreme points}

\begin{defs}\label{def:support}
A \emph{support rounding} of an extreme point $x$ assigns every integral job to its machine and every fractional job $j$ to a nonempty subset of $\supp(j)$. Its \emph{value} is the maximum load; it is \emph{sparse} if every machine belongs to at most one set with two or more machines (then a schedule with makespan equal to the value exists, as in Lemma~\ref{lem:sparse}).
\end{defs}

All roundings of FMP, Algorithm~R and the rounding of Section~\ref{sec:golden} are sparse support roundings. FMP's rounding uses the threshold $1/2$, and Theorem~\ref{thm:fmp-tight} shows that it can lose the factor $3$. A natural conjecture is that a better choice within the support always achieves $2C$, matching the lower bound $2$ on the integrality gap. The following family refutes it on particular extreme points. Section~\ref{sec:support-factor} determines the best factor within the support, and Section~\ref{sec:two-approx} reaches $2C$ by leaving the support.

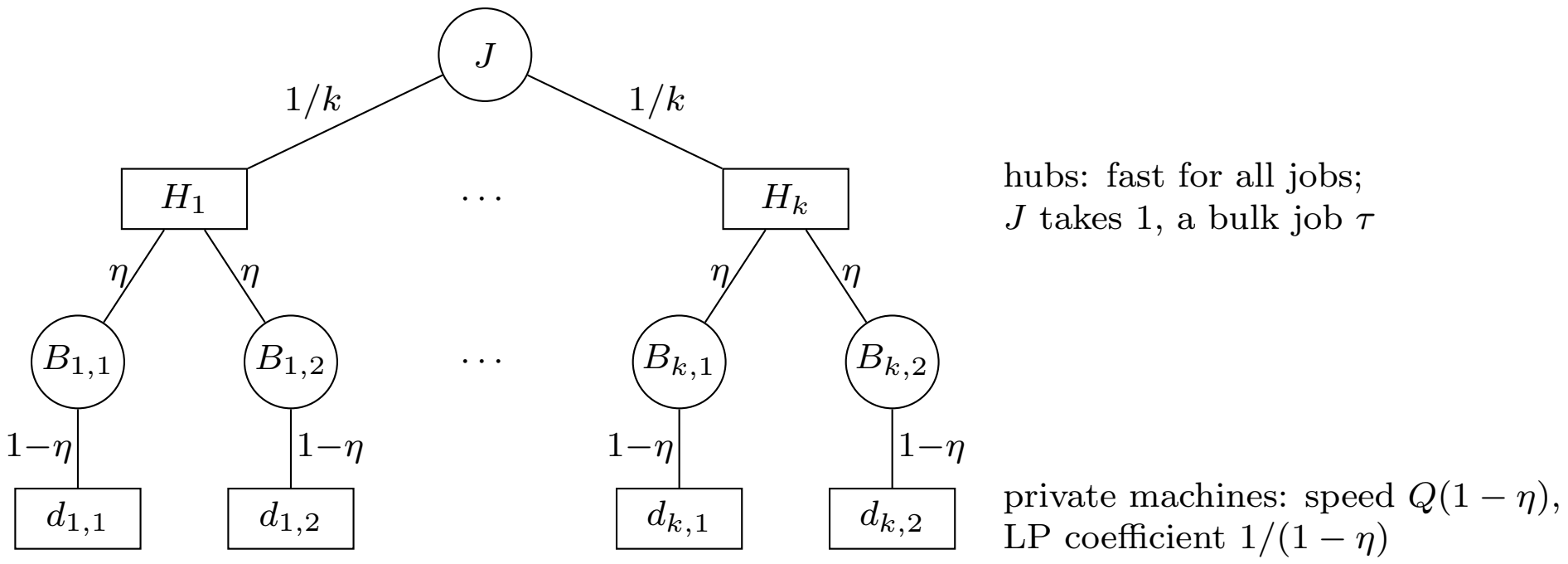
\begin{figure}[t]
\centering
\begin{tikzpicture}[x=1cm,y=1cm,
  mach/.style={draw, rectangle, minimum width=10mm, minimum height=4.8mm, font=\scriptsize, inner sep=1pt},
  job/.style={draw, circle, minimum size=7.4mm, font=\scriptsize, inner sep=0pt},
  lab/.style={font=\scriptsize}]
\node[job] (J) at (0,0) {$J$};
\node[mach] (H1) at (-2.4,-1.15) {$H_1$};
\node[lab] at (0,-1.15) {$\cdots$};
\node[mach] (Hk) at (2.4,-1.15) {$H_k$};
\draw (J) -- node[lab,above left,inner sep=0.5pt]{$1/k$} (H1);
\draw (J) -- node[lab,above right,inner sep=0.5pt]{$1/k$} (Hk);
\foreach \i/\xx/\nm in {1/-2.4/1, k/2.4/k} {
  \node[job] (B\i a) at (\xx-0.85,-2.45) {$B_{\nm,1}$};
  \node[job] (B\i b) at (\xx+0.85,-2.45) {$B_{\nm,2}$};
  \draw (H\i) -- node[lab,left,inner sep=1pt]{$\eta$} (B\i a);
  \draw (H\i) -- node[lab,right,inner sep=1pt]{$\eta$} (B\i b);
  \node[mach] (d\i a) at (\xx-0.85,-3.7) {$d_{\nm,1}$};
  \node[mach] (d\i b) at (\xx+0.85,-3.7) {$d_{\nm,2}$};
  \draw (B\i a) -- node[lab,left,inner sep=1pt]{$1{-}\eta$} (d\i a);
  \draw (B\i b) -- node[lab,right,inner sep=1pt]{$1{-}\eta$} (d\i b);
}
\node[lab] at (0,-2.45) {$\cdots$};
\node[lab,anchor=west,align=left] at (4.0,-1.15) {hubs: fast for all jobs;\\ $J$ takes $1$, a bulk job $\tau$};
\node[lab,anchor=west,align=left] at (4.0,-3.7) {private machines: speed $Q(1-\eta)$,\\ LP coefficient $1/(1-\eta)$};
\end{tikzpicture}
\caption{The hub family and its extreme point $x$; edges carry LP shares. Every support rounding of $x$ either runs some bulk job on its private machine alone, which takes $1/(1-\eta)$, or puts $2\tau$ on every hub and then $J$, which takes $1$, on top of one of them.}
\label{fig:hub}
\end{figure}

\textbf{The hub family.} Let $k\ge2$, $\eta\in(1/2,1)$, and let $Q$ be a positive integer such that $Q(1-\eta)$ is an integer. Put $\tau=(1-1/k)/(2\eta)<1$. There are $k$ \emph{hub} machines $H_1,\dots,H_k$ with an integral speed of at least $Q/\tau$, and $2k$ \emph{private} machines $d_{i,1},d_{i,2}$ ($i=1,\dots,k$) with speed $Q(1-\eta)$. The jobs are a job $J$ with $f(\sigma)=\max\{Q/\sigma,1\}$ (from here to Section~\ref{sec:support-factor}, $J$ denotes this job and not the set of all jobs) and, for every $i$ and $q\in\{1,2\}$, a \emph{bulk} job $B_{i,q}$ with $f(\sigma)=\max\{Q/\sigma,\tau\}$. The point $x$ gives $J$ the share $1/k$ on every hub, and $B_{i,q}$ the share $\eta$ on $H_i$ and $1-\eta$ on $d_{i,q}$ (Figure~\ref{fig:hub}).

\begin{thm}\label{thm:hub}
In the hub family, $C^*=1$, $x$ is an extreme point of LP$(1)$ with the structure of Proposition~\ref{prop:39}, and every assignment of the jobs to nonempty subsets of their supports in $x$, sparse or not, has maximum load at least
\[
\min\Bigl\{1+\frac{1-1/k}\eta,\ \frac1{1-\eta}\Bigr\}.
\]
For $\eta\ge1/\varphi$ the minimum is the first term. Hence for every $\varepsilon>0$ there are uniform instances and extreme points of LP$(C^*)$ with the structure of Proposition~\ref{prop:39} on which every support rounding has value at least $(1+\varphi-\varepsilon)C^*$.
\end{thm}
\begin{proof}
\emph{Coefficients.} At $C=1$ all jobs have $\gamma=Q$ and $w=Q$. The hubs are fast for all jobs: $J$ takes $1$ and a bulk job takes $\tau$ on every set containing a hub. The private machines are slow with coefficient $Q/(Q(1-\eta))=1/(1-\eta)$.

\emph{Feasibility and extreme point.} A hub has LP load $\frac1k\cdot1+2\eta\tau=\frac1k+(1-\frac1k)=1$, and a private machine $(1-\eta)/(1-\eta)=1$. The support graph is a tree ($J$, the hubs, the bulk jobs and the private machines: $5k+1$ vertices and $5k$ edges) and all machine constraints are tight; solving for the variables from the leaves inward shows that the supported columns are linearly independent, so $x$ is an extreme point. $J$ has no slow machine in its support, and the only slow machine of $B_{i,q}$ is $d_{i,q}$, which carries no other job; so the structure of Proposition~\ref{prop:39} holds. Finally $C^*=1$: for $C<1$ we have $f_J(q)\ge1>C$ for every $q$, so $\gamma_J(C)$ does not exist and LP$(C)$ is infeasible, while $x$ is feasible for LP$(1)$.

\emph{Lower bound.} Consider an assignment within the supports. If some $B_{i,q}$ is assigned to $\{d_{i,q}\}$, it takes $f(Q(1-\eta))=1/(1-\eta)$ there. Otherwise, since the support of $B_{i,q}$ is $\{H_i,d_{i,q}\}$, the set of every bulk job contains its hub, so it takes time $\tau$ and occupies its hub for that time; hence every hub carries processing time $2\tau=(1-1/k)/\eta$ of bulk jobs. The set of $J$ is a nonempty set of hubs, on which $J$ takes time $1$ and occupies each of these hubs; a hub in this set has load $1+(1-1/k)/\eta$. Finally $1/(1-\eta)\ge1+1/\eta$ is equivalent to $\eta^2+\eta-1\ge0$, that is, $\eta\ge1/\varphi$. Choosing $\eta$ slightly above $1/\varphi$ with $Q(1-\eta)$ integral and $k$ large gives the last statement.
\end{proof}

\begin{rem}\label{rem:hub}
(1) The optimum leaves the support. If $\eta\le2/3$, three private machines have total speed $3Q(1-\eta)\ge Q$. The schedule that keeps every bulk job on its hub and runs $J$ on three private machines has makespan $\max\{2\tau,1\}=\max\{(1-1/k)/\eta,1\}<1/\eta\le\varphi$ for $\eta\ge1/\varphi$. So on these instances $\OPT<\varphi\,C^*$, while every support rounding of $x$ loses almost $1+\varphi$.
(2) The extreme point is chosen adversarially. If $1/(2k)\le1-\eta$, LP$(1)$ also has feasible points at which $J$ uses no hub: move the share $1/(2k)$ of every bulk job from its private machine to its hub (the hub load becomes $1-1/k+\tau/k\le1$) and give $J$ the share $1/(2k)$ on every private machine (whose load stays $1$). The feasible points with $x_{H_iJ}=0$ for all $i$ form a nonempty face of the polytope of LP$(1)$, so LP$(1)$ also has extreme points at which $J$ uses no hub. Theorem~\ref{thm:hub} excludes guarantees below $1+\varphi$ for roundings that must work on \emph{every} extreme point with the structure of Proposition~\ref{prop:39}; it does not exclude that a clever choice of the extreme point helps. In Section~\ref{sec:hub-vertices}, every sampled extreme point has a support assignment of value at most $1.73$.
(3) Table~\ref{tab:hub} confirms the bound with an exact mixed-integer program over all assignments within the supports, for up to $600$ machines.
(4) Unrelated speeds behave differently. Suppose that $J$ has positive speed only on the hubs and $B_{i,q}$ only on $H_i$ and $d_{i,q}$. The private machines then force $x_{H_iB_{i,q}}\ge\eta$, so the bulk jobs put LP load at least $2k\eta\tau=k-1$ on the hubs and $J$ puts the remaining $1$: the hubs are filled exactly, and $x$ is the only feasible point of LP$(1)$. Moreover, by the argument of the proof, every schedule has makespan at least the bound of Theorem~\ref{thm:hub}. This is the structure of the gap example of FMP, and for unrelated speeds Theorem~\ref{thm:main} gives more. With uniform speeds every job may use every machine, LP$(1)$ has many other extreme points, and $\OPT<\varphi\,C^*$ by~(1). Theorem~\ref{thm:hub} thus measures the cost of an unfortunate extreme point rather than the strength of LP$(C)$.
\end{rem}

\begin{table}[t]
\caption{The hub family with $Q=1000$: minimum over all assignments within the supports of the maximum load (MILP), compared with the bound of Theorem~\ref{thm:hub}, and the makespan of the schedule of Remark~\ref{rem:hub}(1). For $k\le10$ all subsets of the support of $J$ were enumerated, for $k\ge50$ only single hubs (which suffices, since $J$ takes $1$ on every set of hubs). $C^*$ was computed by HiGHS for $k\le50$ and equals $1$; for $k=200$, $C^*=1$ follows from the proof.}
\label{tab:hub}
\vspace{2mm}
\centering
\small
\begin{tabular}{cccc>{\centering\arraybackslash}p{3.2cm}>{\centering\arraybackslash}p{2.2cm}>{\centering\arraybackslash}p{2.6cm}}
\toprule
$k$ & $\eta$ & machines & jobs & minimum over support assignments & bound of Thm.~\ref{thm:hub} & schedule of Rem.~\ref{rem:hub}(1)\\
\midrule
4 & 0.620 & 12 & 9 & 2.210 & 2.210 & 1.210\\
10 & 0.620 & 30 & 21 & 2.452 & 2.452 & 1.452\\
10 & 0.618 & 30 & 21 & 2.456 & 2.456 & 1.456\\
50 & 0.618 & 150 & 101 & 2.586 & 2.586 & 1.586\\
200 & 0.618 & 600 & 401 & 2.610 & 2.610 & 1.610\\
\bottomrule
\end{tabular}
\end{table}

For $\eta=0.618<1/\varphi$ the bound of Theorem~\ref{thm:hub} is still the first term, because $1/(1-\eta)$ exceeds $1+(1-1/k)/\eta$ also for these values of $\eta$ and $k$.

\subsection{Other extreme points of the hub family}\label{sec:hub-vertices}

Theorem~\ref{thm:hub} concerns one extreme point. To see how special it is, we sampled extreme points of LP$(1)$ for the hub family with $\eta=0.62$, $Q=50$ and $k\in\{4,6,10\}$: we minimized $300$ (for $k=10$: $200$) linear objectives with independent standard normal coefficients over LP$(1)$ with the dual simplex method of HiGHS, which returned that many distinct extreme points, and computed for each of them the best assignment within the supports, sparse or not, exactly by mixed-integer programming. (For a job it suffices to consider the single hubs and the nonempty sets of private machines of its support, since a set that contains a hub is dominated by that hub.) We also selected extreme points by three auxiliary objectives: minimum total LP load, minimum LP load on the hubs, and maximum LP load on the hubs. Table~\ref{tab:hub-vertices} shows the results.

\begin{table}[t]
\caption{Extreme points of LP$(1)$ for the hub family ($\eta=0.62$, $Q=50$): value of the best assignment within the supports (exact, by MILP) on randomly sampled extreme points and on extreme points selected by an auxiliary objective, compared with the extreme point $x$ of Theorem~\ref{thm:hub}. ``number'' is the number of distinct extreme points obtained, ``best value'' the range (minimum--maximum) of the best value over them, and ``point $x$'' the value at $x$, which equals the bound of Theorem~\ref{thm:hub}.}
\label{tab:hub-vertices}
\vspace{2mm}
\centering
\small
\setlength{\tabcolsep}{4pt}
\begin{tabular}{cccccccc}
\toprule
& \multicolumn{3}{c}{sampled extreme points} & & \multicolumn{3}{c}{selected by} \\
\cmidrule(lr){2-4}\cmidrule(lr){6-8}
$k$ & number & structure of Prop.~\ref{prop:39} & best value & point $x$ & min.\ total & min.\ on hubs & max.\ on hubs\\
\midrule
4 & 300 & 224 & 1.210--1.605 & 2.210 & 1.210 & 1.210 & 1.316\\
6 & 300 & 152 & 1.344--1.672 & 2.344 & 1.344 & 1.344 & 1.344\\
10 & 200 & 57 & 1.452--1.726 & 2.452 & 1.452 & 1.452 & 1.452\\
\bottomrule
\end{tabular}
\end{table}

No sampled extreme point came close to the bound of Theorem~\ref{thm:hub}, which $x$ attains; the smallest values equal $2\tau$, the makespan of the schedule of Remark~\ref{rem:hub}(1). The three selection rules also avoided $x$. The rule that maximizes the LP load on the hubs produced, for $k=4$, an extreme point with the structure of Proposition~\ref{prop:39} in which $J$ has share $0.855$ on the hubs, yet its best assignment within the supports has value only $1.316$. So the obstacle of Theorem~\ref{thm:hub} is a property of particular extreme points. Whether a rule for choosing the extreme point admits a support rounding with a better guarantee than the factor $\hat\rho\approx2.8061$ of Section~\ref{sec:support-factor} is open (Section~\ref{sec:conclusion}).

\subsection{Golden-threshold rounding}\label{sec:golden}

Let $h=1/\varphi\approx0.618$. The identities $1/h=\varphi$, $1-h=h^2$ and $1+1/h=1/(1-h)=\varphi^2=1+\varphi$ are used throughout.

\textbf{Algorithm G.} Let $x$ be an extreme point of LP$(C)$ with an orientation.
\begin{enumerate}
\item Integral jobs stay; a fractional job $j$ with a parent and $x_{p(j)j}\ge h$ goes to $p(j)$ (up-job).
\item Every other fractional job $j$ (down-job) goes to its children: (a) if it has a fast child, to the fast child with the largest share; (b) otherwise, let $D_j$ be its dedicated slow children (no other job, integral or fractional, has positive share on them) and $\Sh_j$ its other slow children. If $D_j\ne\emptyset$ and $t_j(D_j)\le(1+\varphi)C$, then $j$ goes to $D_j$. Otherwise, if $S=D_j\cup\Sh_j$ satisfies $t_j(S)\le(1+\varphi)C$ and $t_j(S)\le C+a_{ij}/h$ for every $i\in\Sh_j$, then $j$ goes to $S$.
\item A down-job for which neither option of (b) applies is called \emph{bad}.
\end{enumerate}

\begin{thm}\label{thm:golden}
Let the speeds be uniform, LP$(C)$ feasible, $x$ any extreme point of LP$(C)$ and any orientation. If Algorithm~G produces no bad job, the schedule of Lemma~\ref{lem:sparse} has makespan at most $(1+\varphi)C$.
\end{thm}
\begin{proof}
The assignment is an $h$-threshold assignment. By Lemma~\ref{lem:threshold} with $\beta=h$,
\[
\load_i\le\varphi(C-a_{i\pi})+[\,i\in S_\pi\,]\,t_\pi(S_\pi).
\]
A machine that receives no down-job has load at most $\varphi C<(1+\varphi)C$. Let $i$ receive its parent job $j=\pi(i)$. It suffices to show $t_j(S_j)\le C+a_{ij}/h=C+\varphi a_{ij}$, because then $\load_i\le\varphi(C-a_{ij})+C+\varphi a_{ij}=(1+\varphi)C$.
If $i$ is a fast child of $j$ (case (a)), $t_j(S_j)=c_{ij}\le C$.
If $i\in\Sh_j$, then $j$ went to $S=D_j\cup\Sh_j$, and the inequality is one of the tests of the algorithm.
If $i\in D_j$, then no other job has positive share on $i$, so $L_i=0$ and $i$ is the parent of no job; its load is $t_j(S_j)$, and $S_j$ is $D_j$ or $D_j\cup\Sh_j$, for both of which the algorithm checked $t_j(S_j)\le(1+\varphi)C$.
\end{proof}

\textbf{Tightness.} On the hub family with $\eta\ge1/\varphi$ and its extreme point $x$, rooted at $J$, the bulk jobs are up-jobs, $J$ goes to a fast child, there is no bad job, and the makespan is $1+(1-1/k)/\eta$, which tends to $1+\varphi$ for $k\to\infty$ and $\eta\to1/\varphi$. By Theorem~\ref{thm:hub}, no support rounding does better on these extreme points; so the bound of Theorem~\ref{thm:golden} cannot be improved within the support, even in the absence of bad jobs. On the instance of Theorem~\ref{thm:fmp-tight}, where FMP's rounding produces $3-2\varepsilon$, Algorithm~G sends $k_1$ and $k_2$ (share exactly $1/2<h$) to their dedicated machines, where they take $2$, and $j_0$ to $p$; its makespan is $2$.

\subsection{Bad jobs}\label{sec:bad}

We now assume that $x$ has the structure of Proposition~\ref{prop:39}. If the parent $p$ of a job $j$ is a slow machine that carries no other job, then $p$ is a leaf and the root of its tree; re-rooting the tree at $j$ reverses only the arc between $p$ and $j$ and makes $j$ a root. We assume that this has been done for all such jobs. A root job is never bad: all its support machines are children; if none is fast, then $D_j\cup\Sh_j=\supp(j)$, the constraint $a_{ij}=w_jx_{ij}/s_i\le C$ of every machine gives $s_i\ge w_jx_{ij}/C$, so $\sigma(\supp(j))\ge g_j$ and $t_j(\supp(j))\le C$ by Lemma~\ref{lem:coef}(e), and the set $D_j\cup\Sh_j$ passes both tests.

\begin{lem}[structure of bad jobs]\label{lem:bad}
Let $C=1$ and let $j$ be a bad job.
\begin{enumerate}[label=(\arabic*)]
\item $j$ has a parent $p$, no fast child, exactly one shared slow child $i^*$, and a nonempty set $D$ of dedicated children. Let $X_D$ be the total share of $j$ on $D$, and let $y$ be its share and $u=a_{i^*j}$ its LP load on $i^*$. Then:
\item $X_D<h^2\approx0.382$;
\item $u<1$ and $y<uh^2/(h+u)<h^3\approx0.236$;
\item $p$ is $j$-fast, and $x_{pj}\in(h-y,h)$;
\item if $j$ is assigned to $p$, its \emph{excess} $e_j:=t_j(\{p\})-a_{pj}/h$ satisfies $e_j<y/h<h^2$ and $e_j<a_{pj}$.
\end{enumerate}
\end{lem}
\begin{proof}
We use two facts. On a slow machine $i$, the machine constraint gives $a_{ij}=w_jx_{ij}/s_i\le1$ (in particular $u\le1$), so $s_i\ge w_jx_{ij}$; and $t_j(S)\le\max\{1,w_j/\sigma(S)\}$ by Lemma~\ref{lem:coef}(d).

(1) Root jobs are never bad, so $j$ has a parent $p$, and $x_{pj}<h$. With a fast child, (a) applies. By Proposition~\ref{prop:39}, $j$ has at most one shared slow child. Without one, all children are dedicated and $X_D=1-x_{pj}>1-h=h^2$, so $t_j(D)\le\max\{1,1/X_D\}<1/h^2=1+\varphi$ and $D$ is accepted. If $D=\emptyset$, the only child is $i^*$ with $y>h^2$; then $t_j(\{i^*\})\le\max\{1,w_j/s_{i^*}\}=\max\{1,u/y\}$, and $u/y\le1+u/h$ holds because $u(1/y-1/h)<u(\varphi^2-\varphi)=u\le1$. Hence $t_j(\{i^*\})\le1+u/h\le1+\varphi$, so $\{i^*\}=D\cup\Sh_j$ passes both tests and $j$ is not bad.

(2) Otherwise $t_j(D)\le1/X_D\le1+\varphi$ and $D$ is accepted.

(3) Since $\sigma(D)\ge w_jX_D$ and $s_{i^*}=w_jy/u$, we get $t_j(D\cup\{i^*\})\le\max\{1,1/(X_D+y/u)\}$. On the dedicated machines the test $t\le1+\varphi$ always passes, because $1/(X_D+y/u)\le1/(X_D+y)<1/h^2$. So the test at $i^*$ fails: $t_j(D\cup\{i^*\})>1+u/h>1$, and with the bound above $1/(X_D+y/u)>1+u/h$, that is, $X_D+y/u<h/(h+u)$. With $X_D>h^2-y$ (from $x_{pj}<h$) and $1-h^2=h$ this gives $y\frac{1-u}u<\frac h{h+u}-h^2=\frac{h(h-hu)}{h+u}=\frac{h^2(1-u)}{h+u}$. For $u=1$ both sides vanish, which contradicts the strict inequality, so $u<1$ and $y<uh^2/(h+u)$; the right-hand side increases with $u$ and equals $h^2/(1+h)=h^3$ at $u=1$.

(4) If $p$ were slow, it would be either shared, so that $j$ would have two shared slow machines, contradicting Proposition~\ref{prop:39}, or dedicated, which was excluded by re-rooting. Moreover $x_{pj}=1-X_D-y>1-h^2-y=h-y$, and $x_{pj}<h$ because $j$ is a down-job.

(5) $t_j(\{p\})=c_{pj}\le1$ and $a_{pj}=c_{pj}x_{pj}$, so $e_j=c_{pj}(1-x_{pj}/h)<c_{pj}\,y/h\le y/h<h^2$. Moreover $y<h^3$ implies $y/h<h-y$, so $e_j<c_{pj}(h-y)<c_{pj}x_{pj}=a_{pj}$.
\end{proof}

Let Algorithm~G$'$ be Algorithm~G followed by assigning every bad job to its parent.

\begin{lem}[absorption]\label{lem:absorb}
In Algorithm~G$'$, a machine $p$ that does not receive its own parent job has load at most $(1+\varphi)C$, however many bad jobs it receives.
\end{lem}
\begin{proof}
Let $C=1$ and let $\mathcal B$ be the set of bad jobs assigned to $p$. Since $p$ does not receive its parent job, it processes its integral jobs, the up-jobs $U_p$ with parent $p$, and the jobs of $\mathcal B$; an up-job takes at most $a_{pj}/h$, and a job of $\mathcal B$ takes $t_j(\{p\})=a_{pj}/h+e_j$. Let $A'=\sum_{j\in U_p\cup\mathcal B}a_{pj}$. As in Lemma~\ref{lem:threshold}, Lemma~\ref{lem:residual} gives $L_p\le1-A'$ and $A'\le1$, so
\[
\load_p\le(1-A')+\frac{A'}h+\sum_{j\in\mathcal B}e_j=1+\Bigl(\frac1h-1\Bigr)A'+\sum_{j\in\mathcal B}e_j\le\frac1h+\sum_{j\in\mathcal B}e_j=\varphi+\sum_{j\in\mathcal B}e_j.
\] By Lemma~\ref{lem:bad}(5), $\sum_{j\in\mathcal B}e_j\le\sum_{j\in\mathcal B}a_{pj}\le1$.
\end{proof}

\begin{rem}[orientation does not help in general]
Let $j$ have a single fast machine $p$ in its support, and call $j$ \emph{risky} if it is bad when its parent is $p$. If the orientation makes another machine the parent of $j$, then $p$ is a fast child and $j$ is not bad. But $p$ has in-degree at most one, so among the jobs adjacent to $p$ at most one is its parent job, and all others have parent $p$. If two risky jobs share their fast machine $p$, every orientation makes at least one of them bad. In a tree, rooting at $p$ removes the parent job of $p$, and Lemma~\ref{lem:absorb} applies; but a component has only one root.
\end{rem}

\textbf{The remaining case.} By Lemma~\ref{lem:absorb}, the only case not covered is a machine $p$ that receives bad jobs and also its own parent job $j_0$ as a child. Let $C=1$. If $x_{pj_0}\ge h^2$, the total excess is still at most $1$: in Algorithm~G always $t_{j_0}(S_{j_0})\le c_{pj_0}$: if $p$ is a fast child, $j_0$ runs on $p$ alone and equality holds; if $p$ is slow, then $c_{pj_0}=w_{j_0}/s_p>1$ by Lemma~\ref{lem:coef}(b) and $t_{j_0}(S_{j_0})\le\max\{1,w_{j_0}/\sigma(S_{j_0})\}\le\max\{1,w_{j_0}/s_p\}=c_{pj_0}$. Hence the excess $e_0$ of $j_0$ satisfies $e_0\le c_{pj_0}(1-x_{pj_0}/h)\le c_{pj_0}x_{pj_0}=a_{pj_0}$ when $x_{pj_0}\ge h^2=1/(1+\varphi)$, and $\sum_{j\in\mathcal B}e_j+e_0<\sum_{j\in\mathcal B}a_{pj}+a_{pj_0}\le1$. The computation in the proof of Lemma~\ref{lem:absorb}, with $j_0$ added to $U_p\cup\mathcal B$ and taking time $a_{pj_0}/h+e_0$, then gives $\load_p\le\varphi+\sum_{j\in\mathcal B}e_j+e_0<1+\varphi$. So a genuine conflict needs $x_{pj_0}<h^2$; Section~\ref{sec:support-factor} shows that such conflicts cannot always be resolved within the support.

\begin{exa}\label{exa:bad}
Bad jobs exist. Take machines $p,v_1,v_2,d,i^*$ with speeds $7,3,5,2,1$ and five floor jobs with $f(\sigma)=\max\{W/\sigma,\tau\}$: $j$ with $(W,\tau)=(19,1)$, $j'$ with $(14,2)$, and $k_1,k_2,k_3$ with $(7,\frac32)$, $(16,\frac95)$, $(2,\frac{11}5)$. We claim that $C^*=97/30$ and that LP$(C^*)$ has the extreme point $x$ in which $k_1,k_2,k_3$ are integral on $v_1$, $v_2$ and $i^*$, respectively, and
\[
x_{pj}=\tfrac{23}{38},\ x_{i^*j}=\tfrac{31}{570},\ x_{dj}=\tfrac{97}{285},\qquad x_{pj'}=\tfrac{167}{210},\ x_{v_1j'}=\tfrac{27}{140},\ x_{v_2j'}=\tfrac1{84}.
\]
For $C\in[16/5,7/2)$ the values of $\gamma$ are $6,5,3,5,1$ and the works are $19,14,7,16,11/5$, of total $291/5$, while $\sum_is_i=18$; on this interval $\gamma$ does not change, because no value $f(q)$ of the five jobs lies in $(16/5,7/2)$. Since $291/5=18\cdot97/30$, the work bound above shows that LP$(C)$ is infeasible for $C\in[16/5,97/30)$, and for $C<16/5$ by Lemma~\ref{lem:Cstar}(a). At $C=97/30$, all five machines have LP load exactly $97/30$ under $x$, so $C^*=97/30$. The support graph of $x$ is a tree with $10$ vertices and $9$ edges, and the $9$ positive variables are the unique solution of the tight constraints restricted to the support, so $x$ is an extreme point. Since $\gamma_j=6$ and $\gamma_{j'}=5$, $p$ is the only $j$-fast machine, the shared slow machine $i^*$ (speed $1$) is the slowest machine in the support of $j$, and $v_1$ (speed $3$) is the only $j'$-slow machine in the support of $j'$ and the slowest one there; so $x$ has the structure of Proposition~\ref{prop:39}.

Orient the tree away from $p$. Then $j'$ is an up-job, and $j$ is a down-job with parent $p$, no fast child, $D_j=\{d\}$ and $\Sh_j=\{i^*\}$. Algorithm~G declares $j$ bad: $t_j(D_j)=19/2>(1+\varphi)C^*\approx8.47$, and $t_j(D_j\cup\Sh_j)=19/3$ exceeds $C^*+a_{i^*j}/h=97/30+\varphi\cdot31/30\approx4.91$. In the notation of Lemma~\ref{lem:bad}, normalized to $C^*=1$: $X_D=97/285\approx0.340<h^2$, $u=31/97\approx0.320$, $y=31/570\approx0.054<uh^2/(h+u)\approx0.130$, and $x_{pj}\approx0.605\in(h-y,h)$. Algorithm~G$'$ assigns $j$ to $p$, which has no parent job; by Lemma~\ref{lem:absorb} its load is at most $(1+\varphi)C^*$, and in fact it is $2+19/7=33/7\approx1.458\,C^*$, the makespan of the schedule. If the tree is rooted at $v_1$ instead, $j'$ becomes the parent job of $p$ and goes to its fast child $p$; then $p$ receives both $j$ and its parent job, which is the remaining case above with $x_{pj'}=167/210\ge h^2$, and the makespan is again $33/7$. The best sparse support rounding has value $41/10\approx1.268\,C^*$; it runs $j$ on its whole support $\{p,i^*,d\}$.
\end{exa}

How often do bad jobs occur? We searched for them with $50$ hill-climbing runs of $80$ steps each on small uniform instances, with the re-rooting described above; the search maximizes the number of bad jobs, so the $4{,}050$ evaluated instances are not a sample from a natural distribution. Only one of the $50$ runs found bad jobs. They produced $9$ distinct instances, all with $5$ machines and $5$ jobs and all perturbations of the instance of Example~\ref{exa:bad}; $4$ of their extreme points have the structure of Proposition~\ref{prop:39}, and for the other $5$ Lemma~\ref{lem:bad} does not apply (Theorem~\ref{thm:golden} does not need this structure). Table~\ref{tab:bad-jobs} lists them. Algorithm~G$'$ produced at most $1.984\,C^*$, and the best sparse support rounding at most $1.343\,C^*$. A machine that received a bad job and its own parent job occurred in $7$ instances; in one of them the share of the parent job was below $h^2$, the case not covered by our analysis, and there Algorithm~G$'$ produced $1.984\,C^*$.

\begin{table}[t]
\caption{All instances with a bad job found by the adversarial search (each with $5$ machines and $5$ jobs): value$/C^*$ of Algorithm~G$'$, of the rounding of FMP and of the best sparse support rounding (exact), and the share $x_{pj_0}$ of the parent job $j_0$ of a machine $p$ that receives a bad job and $j_0$ (--- if there is no such machine). The greedy rule of Section~\ref{sec:numerics} gave the same values as Algorithm~G$'$. Lemma~\ref{lem:bad} applies only to the rows with the structure of Proposition~\ref{prop:39}.}
\label{tab:bad-jobs}
\vspace{2mm}
\centering
\small
\begin{tabular}{cccccc}
\toprule
$C^*$ & structure of Prop.~\ref{prop:39} & Algorithm G$'$ & FMP & best sparse support & $x_{pj_0}$\\
\midrule
3.418 & no & 1.984 & 1.984 & 1.330 & 0.379\\
3.388 & no & 1.970 & 1.362 & 1.342 & 0.401\\
3.392 & no & 1.967 & 1.363 & 1.343 & 0.403\\
3.399 & no & 1.963 & 1.360 & 1.340 & 0.398\\
3.210 & yes & 1.485 & 1.485 & 1.295 & 0.753\\
3.244 & yes & 1.469 & 1.469 & 1.282 & 0.776\\
3.250 & yes & 1.467 & 1.467 & 1.279 & 0.781\\
3.253 & yes & 1.465 & 1.465 & 1.278 & ---\\
3.413 & no & 1.352 & 1.352 & 1.332 & ---\\
\bottomrule
\end{tabular}
\end{table}

\subsection{The exact factor of support roundings}\label{sec:support-factor}

Can the conflicts left open in Section~\ref{sec:bad} always be resolved within the support, so that some support rounding achieves $1+\varphi$ on every extreme point with the structure of Proposition~\ref{prop:39}? We show that they cannot, and we determine the best factor. Let $\hat\rho\approx2.80606$ be the root in $(2,3)$ of
\[
\rho\,(4-\rho)^2=4,
\tag{4}
\]
and let $\hat\beta=1/(\hat\rho-1)\approx0.55369$. The left-hand side of (4) has the derivative $(4-\rho)(4-3\rho)<0$ on $(2,3)$ and the values $8$ and $3$ at $\rho=2$ and $\rho=3$. So the root is unique, and $\rho(4-\rho)^2$ is larger than $4$ for $\rho\in(2,\hat\rho)$ and at most $4$ for $\rho\in[\hat\rho,3]$.

\textbf{Algorithm F$_\beta$.} Let $x$ be an extreme point of LP$(C)$ with the structure of Proposition~\ref{prop:39} and with an orientation, let $\beta\in[\frac12,\hat\beta]$, and put $\rho=1+1/\beta$. Integral jobs stay, and a fractional job $j$ with a parent and $x_{p(j)j}\ge\beta$ goes to $p(j)$. Every other fractional job $j$ goes (a) to one of its fast children, if it has one; (b) else to $D_j$, if $D_j\ne\emptyset$ and $w_j/\sigma(D_j)\le\rho\,C$; and (c) else to $D_j\cup\Sh_j$. For $\beta=\frac12$ we have $\rho=3$, and this is the rounding of FMP.

\begin{thm}\label{thm:support-upper}
Let the speeds be uniform and LP$(C)$ feasible. For every $\beta\in[\frac12,\hat\beta]$, every extreme point of LP$(C)$ with the structure of Proposition~\ref{prop:39} and every orientation, Algorithm~F$_\beta$ produces a schedule of makespan at most $(1+1/\beta)C$. For $\beta=\hat\beta$ this bound is $\hat\rho\,C$.
\end{thm}
\begin{proof}
Let $C=1$. We have $\rho=1+1/\beta\in[\hat\rho,3]$ and $1/\rho=\beta/(1+\beta)$. Since $\beta\le\hat\beta<1/\varphi$, $1-\beta-\beta^2>0$, that is, $(1-\beta)(1+\beta)>\beta$, and hence $1-\beta>1/\rho$. The assignment is a $\beta$-threshold assignment. By Lemma~\ref{lem:threshold}, $\load_i\le(1-a_{i\pi})/\beta+[\,i\in S_\pi\,]\,t_\pi(S_\pi)$, and a machine that receives no down-job has load at most $1/\beta<\rho$. Let machine $i$ receive its parent job $j=\pi(i)$.

\emph{Rule (a).} Here $i$ is $j$-fast and $t_j(S_j)\le1$, so $\load_i\le1/\beta+1=\rho$.

\emph{Rule (b).} Only $j$ has a positive share on $i\in D_j$, so $\load_i=t_j(D_j)\le\max\{1,w_j/\sigma(D_j)\}\le\rho$ by Lemma~\ref{lem:coef}(d).

\emph{Rule (c).} All children of $j$ are slow. The constraint of a slow machine $i'$ in the support of $j$ gives $w_jx_{i'j}/s_{i'}\le1$, that is, $s_{i'}\ge w_jx_{i'j}$. Let $X_D$ be the total share of $j$ on $D_j$; then $\sigma(D_j)\ge w_jX_D$, and since rule~(b) did not apply, $X_D<1/\rho$ (this holds also if $D_j=\emptyset$). The children have a total share of more than $1-\beta>1/\rho$, because $j$ is a down-job. So $j$ has a shared slow child $i^*$, and it has only one. Let $y$ be the share and $u=a_{i^*j}\le1$ the LP load of $j$ on $i^*$. Then $y>1-\beta-X_D$ and $s_{i^*}=w_jy/u$, so Lemma~\ref{lem:coef}(d) gives $t_j(S_j)\le\max\{1,1/(X_D+y/u)\}$. A machine $i\in D_j$ carries only $j$, and its load is at most $\max\{1,1/(X_D+y)\}\le1/(1-\beta)<\rho$. On $i^*$ the load is at most $(1-u)/\beta+t_j(S_j)$. If $t_j(S_j)\le1$, this is at most $\rho$. Otherwise, as $1/u\ge1$, $y>1-\beta-X_D$ and $X_D<1/\rho$,
\[
X_D+\frac yu\ \ge\ \frac{1-\beta}u-\Bigl(\frac1u-1\Bigr)X_D\ \ge\ \frac{1-\beta-(1-u)/\rho}u\ =\ \frac{1-\beta-\beta^2+\beta u}{(1+\beta)u},
\]
so $t_j(S_j)\le(1+\beta)u/(1-\beta-\beta^2+\beta u)$. As $\rho-(1-u)/\beta=1+u/\beta$, we get, with $P(u)=\beta u^2+(1-2\beta-\beta^2)u+\beta(1-\beta-\beta^2)$,
\[
\rho-\load_{i^*}\ \ge\ 1+\frac u\beta-\frac{(1+\beta)u}{1-\beta-\beta^2+\beta u}\ =\ \frac{P(u)}{\beta\,(1-\beta-\beta^2+\beta u)}.
\]
The discriminant of $P$ is $(1-2\beta-\beta^2)^2-4\beta^2(1-\beta-\beta^2)$. Inserting $\beta=1/(\rho-1)$ and multiplying by $(\rho-1)^4$ turns it into $(\rho^2-4\rho+2)^2-4(\rho^2-3\rho+1)=\rho\bigl(\rho(4-\rho)^2-4\bigr)$, which is at most $0$ for $\rho\in[\hat\rho,3]$. As the leading coefficient $\beta$ of $P$ is positive, $P(u)\ge0$ for all $u$, and $\load_{i^*}\le\rho$.
\end{proof}

For $\beta=\frac12$ this proves the factor $3$ of FMP; the parameter $\hat\beta$ is the largest one for which this argument works, since for $\beta$ slightly above $\hat\beta$ the polynomial $P$ takes negative values in $(0,1)$. The factor $\hat\rho$ cannot be improved by any other rounding within the support.

\begin{thm}\label{thm:support-lower}
For every $\varepsilon>0$ there are an instance with uniform speeds and $C^*=1$ and an extreme point of LP$(1)$ with the structure of Proposition~\ref{prop:39} on which every support rounding, sparse or not, has value at least $\hat\rho-\varepsilon$. Hence $\hat\rho$ is the best factor that support roundings can guarantee on all extreme points with this structure.
\end{thm}

The instances iterate the hub family. There, a bulk job can leave its hub only for its private machine. We now give a job a second way out: a slow machine that it shares with jobs of the next lower level, and these jobs cannot leave the shared machine for the same reason. Let $\rho\in(\frac52,\hat\rho)$ be rational, put $X_1=1-1/\rho$ and, for $\ell\ge2$,
\[
v_\ell=\frac{\rho\,(1-X_{\ell-1})}2,\qquad u_\ell=1-v_\ell,\qquad y_\ell=u_\ell\Bigl(\frac1{\rho-v_\ell/X_{\ell-1}}-\frac1\rho\Bigr),\qquad X_\ell=1-\frac1\rho-y_\ell,
\tag{5}
\]
and let $d$ be the first index with $X_d\le1/(\rho-1)$.

\begin{lem}\label{lem:support-recursion}
The index $d$ exists. For $2\le\ell\le d$ we have $0<v_\ell<1$, $0<y_\ell\le u_\ell/\rho$ and $0<X_\ell<1$.
\end{lem}
\begin{proof}
Let $\ell\ge2$ with $X_1,\dots,X_{\ell-1}>1/(\rho-1)$, let $X=X_{\ell-1}$, and assume by induction that $X<1$; for $\ell=2$ this holds because $X_1=1-\frac1\rho$. So $\frac12<\frac1{\rho-1}<X<1$. Hence $0<v_\ell<\frac{\rho(\rho-2)}{2(\rho-1)}<1$, because $\rho^2-4\rho+2<0$ for $\rho\in(2,3)$. Moreover $\rho-v_\ell/X=\rho\,\frac{3X-1}{2X}$, so
\[
y_\ell=\frac{u_\ell}\rho\cdot\frac{1-X}{3X-1}\in\Bigl(0,\frac{u_\ell}\rho\Bigr],
\]
since $0<1-X\le3X-1$ for $\frac12\le X<1$. In particular $X_\ell<1$, which completes the induction, and $X_\ell\ge1-\frac2\rho>0$. By (5), $X-X_\ell=X-1+\frac1\rho+y_\ell$. Inserting $y_\ell$ and $u_\ell=1-\rho(1-X)/2$ and multiplying by $2\rho(3X-1)$ gives
\[
X-X_\ell=\frac{q(X)}{2\rho(3X-1)},\qquad q(X)=4X-\rho(1-X)(5X-1)=5\rho X^2-(6\rho-4)X+\rho.
\]
The parabola $q$ has its vertex at $\frac{3\rho-2}{5\rho}$, which is smaller than $\frac1{\rho-1}$ because $3\rho^2-10\rho+2<0$ for $\rho\in(2,3)$. So $q(X)>q(\frac1{\rho-1})=\frac{\rho(4-\rho)^2-4}{(\rho-1)^2}>0$ by the choice of $\rho<\hat\rho$. As $3X-1<2$, every step of the recursion decreases $X$ by at least $q(\frac1{\rho-1})/(4\rho)$, so after finitely many steps $X_d\le1/(\rho-1)$.
\end{proof}

\begin{figure}[t]
\centering
\begin{tikzpicture}[x=1cm,y=1cm,
  mach/.style={draw, rectangle, minimum width=15mm, minimum height=5mm, font=\scriptsize, inner sep=1.5pt},
  job/.style={draw, circle, minimum size=6.2mm, font=\scriptsize, inner sep=0pt, fill=white},
  sub/.style={draw, isosceles triangle, isosceles triangle apex angle=50, shape border rotate=90, minimum height=5mm, inner sep=0pt, fill=black!6},
  lab/.style={font=\scriptsize}]
\node[mach] (P) at (0,0) {parent $i$};
\node[job] (j) at (0,-1.15) {$j$};
\node[mach] (d) at (-1.9,-2.3) {private};
\node[mach] (s) at (1.9,-2.3) {shared};
\draw (P) -- node[lab,right]{$X_\ell$} (j);
\draw (j) -- node[lab,above left,inner sep=1pt]{$1/\rho$} (d);
\draw (j) -- node[lab,above right,inner sep=1pt]{$y_\ell$} (s);
\node[job] (c1) at (1.2,-3.45) {};
\node[job] (c2) at (2.6,-3.45) {};
\node[lab] at (1.9,-3.45) {$\cdots$};
\draw (s) -- node[lab,left,inner sep=4pt]{$X_{\ell-1}$} (c1);
\draw (s) -- node[lab,right,inner sep=4pt]{$X_{\ell-1}$} (c2);
\node[sub] at (1.2,-4.18) {};
\node[sub] at (2.6,-4.18) {};
\node[lab,anchor=west,align=left] at (3.5,0) {speed $W/\tau$: $j$ takes $\tau$ on every set that contains $i$};
\node[lab,anchor=east,align=right] at (-3.0,-2.3) {speed $W/\rho$, LP load $1$:\\ $j$ takes $\rho$ on it alone};
\node[lab,anchor=west,align=left] at (3.5,-2.3) {speed $Wy_\ell/u_\ell$, LP load $u_\ell+v_\ell=1$: the jobs\\ below occupy it for $v_\ell/X_{\ell-1}$, and $j$ takes at\\ least $\rho-v_\ell/X_{\ell-1}$ on private and shared};
\node[lab,anchor=west,align=left] at (3.5,-3.8) {$q_\ell$ level-$(\ell-1)$ jobs,\\ LP load $v_\ell$ in total};
\end{tikzpicture}
\caption{A level-$\ell$ job $j$ of the recursive hub family for $\ell\ge2$: circles are jobs, boxes are machines, triangles are subtrees, and edges carry LP shares. A support rounding that does not use the parent $i$ for $j$ has load at least $\rho$ on the private or on the shared machine.}
\label{fig:support-factor}
\end{figure}
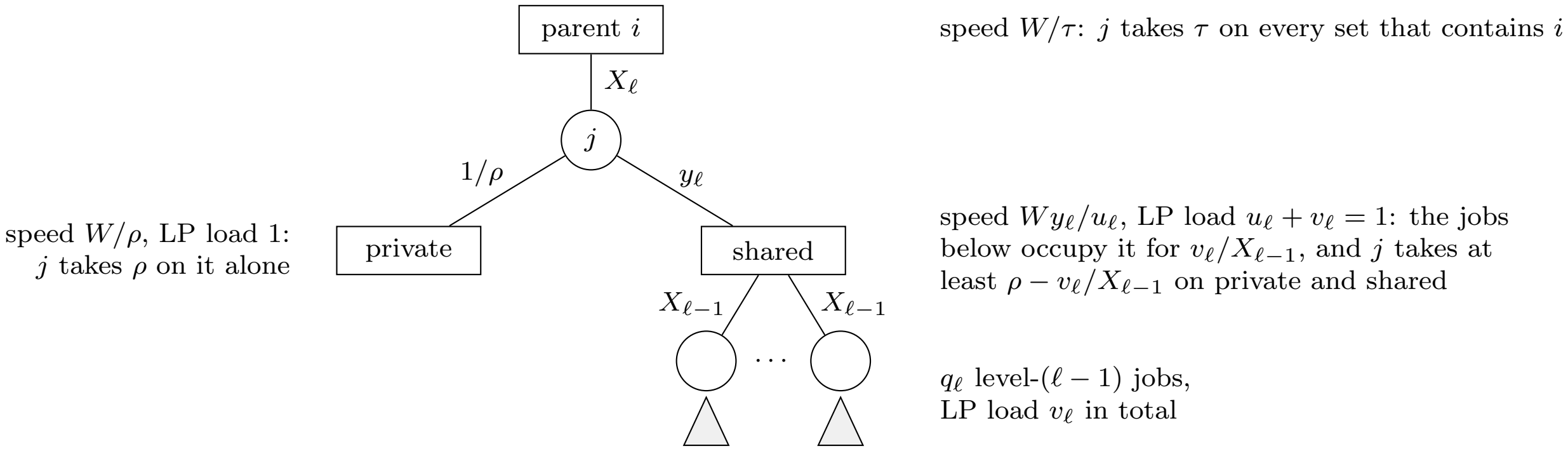

\textbf{The recursive hub family.} Let $k\ge2$. There are $k$ hubs with the same speed $s$ and a job $J$ with $f(\sigma)=\max\{s/\sigma,1\}$, which has share $1/k$ on every hub. Every hub is the parent of $q_0=\lceil(1-\frac1k)/X_d\rceil$ level-$d$ jobs with floor $\tau_0=(1-\frac1k)/(q_0X_d)$. Here a \emph{level-$\ell$ job with parent $i$ and floor $\tau\in(0,1]$} consists of the following (Figure~\ref{fig:support-factor}):
\begin{itemize}
\item a job $j$ with $f_j(\sigma)=\max\{W/\sigma,\tau\}$, where $W=\tau s_i$, and with share $X_\ell$ on $i$;
\item a new \emph{private} machine of speed $W/\rho$, on which $j$ has share $1/\rho$;
\item if $\ell\ge2$, a new \emph{shared} machine of speed $Wy_\ell/u_\ell$, on which $j$ has share $y_\ell$; this machine is the parent of $q_\ell=\lceil v_\ell/X_{\ell-1}\rceil$ level-$(\ell-1)$ jobs with floor $v_\ell/(q_\ell X_{\ell-1})$.
\end{itemize}
All speeds and all numbers $W$ are rational multiples of $s$, so $s$ can be chosen such that they are integers. For $\rho\le1+\varphi$ the recursion stops at $d=1$, and for $k\ge3$ the construction is, up to scaling and the work of $J$, the hub family with $\eta=1-1/\rho$.

\begin{proof}[Proof of Theorem~\ref{thm:support-lower}]
\emph{Extreme point.} Let $C=1$. A job with $f(\sigma)=\max\{W/\sigma,\tau\}$, an integer $W$ and $\tau\le1$ has $\gamma=w=W$. The parent $i$ of a level-$\ell$ job $j$ has speed $W/\tau\ge W$; so it is $j$-fast with coefficient $\tau$, and $j$ takes exactly $\tau$ on every set that contains $i$. The private machine is $j$-slow with coefficient $\rho$, and the shared machine is $j$-slow with coefficient $u_\ell/y_\ell$ and, by Lemma~\ref{lem:support-recursion}, not faster than the private one. A private machine has LP load $\rho\cdot\frac1\rho=1$. On a shared machine, $j$ has LP load $u_\ell$ and the $q_\ell$ jobs of level $\ell-1$ have LP load $q_\ell\cdot\frac{v_\ell}{q_\ell X_{\ell-1}}\cdot X_{\ell-1}=v_\ell$, together $1$. A hub has LP load $\frac1k+q_0\tau_0X_d=1$. The shares of $j$ sum to $X_\ell+\frac1\rho+y_\ell=1$ (with $y_1=0$). The support graph is a tree and all constraints are tight, so this solution is an extreme point, as in the proof of Theorem~\ref{thm:hub}; and $C^*=1$, because $J$ takes at least $1$ on every set. The only slow machines in the support of $j$ are its private machine, which carries no other job, and, if $\ell\ge2$, its shared machine, which is a slowest machine of the support; $J$ has no slow machine in its support. So the structure of Proposition~\ref{prop:39} holds.

\emph{Lower bound.} Assign all jobs to nonempty subsets of their supports, and suppose that the maximum load is less than $\rho$. We show by induction on $\ell$ that the set of every level-$\ell$ job $j$ contains its parent. Suppose not. If the set consists of the private machine alone, $j$ takes $W/(W/\rho)=\rho$ on it, a contradiction. Otherwise $\ell\ge2$ and the set contains the shared machine. Its total speed is at most $W/\rho+Wy_\ell/u_\ell$, so by (5) $j$ takes at least $1/(\frac1\rho+\frac{y_\ell}{u_\ell})=\rho-v_\ell/X_{\ell-1}$. By the induction hypothesis, the $q_\ell$ level-$(\ell-1)$ jobs below the shared machine occupy it for $q_\ell\cdot\frac{v_\ell}{q_\ell X_{\ell-1}}=v_\ell/X_{\ell-1}$. So its load is at least $\rho$, a contradiction.

Hence the level-$d$ jobs occupy every hub for $q_0\tau_0=(1-\frac1k)/X_d\ge(1-\frac1k)(\rho-1)$, and $J$ occupies at least one hub for time $1$. This hub has load at least $1+(1-\frac1k)(\rho-1)=\rho-\frac{\rho-1}k$. So every support rounding has value at least $\rho-(\rho-1)/k$, which is at least $\hat\rho-\varepsilon$ if $\rho$ is close enough to $\hat\rho$ and $k$ is large enough. The last statement follows with Theorem~\ref{thm:support-upper}.
\end{proof}

\begin{rem}\label{rem:support-factor}
(1) For $\rho=\frac{11}4$ we get $X_1=\frac7{11}$, $v_2=u_2=\frac12$, $y_2=\frac4{55}$ and $X_2=\frac{31}{55}<\frac47$, so $d=2$. With $k=12$, this instance has $84$ machines and $49$ jobs, and every support rounding has value at least $1+\frac{11}{12}\cdot\frac{55}{31}\approx2.626>1+\varphi$. This disproves a conjecture of the first arXiv version of this paper, namely that $1+\varphi$ can always be achieved within the support.
(2) By Theorem~\ref{thm:golden}, every orientation of such an extreme point has a bad job; so the bad jobs of Section~\ref{sec:bad} are a genuine obstacle to $1+\varphi$ and not an artifact of the analysis.
(3) As for the hub family, the lower bound concerns particular extreme points and not the strength of LP$(C)$: Section~\ref{sec:two-approx} shows $\OPT\le2C^*$ for all uniform instances.
\end{rem}

\subsection{A \texorpdfstring{$2$}{2}-approximation}\label{sec:two-approx}

We now leave the support in two ways: we round an extreme point of a weaker linear program, in which the part of a job on its slow machines is aggregated into work, and we place the jobs that this program puts entirely on slow machines by a wrap-around rule, regardless of any LP support. In this subsection the machines are numbered so that $s_1\ge s_2\ge\dots\ge s_m$. Fix $C$ such that $\gamma_j=\gamma_j(C)$ is finite for every job $j$, and let $\kappa_j=|\{i:s_i\ge\gamma_j\}|$; the machines $1,\dots,\kappa_j$ are $j$-fast and the machines $\kappa_j+1,\dots,m$ are $j$-slow. For $i\le\kappa_j$ let $p_{ij}=f_j(s_i)$, the processing time of $j$ on machine $i$ alone; $p_{ij}\le C$ by Lemma~\ref{lem:coef}(a).

\textbf{The linear program WLP$(C)$.} It has a variable $z_{ij}\ge0$ for every job $j$ and every $i\le\kappa_j$, and a variable $y_j\ge0$ for every job $j$ with $\kappa_j<m$; we put $y_j=0$ if $\kappa_j=m$. With the \emph{fast load} $L_i=\sum_{j:\,\kappa_j\ge i}p_{ij}z_{ij}$ of machine $i$, the constraints are
\begin{align*}
\textstyle\sum_{i\le\kappa_j}z_{ij}+y_j&=1&&\text{for every job }j,\tag{W1}\\
L_i&\le C&&\text{for every machine }i,\tag{W2}\\
\textstyle\sum_{i\ge k}s_iL_i+\sum_{j:\,\kappa_j\ge k-1}w_jy_j&\le C\sum_{i\ge k}s_i&&\text{for }k=1,\dots,m.\tag{W3$_k$}
\end{align*}
The variable $y_j$ is the total share of $j$ on its slow machines, and $w_jy_j$ is the corresponding work. A job with $\kappa_j\ge k-1$ has all its slow machines in $\{k,\dots,m\}$, so (W3$_k$) says that the slowest machines $k,\dots,m$ can carry the slow work of these jobs together with the fast load placed on them; the speed $s_i$ converts the time $L_i$ into work. We call the left-hand side of (W3$_1$) the \emph{work} of a solution.

\begin{lem}\label{lem:wlp}
If LP$(C')$ is feasible for some $C'\le C$, then WLP$(C)$ has a solution of work at most $C'\sum_is_i$. In particular, WLP$(C)$ is feasible whenever LP$(C)$ is.
\end{lem}
\begin{proof}
Let $x$ be a solution of LP$(C')$ with coefficients $c'_{ij}$. Put $z_{ij}=x_{ij}$ for $i\le\kappa_j$ and $y_j=\sum_{i>\kappa_j}x_{ij}$; then (W1) holds. As $C'\le C$, we have $\gamma_j(C')\ge\gamma_j$. For $i\le\kappa_j$, Lemma~\ref{lem:coef}(c) gives $p_{ij}=f_j(s_i)\le c'_{ij}$. For $i>\kappa_j$, $s_ic'_{ij}=f_j(r)\,r$ with $r=\max\{s_i,\gamma_j(C')\}\ge\gamma_j$, so $s_ic'_{ij}\ge\gamma_jf_j(\gamma_j)=w_j$ by (P2). Hence $L_i\le\sum_jc'_{ij}x_{ij}\le C'$, which gives (W2). For every $k$, the slow machines of a job with $\kappa_j\ge k-1$ lie in $\{k,\dots,m\}$, so
\[
\sum_{i\ge k}s_iL_i+\sum_{j:\,\kappa_j\ge k-1}w_jy_j\le\sum_{i\ge k}s_i\sum_jc'_{ij}x_{ij}\le C'\sum_{i\ge k}s_i,
\]
since each pair $(i,j)$ with $i\ge k$ is counted at most once on the left. This gives (W3$_k$) and, for $k=1$, the bound on the work.
\end{proof}

\textbf{Algorithm W.} Let LP$(C')$ be feasible and $C>C'$.
\begin{enumerate}
\item Compute an extreme point $(z,y)$ of the polytope $P_W$ defined by (W1), (W2), (W3$_k$) for $k=2,\dots,m$ and $z,y\ge0$ that minimizes the work. By Lemma~\ref{lem:wlp}, its work is less than $C\sum_is_i$.
\item Machine $i$ is \emph{full} if $L_i=C$. Let $K$ be the set of indices $k\in\{2,\dots,m\}$ for which (W3$_k$) is tight, and for $k\in K$ let $k^+$ be the next index in $K$, or $m+1$. Let $k_1<\dots<k_r$ be the indices $k\in K$ such that some machine of $\{k,\dots,k^+-1\}$ is not full, put $k_0=1$ and $k_{r+1}=m+1$, and define the \emph{zones} $Z_t=\{k_t,\dots,k_{t+1}-1\}$ for $t=0,\dots,r$. Let $u_t$ be the non-full machine of $Z_t$ with the largest index, which is a slowest one; it exists by Lemma~\ref{lem:wstructure}(a). A job $j$ with $y_j>0$ \emph{belongs} to the zone $Z_{t(j)}$ that contains its fastest slow machine $\kappa_j+1$.
\item A job with $z_{ij}=1$ is assigned to $\{i\}$. A job with $y_j=1$ is a \emph{slow job} of its zone. The other jobs are \emph{fractional}.
\item Let $H$ be the multigraph (two parallel edges would count as a cycle) whose nodes are the fractional jobs, the full machines and the zones $Z_1,\dots,Z_r$, with one edge for every positive variable of a fractional job $j$: $z_{ij}$ with $i$ full joins $j$ and $i$; $z_{ij}$ with $i$ a non-full machine of $Z_t$, $t\ge1$, joins $j$ and $Z_t$; and $y_j$ with $t(j)\ge1$ joins $j$ and $Z_{t(j)}$. The remaining positive variables of $j$, namely $z_{ij}$ with $i$ a non-full machine of $Z_0$ and $y_j$ with $t(j)=0$, are \emph{free ends} of $j$. Orient the edges so that every node has in-degree at most one and every fractional job has an out-arc (Lemma~\ref{lem:wstructure}(c)). Every fractional job $j$ selects one out-arc. If it ends at a full machine $i$, then $j$ is assigned to $\{i\}$; if it ends at a zone $Z_t$, then $j$ is the \emph{extra job} of $Z_t$ and is assigned to $\{u_{t-1}\}$.
\item In every zone $Z_t$, place the non-full machines of $Z_t$ in the order of decreasing indices, that is, from the slowest to the fastest (so $u_t$ first), as consecutive intervals of lengths $\ell_i=s_i(1-L_i/C)$ starting at $0$, and the slow jobs of $Z_t$, in order of non-increasing $\kappa_j$, as consecutive intervals $[a_j,b_j)$ of lengths $g_j=w_j/C$ starting at $0$. Assign every slow job $j$ to the set $S_j$ of the machines whose interval starts in the open interval $(a_j,b_j)$.
\end{enumerate}

\begin{lem}\label{lem:wstructure}
Let $(z,y)$ be the extreme point of step~1.
\begin{enumerate}[label=(\alph*)]
\item Every zone contains a non-full machine.
\item For every zone $Z_t$ and every $k\in Z_t$, $\sum_jg_j\le\sum_i\ell_i$, where $j$ runs over the slow jobs of $Z_t$ with $\kappa_j+1\ge k$ and $i$ over the non-full machines of $Z_t$ with $i\ge k$.
\item In every connected component of $H$, the number of edges plus the number of free ends is at most the number of nodes, and every fractional job has at least two edges or free ends. Consequently the orientation of step~4 exists.
\end{enumerate}
\end{lem}
\begin{proof}
(a) For $t\ge1$, $Z_t\supseteq\{k_t,\dots,k_t^+-1\}$, which contains a non-full machine by the choice of $k_t$. If all machines of $Z_0$ were full, then $\sum_{i<k_1}s_iL_i=C\sum_{i<k_1}s_i$, and as (W3$_{k_1}$) is tight (if $r=0$, then $k_1=m+1$ and this constraint and the second sum below are absent), the work would be at least $C\sum_{i<k_1}s_i+C\sum_{i\ge k_1}s_i=C\sum_is_i$, contradicting step~1.

(b) Let $k'=k_{t+1}$. The constraint (W3$_k$) holds also for $k=1$, by step~1. If $k'\le m$, subtract the tight constraint (W3$_{k'}$) from (W3$_k$); if $k'=m+1$, take (W3$_k$) itself. This gives
\[
\sum_{k\le i<k'}s_iL_i+\sum_{j:\,k\le\kappa_j+1<k'}w_jy_j\le C\sum_{k\le i<k'}s_i.
\]
A full machine contributes $Cs_i$ on both sides. Removing these terms and dividing by $C$ leaves $\sum_jg_jy_j\le\sum_i\ell_i$ over the non-full machines $i\in\{k,\dots,k'-1\}$, and the slow jobs of $Z_t$ with $\kappa_j+1\ge k$ have $y_j=1$ and appear on the left.

(c) Let $F$ consist of the constraints of $P_W$ that are tight at $(z,y)$: all (W1), (W2) for the full machines, and (W3$_k$) for $k\in K$. Since $(z,y)$ is an extreme point, the columns of the positive variables in the matrix of $F$ are linearly independent. We change the rows without changing their rank on these columns. For $k\in K$, replace (W3$_k$) by its difference with (W3$_{k^+}$), where (W3$_{m+1}$) is the zero row, and subtract $s_i$ times (W2) of every full machine $i\in\{k,\dots,k^+-1\}$. Among the positive variables, the new row contains exactly the $z_{ij}$ with $i$ a non-full machine of $\{k,\dots,k^+-1\}$ and the $y_j$ with $\kappa_j+1\in\{k,\dots,k^+-1\}$. If all machines of $\{k,\dots,k^+-1\}$ are full, the difference of the two tight constraints reads $\sum w_jy_j=0$ over these $y_j$, so none of them is positive, and we delete the row. The remaining rows belong to the zones $Z_1,\dots,Z_r$: the machines of $Z_t$ outside $\{k_t,\dots,k_t^+-1\}$ are full, and the corresponding $y_j$ vanish. For the same reason, a machine $i$ of $Z_0$ with $i\ge k$ for some $k\in K$ is full, and a variable $y_j$ with $k\le\kappa_j+1<k_1$ for some $k\in K$ vanishes; so a free end appears in no constraint (W3$_k$) with $k\in K$. Finally delete the row (W1) and the column of every integral job; such a row has a single positive entry, so the remaining columns stay linearly independent. Now every column, that is, every positive variable of a fractional job $j$, has a nonzero entry in the row (W1) of $j$ and in at most one other row: (W2) of a full machine or the row of a zone. These are the edges and the free ends of $H$. The columns of a component have their nonzero entries in the rows of that component and are linearly independent, so their number is at most the number of rows, that is, of nodes. A fractional job has at least two positive variables.

Hence a component with as many edges as nodes has no free end and exactly one cycle; orient the cycle cyclically and the other edges away from it. A tree has at most one free end; root it at the job with the free end if there is one, and anywhere otherwise, and orient its edges away from the root. Every node has in-degree at most one. A fractional job that is not the root of a tree has an in-arc and no free end, hence an out-arc; a fractional job that is a root has at least one edge, and all its edges are out-arcs.
\end{proof}

\begin{thm}\label{thm:two}
Let the speeds be uniform, let LP$(C')$ be feasible and $C>C'$. Then Algorithm~W runs in polynomial time and produces a sparse assignment of maximum load at most $2C$, and hence a schedule of makespan at most $2C$.
\end{thm}
\begin{proof}
\emph{The assignment.} An extra job $j$ of $Z_t$ is joined to $Z_t$ by a variable $z_{ij}$ with $i\in Z_t$, so that $\kappa_j\ge i\ge k_t$, or by $y_j$ with $\kappa_j+1\in Z_t$; in both cases $\kappa_j\ge k_t-1\ge u_{t-1}$. So $u_{t-1}$ is $j$-fast, and $j$ takes time $p_{u_{t-1}j}\le C$ on it. Now let $j$ be a slow job of $Z_t$. The slow jobs placed before $j$ have $\kappa\ge\kappa_j$, so by Lemma~\ref{lem:wstructure}(b) with $k=\kappa_j+1$, $b_j$ is at most the total length of the intervals of the non-full machines $i\in Z_t$ with $i\ge\kappa_j+1$, which are placed first. Hence $[a_j,b_j)$ lies in the intervals of $j$-slow machines. Let $h_j$ be the machine whose interval contains $a_j$. It is $j$-slow, so $\ell_{h_j}\le s_{h_j}\le\gamma_j-1<g_j$ by Lemma~\ref{lem:coef}(e). Hence the interval of the machine after $h_j$ starts in $(a_j,b_j)$, and $S_j\ne\emptyset$. The sets $S_j$ are pairwise disjoint because the job intervals are, and $u_t$ lies in none of them because its interval starts at $0$. So every machine belongs to at most one set with two or more machines, and the proof of Lemma~\ref{lem:sparse} gives a schedule whose makespan equals the maximum load.

\emph{The loads.} An integral job with $z_{ij}=1$ takes $p_{ij}$ on $i$, so the integral jobs on a machine $i$ take at most $L_i\le C$ together.
\begin{itemize}
\item A full machine $i$ receives its integral jobs and, being a node of in-degree at most one, at most one fractional job, which takes $p_{ij}\le C$. Its load is at most $2C$.
\item The machine $u_t$ receives its integral jobs, at most the extra job of $Z_{t+1}$, which takes at most $C$, and no slow job. Its load is at most $2C$.
\item Let $q$ be any other non-full machine of $Z_t$. It receives its integral jobs and at most one slow job $j$, with $q\in S_j$. Let $\sigma=\sum_{i\in S_j}s_i\ge s_q$. By Lemma~\ref{lem:coef}(d), $t_j(S_j)\le\max\{C,Cg_j/\sigma\}$. If $t_j(S_j)\le C$, the load of $q$ is at most $L_q+C\le2C$. Otherwise, as $[a_j,b_j)$ is covered by the intervals of $h_j$ and of the machines of $S_j$, we have $g_j\le\ell_{h_j}+\sum_{i\in S_j}\ell_i$. The machines are placed from the slowest to the fastest, so $\ell_{h_j}\le s_{h_j}\le s_q$, and $\sum_{i\in S_j}\ell_i=\sigma-\sum_{i\in S_j}s_iL_i/C\le\sigma-s_qL_q/C$. Hence
\[
\load_q\le L_q+\frac{Cg_j}\sigma\le L_q+\frac{Cs_q+C\sigma-s_qL_q}\sigma=L_q+C+\frac{s_q}\sigma\,(C-L_q)\le2C.
\]
\end{itemize}
The polytope $P_W$ is described by $O(nm)$ nonnegative variables and $n+2m-1$ further constraints, so an extreme point that minimizes the work can be computed in polynomial time, and the other steps take polynomial time.
\end{proof}

\begin{coro}\label{coro:uniform}
For uniform speeds, $\OPT\le2C^*$. Hence the integrality gaps of LP$(C)$ and of CLP$(C)$ are exactly $2$, and for every $\varepsilon>0$ there is a $(2+\varepsilon)$-approximation algorithm.
\end{coro}
\begin{proof}
For every $C>C^*$, Theorem~\ref{thm:two} with $C'=C^*$ gives $\OPT\le2C$; hence $\OPT\le2C^*$. Together with Lemma~\ref{lem:clp} and the instances of Proposition~\ref{prop:clp-two}, this shows that both integrality gaps are $2$. For the algorithm, compute by binary search a value $C'\le(1+\delta)C^*$ for which LP$(C')$ is feasible (Lemma~\ref{lem:Cstar}(c)), and run Algorithm~W with $C=(1+\delta)C'$, where $2(1+\delta)^2\le2+\varepsilon$.
\end{proof}

\begin{rem}\label{rem:two}
(1) Algorithm~W is not a support rounding. An extreme point of WLP$(C)$ fixes only the total slow share $y_j$ of a job, not the slow machines that carry it, and the slow jobs may use every non-full machine of their zone. This is why Theorems~\ref{thm:hub} and~\ref{thm:support-lower} do not apply: on the hub family with $\eta=0.62$, $Q=50$ and $k=4$, respectively $k=10$, Algorithm~W produces makespan $1.316\,C^*$, respectively $1.452\,C^*$ (Section~\ref{sec:numerics}).
(2) If all jobs are wide, WLP$(C)$ has only the variables $y_j$, all equal to $1$, no constraint (W3$_k$) with $k\ge2$ is tight, and (W3$_1$) is the work condition of Proposition~\ref{prop:wide}. All jobs are then slow jobs of a single zone, and Algorithm~W is a one-phase variant of the wrap-around rule of Proposition~\ref{prop:wide}.
(3) The condition $C>C'$ ensures that the work in step~1 is less than $C\sum_is_i$; it is used only in Lemma~\ref{lem:wstructure}(a). By the instances of Proposition~\ref{prop:clp-two}, no rounding of WLP$(C)$, LP$(C)$ or CLP$(C)$ achieves a factor below $2$.
\end{rem}

\section{Numerical Experiments}\label{sec:numerics}

All results above have analytical proofs; the experiments are independent checks and explore the behavior on random and adversarial instances. We implemented the model, LP$(C)$, the orientation and all roundings in Python with NumPy and SciPy; linear programs are solved by HiGHS (dual simplex, which returns extreme points), $C^*$ is computed by bisection to relative precision $10^{-9}$, mixed-integer programs by the HiGHS MILP solver, and the optimum of tiny instances by enumerating all sets and orders. Random processing time functions are of Amdahl type $p(a+(1-a)/\sigma)$ with $a\in[0,0.5]$, of power type $p\sigma^{-\delta}$ with $\delta\in[0.3,1]$, capped linear $p/\min\{\sigma,c\}$, and (for uniform speeds) floor type $\max\{W/\sigma,\tau\}$, with $p\in[1,10]$. All random generators use fixed seeds. The programs and their outputs are available as ancillary files.

\textbf{Restricted assignment.} Table~\ref{tab:exp-restricted} shows Algorithm~R on $480$ random instances with job speeds $s_j\in\{1,2\}$ and random sets $M_j$. The ratio to $C^*$ never exceeded $2$ (the maximum $2.000$ is attained up to the bisection tolerance). On the gap family of FMP with $k=2,3,5,10,20$, $C^*=2k/(2k-1)$ and the algorithm outputs $2$. On $40$ tiny instances ($m\in\{3,4\}$, $n=3$) the ratio to $\OPT$ was $1.271$ on average and $2.000$ at most, and $\OPT/C^*$ was $1.061$ on average and $1.267$ at most.

\begin{table}[t]
\caption{Algorithm R on random restricted-assignment instances with job-dependent speeds ($60$ instances per size): makespan divided by $C^*$.}
\label{tab:exp-restricted}
\vspace{2mm}
\centering
\small
\begin{tabular}{lcccccccc}
\toprule
$m\times n$ & $4\times4$ & $6\times6$ & $6\times12$ & $10\times5$ & $10\times10$ & $10\times20$ & $20\times10$ & $20\times40$\\
\midrule
mean & 1.308 & 1.404 & 1.397 & 1.392 & 1.509 & 1.493 & 1.481 & 1.591\\
90th percentile & 1.729 & 1.774 & 1.648 & 1.778 & 1.809 & 1.672 & 1.936 & 1.794\\
maximum & 1.986 & 2.000 & 1.896 & 2.000 & 1.951 & 1.876 & 2.000 & 1.918\\
\bottomrule
\end{tabular}
\end{table}

\textbf{Unrelated speeds.} On $300$ random instances with speeds in $\{1,\dots,4\}$, each set to $0$ with probability $0.3$, Algorithm~U$_{\beta^*}$ produced makespans of $1.226$ to $1.386$ times $C^*$ on average and at most $2.088$ times $C^*$ (Table~\ref{tab:exp-unrelated}); a variant that chooses the prefix by the actual loads of the children (integral jobs and up-jobs at their processing times) instead of $\ell_i/\beta$ was slightly better. In the implementation, an integral job that is the root of its component is treated as the parent job of its machine and is not counted in $\ell_i$; its time is then added as the term of the parent job, as in the proof of Theorem~\ref{thm:upper}. On $60$ tiny instances, $\OPT/C^*$ was at most $1.341$, $\OPT/C^*_{\CLP}$ at most $1.196$, and $C^*_{\CLP}\ge C^*$ held throughout. Random instances are thus far from the worst case of Theorem~\ref{thm:main}.

\begin{table}[t]
\caption{Algorithm U$_{\beta^*}$ on random unrelated instances ($60$ per size): mean and maximum (in parentheses) of makespan$/C^*$; ``actual loads'' chooses the prefix by the actual loads of the children.}
\label{tab:exp-unrelated}
\vspace{2mm}
\centering
\small
\begin{tabular}{lccccc}
\toprule
$m\times n$ & $4\times4$ & $6\times6$ & $10\times10$ & $10\times20$ & $20\times20$\\
\midrule
U$_{\beta^*}$ & 1.256 (2.088) & 1.226 (1.816) & 1.275 (1.816) & 1.386 (1.758) & 1.318 (1.909)\\
actual loads & 1.234 (1.886) & 1.224 (1.816) & 1.270 (1.811) & 1.384 (1.758) & 1.300 (1.909)\\
\bottomrule
\end{tabular}
\end{table}

\textbf{Uniform speeds.} Table~\ref{tab:exp-uniform} compares, on random instances with speeds in $\{1,\dots,4\}$, the rounding of FMP with two exact benchmarks computed by mixed-integer programming: the best \emph{parent-or-children} rounding (every fractional job goes to its parent, one child, its dedicated children or all children) and the best \emph{sparse support rounding}. The rounding of FMP exceeds $2C^*$ already on random instances, while the best sparse support rounding stays below $1.61C^*$. Table~\ref{tab:exp-golden} compares Algorithm~G with the rounding of FMP on a second set of random instances; no bad job occurred, and the maximum of Algorithm~G, $2.608$, is below $1+\varphi$. In an adversarial hill-climbing search that maximizes the makespan of Algorithm~G ($40$ runs of $60$ steps, $2{,}400$ evaluated instances, speeds up to $12$), Algorithm~G reached at most $2.614$; bad jobs occurred in $7$ of the evaluated instances and, handled greedily (each bad job goes to its parent, to $D_j\cup\Sh_j$ or to $D_j$, whichever gives the smallest current maximum load), did not lead to larger values. This search did not use the re-rooting of Section~\ref{sec:bad}; a second search, which does, is reported in Table~\ref{tab:bad-jobs}. A similar search against the rounding of FMP reached $2.944$ on an instance with $\OPT/C^*=1.085$, and a search against the best parent-or-children rounding found an instance where it needs $2.253\,C^*$ while the best sparse support rounding needs $1.154\,C^*$: it matters whether a job may use its parent together with some of its children. On the instances of Theorem~\ref{thm:fmp-tight} with $\varepsilon=0.1,0.05,0.01$ the implementation of FMP's rounding returned $2.8$, $2.9$, $2.98$, and on $25$ random wide instances the wrap-around algorithm of Proposition~\ref{prop:wide} never exceeded $2C$, assigned at most two jobs to a machine, and the work threshold coincided with $C^*$ up to a relative error of about $10^{-8}$.

\begin{table}[t]
\caption{Random uniform instances: mean and maximum (in parentheses) of value$/C^*$ for the rounding of FMP and for the best parent-or-children and the best sparse support rounding (exact, by MILP). $^\dagger$Over $26$ of the $30$ instances (supports of more than $7$ machines were skipped); this entry is therefore not directly comparable with the other two of its row.}
\label{tab:exp-uniform}
\vspace{2mm}
\centering
\small
\begin{tabular}{lcccc}
\toprule
$m\times n$ & instances & FMP & best parent-or-children & best sparse support\\
\midrule
$4\times4$ & 60 & 1.408 (2.135) & 1.297 (1.796) & 1.206 (1.602)\\
$6\times6$ & 60 & 1.502 (2.179) & 1.292 (1.784) & 1.200 (1.458)\\
$10\times10$ & 60 & 1.560 (2.265) & 1.314 (1.870) & 1.192 (1.476)\\
$10\times20$ & 40 & 1.512 (2.087) & 1.233 (1.438) & 1.202 (1.385)\\
$20\times20$ & 30 & 1.554 (2.375) & 1.272 (1.637) & 1.182 (1.563)$^\dagger$\\
$20\times40$ & 20 & 1.626 (1.982) & 1.287 (1.459) & 1.241 (1.397)\\
\bottomrule
\end{tabular}
\end{table}

\begin{table}[t]
\caption{Algorithm G and the rounding of FMP on a second set of random uniform instances: mean and maximum (in parentheses) of makespan$/C^*$. No instance had a bad job.}
\label{tab:exp-golden}
\vspace{2mm}
\centering
\small
\setlength{\tabcolsep}{4pt}
\begin{tabular}{lcccccc}
\toprule
$m\times n$ & $4\times4$ & $6\times6$ & $10\times10$ & $10\times20$ & $20\times20$ & $20\times40$\\
\midrule
instances & 60 & 60 & 60 & 40 & 30 & 20\\
Algorithm G & 1.435 (2.344) & 1.556 (2.513) & 1.574 (2.194) & 1.419 (1.835) & 1.701 (2.608) & 1.435 (1.835)\\
FMP & 1.456 (3.000) & 1.542 (2.742) & 1.560 (2.347) & 1.458 (1.869) & 1.658 (2.959) & 1.480 (1.835)\\
\bottomrule
\end{tabular}
\end{table}

\textbf{The exact factor of support roundings.} We built the recursive hub family of Section~\ref{sec:support-factor} with integral speeds for $\rho\in\{\frac{11}4,\frac{25}9,\frac{14}5,2.806\}$, with up to seven levels and $317{,}000$ machines, and checked in exact rational arithmetic the shares, the LP loads, the support tree and the structure of Proposition~\ref{prop:39}. We also computed the smallest maximum load over all assignments within the supports exactly, by recursion on the tree. It equals $\min\{\rho,1+(1-\frac1k)/X_d\}$, for example $2.626$ for $\rho=\frac{11}4$ and $k=12$ ($84$ machines), $2.730$ for $\rho=\frac{11}4$ and $k=40$ ($280$ machines), and $2.804$ for $\rho=2.806$ and $k=1000$. On the three instances with at most $680$ machines on which we also solved this problem as a mixed-integer program, the values agree, and the computed $C^*$ is $1$. Algorithm~F$_\beta$ was run on $1{,}564$ extreme points with the structure of Proposition~\ref{prop:39}, sampled from the linear programs of $310$ random uniform instances; its largest makespan was $2.783\,C$ for $\beta=\hat\beta$ and $2.812\,C$ for $\beta=\frac12$. An adversarial hill-climbing search against $\beta=\hat\beta$ ($30$ runs of $80$ steps, $2{,}430$ evaluated instances) reached $2.805\,C^*$, just below $\hat\rho\approx2.8061$.

\textbf{Algorithm W.} Table~\ref{tab:exp-w} shows Algorithm~W, run with $C=(1+10^{-6})\,C^*$, on $570$ random uniform instances with up to $20$ machines and speeds up to $100$, with the four types of processing time functions above and constant ones, and the rounding of FMP on the same instances. Every property used in the proofs of Lemma~\ref{lem:wstructure} and Theorem~\ref{thm:two} was checked on every instance, and the maximum load of Algorithm~W never exceeded $2C$; its largest value was $1.997\,C$, while the rounding of FMP reached $2.997\,C^*$. On the instance of Theorem~\ref{thm:fmp-tight}, Algorithm~W produces $2\,C^*$, on the gap instances of Proposition~\ref{prop:clp-two} with $m=3$ and $m=10$ it produces $2=\OPT$, and on the hub family the values of Remark~\ref{rem:two}(1). An adversarial hill-climbing search that maximizes the makespan of Algorithm~W divided by $C$ ($40$ runs of $60$ steps, $2{,}400$ evaluated instances, speeds up to $16$) reached $1.99992$, so the factor $2$ of Theorem~\ref{thm:two} is approached but was never exceeded.

\begin{table}[t]
\caption{Algorithm W with $C=(1+10^{-6})C^*$ and the rounding of FMP on random uniform instances: mean and maximum (in parentheses) of makespan$/C$ for Algorithm W and of makespan$/C^*$ for FMP. ``zones'' is the largest number of zones that occurred.}
\label{tab:exp-w}
\vspace{2mm}
\centering
\small
\setlength{\tabcolsep}{4pt}
\begin{tabular}{lcccccccc}
\toprule
$m\times n$ & $3\times3$ & $4\times4$ & $5\times6$ & $6\times6$ & $8\times12$ & $10\times10$ & $12\times24$ & $20\times20$\\
instances & 100 & 100 & 100 & 80 & 60 & 60 & 40 & 30\\
maximum speed & 6 & 10 & 20 & 50 & 30 & 100 & 40 & 60\\
\midrule
Algorithm W & 1.384 & 1.449 & 1.515 & 1.466 & 1.583 & 1.512 & 1.591 & 1.711\\
 & (1.936) & (1.997) & (1.995) & (1.952) & (1.928) & (1.953) & (1.972) & (1.989)\\
FMP & 1.506 & 1.425 & 1.396 & 1.290 & 1.358 & 1.342 & 1.543 & 1.505\\
 & (2.997) & (2.925) & (2.963) & (2.111) & (1.980) & (2.418) & (2.296) & (2.988)\\
zones & 2 & 3 & 4 & 4 & 4 & 4 & 4 & 5\\
\bottomrule
\end{tabular}
\end{table}

\textbf{Ancillary files.}
\begin{itemize}
\item \texttt{malleable\_lp.py}: the model, LP$(C)$, the orientation, the roundings, the exact optimum of tiny instances and the configuration LP.
\item \texttt{constants\_restricted\_unrelated.py}: the constants, the restricted and unrelated experiments (Tables~\ref{tab:exp-restricted} and~\ref{tab:exp-unrelated}), and the one- and two-level instances.
\item \texttt{recursive\_instances\_uniform\_speeds.py}: the instances of Table~\ref{tab:certificates} with $x_0=z_d$, Table~\ref{tab:exp-uniform}, the recursion with finite $N$, the example of Theorem~\ref{thm:fmp-tight}, the wide jobs and the configuration LP on the recursive instances.
\item \texttt{exact\_certificates\_bad\_job\_example.py}: the instances of Table~\ref{tab:certificates} with $x_0=1/(T-1)$, and exact checks of Example~\ref{exa:bad}.
\item \texttt{hub\_family\_golden\_rounding.py}: Tables~\ref{tab:hub} and~\ref{tab:exp-golden} and an adversarial search for Algorithm~G without re-rooting.
\item \texttt{hub\_extreme\_points\_bad\_jobs.py}: Tables~\ref{tab:hub-vertices} and~\ref{tab:bad-jobs} (the search with re-rooting, which found the instances behind Example~\ref{exa:bad}, with the run that found each), and the optimum of the one-level instances with $x_0=1/(T-1)$ (Section~\ref{sec:explicit}).
\item \texttt{uniform\_two\_approximation.py}: Algorithm~W (Section~\ref{sec:two-approx}) on random, special and adversarial uniform instances, with checks of every property used in its analysis (Table~\ref{tab:exp-w}).
\item \texttt{support\_rounding\_factor.py}: the constants $\hat\rho$ and $\hat\beta$, the recursive hub family in exact arithmetic, and Algorithm~F$_\beta$ on random and adversarial instances (Section~\ref{sec:support-factor}).
\item \texttt{run\_all.py}: runs the seven programs above in turn.
\end{itemize}
Each program writes its outputs as JSON (and one CSV) files named after their content, and \texttt{README.md} lists them.

\section{Concluding Remarks}\label{sec:conclusion}

For unrelated speeds, the relaxation LP$(C)$ of Fotakis, Matuschke and Papadigenopoulos has integrality gap exactly $\alpha^*=-W_{-1}(-e^{-2})\approx3.1462$, so their rounding is best possible for it, and further progress requires a stronger relaxation. The configuration LP is a natural candidate: it is solvable, its gap is at least $2$, and it is not fooled by the recursive construction. For restricted assignment with job-dependent speeds, a sharper analysis gives the tight factor $2$. For uniform speeds, a weaker linear program that aggregates the slow parts of the jobs, together with a wrap-around packing of the jobs that it puts on slow machines, gives a $(2+\varepsilon)$-approximation, and the integrality gap of LP$(C)$ is exactly $2$. Roundings within the support of an extreme point of LP$(C)$ cannot reach this on every extreme point: the rounding of FMP loses the factor $3$, and on the extreme points with the structure used by FMP the best factor is $\hat\rho\approx2.8061$, the root in $(2,3)$ of $\rho(4-\rho)^2=4$, and $1+\varphi$ if no bad jobs occur. We list the questions that remain open:
\begin{enumerate}
\item What is the integrality gap of the configuration LP for unrelated speeds? It lies in $[2,\alpha^*]$; for $R\|C_{\max}$, both the assignment LP and the configuration LP have integrality gap $2$~\cite{LST90,VW14}.
\item Is there a rule for choosing the extreme point of LP$(C)$ under which some support rounding has a better guarantee than $\hat\rho\approx2.8061$, or even one below $1+\varphi$? By Section~\ref{sec:hub-vertices}, the obstacle of Theorem~\ref{thm:hub} did not appear on any sampled extreme point.
\item Is there an approximation ratio below $2$ for uniform speeds? Both LP$(C)$ and the configuration LP have integrality gap $2$ (Corollary~\ref{coro:uniform}), so this requires a stronger relaxation or a different approach.
\item Is the problem with uniform speeds APX-hard? For identical machines, a polynomial-time approximation scheme is known when the number of machines is polynomially bounded in the number of jobs~\cite{JT10}.
\end{enumerate}

\section*{Acknowledgment}
The author used Claude (Anthropic), a large language model, as an assistant in this work: to develop and check proofs, to write the numerical verification programs, to survey the literature, and to draft and edit the manuscript. The author reviewed and edited all AI-assisted content and takes full responsibility for the content of this paper.

\bibliographystyle{IEEEannot}
\bibliography{refs}

\end{document}